\documentclass[aps,prl,reprint,superscriptaddress,nofootinbib]{revtex4-2}

\usepackage[T1]{fontenc}
\usepackage{amsmath,amssymb,mathtools,graphicx,xcolor}
\usepackage{tikz}
\usepackage{dsfont}
\usepackage[
    colorlinks,
    allcolors=blue,
    bookmarks=true,
    bookmarksopen=true,
    bookmarksnumbered=true,
    bookmarksdepth=3
]{hyperref}
\usepackage{bookmark}
\makeatletter
\let\HyPsd@CatcodeWarning\@gobble
\let\HyPsd@RemoveSpaceWarning\@gobble
\makeatother

\newcommand{\Tr}{\mathrm{Tr}\,}
\newcommand{\W}{\Omega}
\newcommand{\ket}[1]{|#1\rangle}
\newcommand{\bra}[1]{\langle#1|}
\newcommand{\ev}[1]{\langle#1\rangle}
\newcommand{\BFSS}{{\rm BFSS}}
\newcommand{\T}{{\rm T}}
\newcommand{\F}{{\rm F}}
\newcommand{\wfz}{w_{\rm fz}}
\newcommand{\wtv}{w_{\rm tv}}

\newcommand{\ovg}{428}
\newcommand{\ovgmax}{10^4}
\newcommand{\ovnummax}{99.99\%} 

\newcommand{\affEPFL}{%
  \affiliation{Fields and Strings Laboratory, Institute of Physics,
  École Polytechnique Fédérale de Lausanne (EPFL),
  Route de la Sorge, CH-1015 Lausanne, Switzerland}}

\newcommand{\affPorto}{%
  \affiliation{Laboratory of Physics for Materials and Emerging Technologies (LaPMET),
  Centro de F\'isica das Universidades do Minho e Porto (CF-UM-UP),
  Departamento de F\'isica e Astronomia, Faculdade de Ci\^encias,
  Universidade do Porto, Rua do Campo Alegre s/n, 4169-007 Porto, Portugal}}

\newcommand{\affBielefeld}{%
  \affiliation{Fakult\"at f\"ur Physik, Universit\"at Bielefeld,
  D-33615 Bielefeld, Germany}}

\newcommand{\affSaclay}{%
  \affiliation{Institut de Physique Th\'eorique,
  Universit\'e Paris-Saclay, CEA, CNRS,
  91191 Gif-sur-Yvette, France}}

\definecolor{weakprofile}{gray}{0.72}
\definecolor{fzline}{HTML}{B43145}
\definecolor{tvline}{HTML}{CD7010}
\definecolor{endfactor}{HTML}{006CA6}
\newenvironment{boundarydiagram}{%
  \begin{tikzpicture}[x=1cm,y=1.8cm,>=stealth,font=\footnotesize,
    line cap=round,line join=round,inner sep=1.5pt,
    guide/.style={thin,densely dashed,black!55}]
  \def\peakwidth{0.90}
  \def\profileIndices{0,1,2,3,4,5,6,8}
  \newcommand{\profileKey}{%
    \begin{scope}[shift={(-2,-.18)},x=1cm,y=1cm]
      \node[anchor=east] at (-.13,0) {$g$};
      \shade[left color=weakprofile,right color=black] (0,-.064) rectangle (4,.064);
      \foreach \idx in \profileIndices
        \draw[line width=.32pt] (\idx/2,-.064) -- ++(0,-.045);
      \foreach \x/\tick in {0/0.01,2/0.1,4/1}
        \node[below=1pt,inner sep=.3pt] at (\x,-.109) {$\tick$};
    \end{scope}%
  }
  \newcommand{\trivialEnd}[2]{%
    \begin{scope}[xshift=##1*3cm,xscale=##1]
      \draw[->,semithick] (0,0) -- (0,##2) node[above] {$\mathsf r$};
      \fill (0,0) ++(-1.7pt,-1.7pt) rectangle ++(3.4pt,3.4pt);
      \node at (-.16,2.25mm) {$0$};
      \node[below=1.5pt] at (0,0) {$\delta^{(9)}(X^i)$};
    \end{scope}%
  }
  \newcommand{\fuzzyEnd}[1]{%
    \begin{scope}[xshift=##1*3cm,xscale=##1]
      \draw[guide] (0,1) -- (\peakwidth,1);
      \draw[->,semithick] (0,0) -- (0,1.74) node[above] {$\mathsf r$};
      \draw[->,semithick] (0,0) -- (1.18,0);
      \foreach \idx in \profileIndices {
        \pgfmathsetmacro{\act}{(10000/108)/pow(10,\idx/2)}
        \pgfmathsetmacro{\tone}{100*\idx/8}
        \colorlet{profilecolour}{black!\tone!weakprofile}
        \draw[profilecolour,line width=.70pt,domain=0:150,samples=151,variable=\i]
          plot ({\peakwidth*exp(-\act*(1-\i/100)*(1-\i/100)*(1+\i/50))},{\i/100});
        \fill[profilecolour] ({\peakwidth*exp(-\act)},0) circle (.85pt);
      }
      \fill (\peakwidth,1) circle (1.1pt);
      \node[below=1.5pt] at (\peakwidth,0) {$1$};
      \node[below=1.5pt,black] at ({\peakwidth*exp(-1/1.08)},0) {$e^{-a}$};
      \node[above=3pt,fill=white,text=black,inner sep=1pt] at (.70,0) {$e^{\mathcal W(\mathsf r)-a}$};
      \node at (-.22,1.14) {$\mathsf r_*$};
      \node at (-.16,2.25mm) {$0$};
      \draw[endfactor,line width=1pt] (0,1)
        .. controls (-.48,.81) and (-.21,.17) .. (-.57,0);
      \node[endfactor] at (-1.20,.50) {$-e^{-a}\rho(v)$};
    \end{scope}%
  }
  \newcommand{\panelEnds}[4]{%
    \node[anchor=west] at (-2.82,##2) {$\bra{##3}\quad \tau=+L$};
    \node at (0,##2) {(##1)};
    \node[anchor=east] at ( 2.82,##2) {$\tau=-L\quad \ket{##4}$};
  }
  \newcommand{\trivialFamily}[2]{%
    \draw[tvline,line width=1.1pt] (##1,0) -- (##2,0)
      node[midway,above=2pt] {Trivial vacuum\quad $\wtv(v)$};
  }
}{\end{tikzpicture}}

\newcommand{\ca}{\mathsf a}
\newcommand{\cb}{\mathsf b}
\newcommand{\cc}{\mathsf c}
\newcommand{\vep}{\varepsilon}
\newcommand{\hvep}{\hat\varepsilon}
\newcommand{\rr}{\mathsf r}
\newcommand{\sech}{\operatorname{sech}}
\newcommand{\re}{\operatorname{Re}}
\newcommand{\nrm}[1]{\lVert#1\rVert}

\newcommand{\bmnTitle}[1]{Bootstrapping Matrix Quantum Mechanics with Localisation:#1From BMN to BFSS}
\newcommand{\supplementtitle}{Supplemental Material for\\ ``\bmnTitle{ }''}

\ExplSyntaxOn
\seq_new:N \g_bmn_names_seq
\tl_new:N \g_bmn_byline_tl
\NewDocumentCommand{\bmnAddAuthor}{m m}{
  \seq_gput_right:Nn \g_bmn_names_seq {#1}
  \tl_gput_right:Nn \g_bmn_byline_tl {\author{#1}#2}
}
\NewDocumentCommand{\bmnAuthors}{}{\tl_use:N \g_bmn_byline_tl}
\NewDocumentCommand{\bmnAuthorList}{}{
  \seq_use:Nnnn \g_bmn_names_seq {~and~} {,~} {,~and~}
}
\ExplSyntaxOff
\bmnAddAuthor{José Matos}{\email{jose.bouradematos@gmail.com}\affEPFL\affPorto\affBielefeld}
\bmnAddAuthor{João Vilas Boas}{\email{joaomiguelvb@gmail.com}\affPorto}
\bmnAddAuthor{Xiang Zhao}
{\email{xiang.s.zhao@gmail.com}\affSaclay}

\newcommand{\letterlabelprefix}{}
\DeclareRobustCommand{\letterref}[1]{\ref{\letterlabelprefix#1}}
\DeclareRobustCommand{\lettereqref}[1]{\eqref{\letterlabelprefix#1}}

\begin{document}

\title{\bmnTitle{\texorpdfstring{\\}{ }}}
\bmnAuthors
\date{\today}

\begin{abstract}

How does the BFSS bound state emerge from the two ground states of the $N=2$ BMN matrix model? 
We compute instanton corrections to supersymmetric localisation and use the protected correlators as input to the matrix bootstrap, which bounds unprotected observables in each ground state. 
At strong coupling one state describes two separated D0-branes in a harmonic trap. 
We propose that the other, a fuzzy sphere at weak coupling, becomes the BFSS bound state: 
its protected moments restore $SO(9)$ invariance,
bounds on its radial moments are compatible with BFSS results,
and its squared overlap with the BFSS ground state is at least $\ovnummax$ at $g=\ovgmax$.

\end{abstract}

\maketitle

\section{Introduction}
The system of two D0-branes in a supersymmetric harmonic trap has two degenerate ground states.
Which combination survives as a bound state when we remove the trap?

Without the trap the branes obey the matrix quantum mechanics of Banks, Fischler, Shenker and Susskind (BFSS), a conjectured description of M-theory at large $N$~\cite{Banks:1996vh}.
The bound state lies at the threshold of a continuum of scattering states, since the flat directions allow the branes to separate at no energy cost~\cite{Sethi:1997pa,Polchinski:1999br}.
For $N=2$ we take the ground state of the relative motion to be unique and $SO(9)$ invariant~\cite{Yi:1997eg,Sethi:2000zf,Hasler:2002xx}.

The mass deformation of Berenstein, Maldacena and Nastase (BMN)~\cite{Berenstein:2002jq} confines the branes, leads to a discrete spectrum and preserves all sixteen supersymmetries.
Removing the harmonic trap parametrised by mass parameter $\mu$ sends the dimensionless coupling $g^2=g_{\rm YM}^2/\mu^3$ to infinity.
At strong coupling, Ref.~\cite{Komatsu:2024vnb} describes two separated branes in the trap.
To match the supergravity spectrum the authors also postulate a tightly bound pair whose internal state approaches the BFSS ground state.

\begin{figure}[t]
\centering
\includegraphics[width=1\columnwidth]{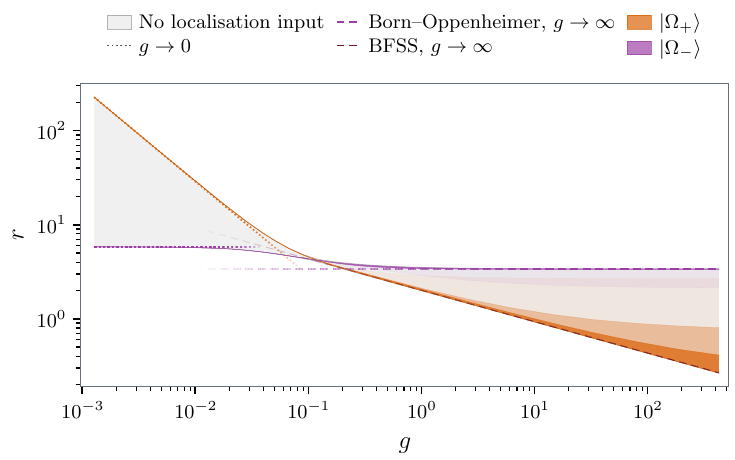}
\caption{Bounds on the size $r=(\ev{\Tr X^IX^I}/2)^{1/2}$ against the coupling $g\in[10^{-3},428]$, at level $W=4$. Grey: without localisation input. Orange and purple: with the moments $C_{\W_\pm}(m)$ of $\ket{\W_+}$ and $\ket{\W_-}$ ($m\leq6$); lighter shades use lower maximum $m=2,4$. Dotted: the leading order of perturbation theory at small $g$ around the fuzzy sphere (orange) and the trivial vacuum (purple)~\cite{Dasgupta:2002hx}.
Dashed: the BFSS ground state (orange)~\cite{Bajaj:2026sba,Michel:2026uce} and two D0-branes in the harmonic trap (purple)~\cite{Komatsu:2024vnb}, in BMN units.}
\label{L-fig:size}
\end{figure}

Fig.~\ref{L-fig:size} summarises the previously known results: perturbation theory at $g=0$ (dotted lines) and the result (purple) and conjecture (orange) of Ref.~\cite{Komatsu:2024vnb} at strong coupling (dashed lines). The intermediate coupling regime remained fully unexplored.

The matrix bootstrap~\cite{Lin:2020mme,Han:2020bkb,Lin:2023owt,Lin:2024vvg,Lin:2025hpb} gives bounds on correlators at any coupling. 
However, it cannot distinguish degenerate ground states, as its constraints accommodate all their superpositions.

In this Letter we solve this problem for $N=2$ by supplying the bootstrap with state-dependent protected correlators, from supersymmetric localisation.
The key observable is $\ev{\mathcal S}_\W$ on the ground space with $\mathcal S$ given in \eqref{L-eq:S}.
We define $\ket{\W_\pm}$ as the eigenstates of $\mathcal S$ restricted to the ground-state subspace.
This observable is computable using supersymmetric localisation, but the calculation of Ref.~\cite{Asano:2012zt} neglected instantons connecting the classical vacua~\cite{Yee:2003ge,Lin:2006tr,Dasgupta:2002hx}, which become unsuppressed at strong coupling.
We complete the localisation calculation by including instantons, obtaining protected correlators for all ground states at any coupling, which we then use as bootstrap input. 
Localisation has already been used as input in the conformal
bootstrap, for example in ABJM theory~\cite{Agmon:2019imm}
and $\mathcal N=4$ super Yang--Mills
theory~\cite{Chester:2021aun,Chester:2023ehi,Caron-Huot:2024tzr}. To our knowledge, this is its first use in the bootstrap of matrix quantum mechanics.

At weak coupling, the wavefunction of $\ket{\W_+}$ has the configuration of the fuzzy-sphere classical vacuum (Fig.~\ref{L-fig:size}). In the strong coupling limit, we propose: in BFSS units
\begin{equation}
  \ket{\W_+}\xrightarrow{g\to\infty}\ket{\W_\BFSS}\,.
  \label{L-eq:main}
\end{equation}
This is supported by three types of evidences: 
$\ket{\W_+}$ is the only ground state whose protected moments, in BFSS units, restore $SO(9)$ invariance in the limit $g\to\infty$; 
two-sided bootstrap bounds on non-protected moments of $\ket{\W_+}$ are compatible with and close to BFSS results (Fig.~\ref{L-fig:size}, Fig.~\ref{L-fig:island}); 
the squared overlap between the two states approaches 1 at large $g$ (Eq.~\eqref{L-eq:analytic}).

The fuzzy sphere is a classical vacuum. It labels a family of quantum states, ground state or not, that differ by instanton effects, which are invisible in perturbation theory but mix the two vacua at order one at strong coupling. So the member of this family that approaches the BFSS ground state can be identified only with the instanton corrections.
The moments test this identification sharply: another continuation of the fuzzy sphere has a squared overlap of $99.986\%$ with $\ket{\W_+}$ at $g\simeq\ovg$, but its sixth radial moment exceeds the BFSS value, which the bounds for $\ket{\W_+}$ allow (Fig.~\ref{L-fig:island}).

\section{Distinguishing degenerate ground states}
In units of $\mu$, the BMN Hamiltonian is
\begin{align}
H={}&\Tr\Big[\tfrac12P^IP^I-\tfrac{g^2}4[X^I,X^J]^2-\tfrac g2\Theta^\top\gamma^I[X^I,\Theta]\Big]\nonumber\\
&+\Tr\Big[\tfrac1{18}X^iX^i+\tfrac1{72}X^pX^p+\tfrac i8\Theta^\top\gamma^{123}\Theta\nonumber\\
&\qquad\qquad\qquad+\tfrac{ig}3\epsilon_{ijk}X^iX^jX^k\Big]\,,
\label{L-eq:H}
\end{align}
with $I=1,\ldots,9$, $i=1,2,3$ and $p=4,\ldots,9$. All matrices are $N\times N$, hermitian and traceless, and $\Theta$ has sixteen real spinor components. The symmetry is $SO(3)\times SO(6)$, with supercharges $Q_\alpha$, $\alpha=1,\ldots,16$, and physical states are gauge singlets. We set $N=2$, and take $\ket\W$ to be any ground state, which is annihilated by all $Q_\alpha$. For $N=2$, the two classical minima are the trivial vacuum, $X^I=0$, and the fuzzy sphere, $X^i=\sigma^i/(6g)$ and $X^p=0$, with $\sigma^i$ the Pauli matrices.

The operator introduced above is
\begin{equation}
\mathcal S=\tfrac13\Tr X^iX^i-\tfrac16\Tr X^pX^p .
\label{L-eq:S}
\end{equation}
Between ground states, rotational symmetry equates its matrix elements to those of $\Tr\phi^2$: $\ev{\mathcal{S}}_\W=C_\W(2)$, where
\begin{equation}
\phi=X_3-iX_9,\qquad
C_\W(m)=\bra\W\Tr\phi^m\ket\W .
\label{L-eq:Cdef}
\end{equation}
Rotational symmetry eliminates the mixed term and fixes the diagonal terms. The moments $C_\W(m)$ are protected because the localising supercharge commutes with $\phi$. 

Let $\lambda_+>\lambda_-$ be the eigenvalues of $\mathcal S$ restricted to the ground space, with eigenstates $\ket{\W_\pm}$. For a ground state $\ket\W=\cos\theta \ket{\W_+} + \sin\theta\ket{\W_-}$
\begin{equation}
C_\W(2)=\cos^2\theta\,\lambda_++\sin^2\theta\,\lambda_- \in[\lambda_-,\lambda_+]\,.
\label{L-eq:range}
\end{equation}
At either endpoint, $\lambda_\pm$ selects $\ket{\W_\pm}$ uniquely. In between we also need to include $C_\W(4)$ to resolve the sign of $\theta$.\footnote{The bootstrap also allows mixed ground states. This does not affect our results because every ground state used as input here, $\ket{\W_\pm}$, $\ket{\W_\F}$ and $\ket{\W_\T^\perp}$, is a real combination of $\ket{\W_+}$ and $\ket{\W_-}$, and $C(2)$ and $C(4)$ select each of them uniquely among all density matrices on the ground space~\cite{supp}.}

\section{Localisation with instantons}
\begin{figure}[t]
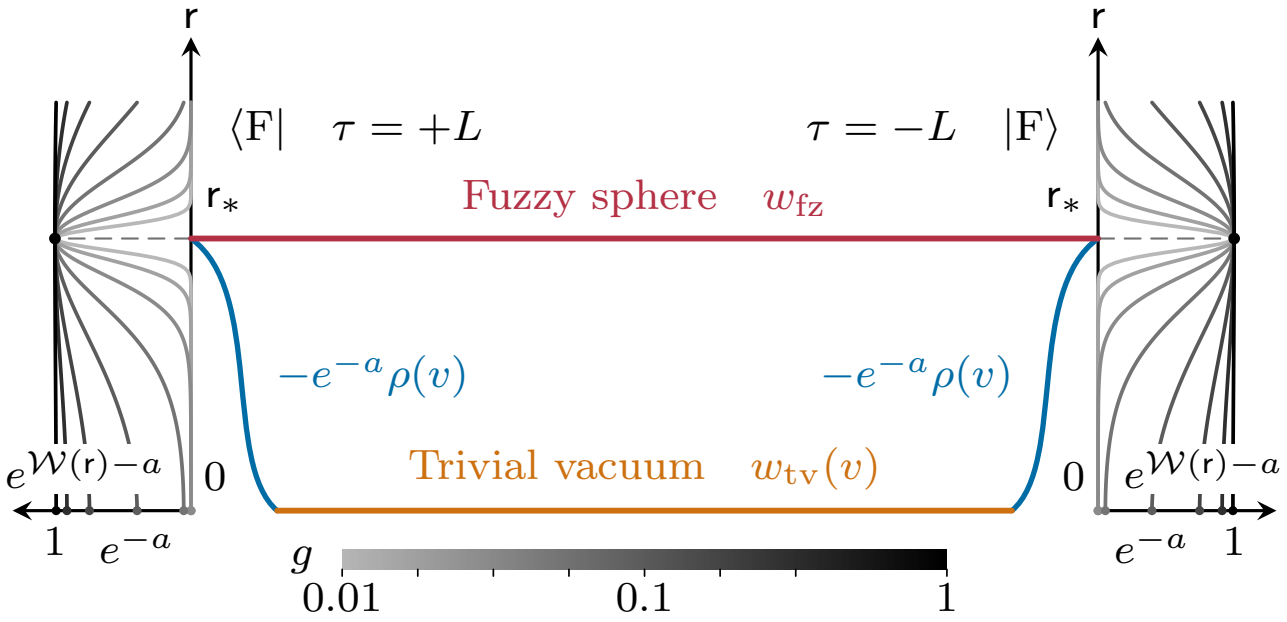

\centering
\begin{boundarydiagram}
  \node[anchor=west] at (-2.82,1.4) {$\bra{\F}\quad \tau=+L$};
  \node[anchor=east] at (2.82,1.4) {$\tau=-L\quad \ket{\F}$};
  \fuzzyEnd{-1}
  \fuzzyEnd{1}
  \draw[fzline,line width=1.1pt] (-3,1) -- (3,1)
    node[midway,above=2pt] {Fuzzy sphere\quad $\wfz$};
  \trivialFamily{-2.43}{2.43}
  \profileKey
\end{boundarydiagram}
\caption{Two contributions to the $\F-\F$ entry of Eq.~\eqref{L-eq:Wt}.
The horizontal distance from each radial axis gives the exponential weight of $\ket\F$, unity at the fuzzy sphere (red) and $e^{-a}$ at the origin. Darker curves indicate larger $g$.
Each end contributes a factor $-e^{-a}\rho(v)$ (blue) to the trivial-vacuum family (orange).}
\label{L-fig:boundary-weights}
\end{figure}

An instanton connects the two vacua with action $a=1/(108g^2)$~\cite{Yee:2003ge,Lin:2006tr,Dasgupta:2002hx}.
Its exponential weight $e^{-a}$ is invisible in perturbation theory but unsuppressed at strong coupling.
We construct two supersymmetric boundary states, $\ket\T$ and $\ket\F$.
In the $X^i$ directions, $\ket\T$ is supported at the trivial vacuum, while $\ket\F$ is supported on the cone of configurations $X^i=\mathsf r\,S^{ij}\sigma^j/\sqrt2$, with $\mathsf r>0$ and $S\in SO(3)$ [Eq.~\eqref{L-eq:cone}]. The cone contains the instanton trajectories connecting the fuzzy sphere at $\mathsf r=\mathsf r_*$ to the trivial vacuum at its apex, $\mathsf r=0$. The exponential weight of $\ket\F$ peaks at the fuzzy sphere and concentrates there as $g\to0$ (Fig.~\ref{L-fig:boundary-weights}).
Long Euclidean evolution projects these boundary states onto two ground states, $\ket{\W_\T}$ and $\ket{\W_\F}$, which span the ground-state subspace.

At finite Euclidean times $\tau=\pm L$, we use slightly modified versions of these boundary states (End Matter). The modifications vanish as $L\to\infty$ and ensure that the localising charge annihilates the initial ket and final bra exactly at every finite $L$. Supersymmetry then allows us to add a localising term of strength $\zeta$ to the action without affecting the boundary-state amplitudes. We first take $\zeta\to\infty$ at fixed $L$ and then send $L\to\infty$. 
This order makes a crucial cancellation explicit. At the localisation saddle points contributing to the off-diagonal amplitude of \eqref{L-eq:Wt}, the boundary values of $X_9$ tend to zero as $L\to\infty$. The growth of the fermion contractions compensates for the decay of $\operatorname{Tr}X_9^2$, leaving a finite instanton contribution (End Matter).

The path integral localises on two families of configurations. A constant traceless matrix parametrises the trivial-vacuum family of Ref.~\cite{Asano:2012zt}. The second family lies near the fuzzy sphere and contributes only to the $\F$--$\F$ entry (Fig.~\ref{L-fig:boundary-weights}). Instanton effects enter through the overlap of the fuzzy-sphere boundary state with the first family along the tunnelling trajectories. In the basis $(\ket{\W_\T},\ket{\W_\F})$ we obtain
\begin{align}
W_t\equiv{}&\ev{\W_i|\Tr e^{t\phi}|\W_j}\nonumber\\
={}&2E_a\!\left[\wtv\begin{pmatrix}1&-e^{-a}\rho\\-e^{-a}\rho&e^{-2a}\rho^2\end{pmatrix}\cos\Big(t\sqrt{\tfrac{3av}2}\Big)\right]\nonumber\\
&+2\begin{pmatrix}0&0\\0&\wfz\end{pmatrix}\cosh\big(t\sqrt{3a}\big)\,,
\label{L-eq:Wt}
\end{align}
where $E_a[f]=\frac2{\sqrt\pi}a^{3/2}\int_0^\infty dv\sqrt v\,e^{-av}f(v)$ and
\begin{equation}
\wtv=\frac{v+2}{2(1+2v)^2},\quad\rho=\frac v{v+2},\quad\wfz=\frac{8\sqrt{2\pi}}9a^{3/2}.
\label{L-eq:wrho}
\end{equation}
Its assumptions are listed in Ref.~\cite{supp}. 

The projected states are independent but neither normalised nor orthogonal.
Their Gram matrix is $G=W_0/2$, so $\lambda_\pm$ solve
$\det(\partial_t^2 W_t|_{t=0}-\lambda G)=0$.
Writing $\ket{\W_\pm}\propto e^{-a}\rho_\pm\ket{\W_\T}+\ket{\W_\F}$ gives
\begin{equation}
\rho_\pm=\frac{E_a[\wtv\rho(3av+\lambda_\pm)]}
                 {E_a[\wtv(3av+\lambda_\pm)]}.
\end{equation}
The odd moments vanish. For the even moments, put $u_\pm=e^{-2a}\wtv(\rho-\rho_\pm)^2$. Then
\begin{equation}
C_{\W_\pm}(2n)=
2\,\frac{(-3a/2)^n E_a[u_\pm v^n]+(3a)^n\wfz}
        {E_a[u_\pm]+\wfz}.
\label{L-eq:C2n}
\end{equation}
Localisation about the fuzzy sphere without instantons~\cite{Asano:2012zt} gives $C(2)=6a=1/(18g^2)$. However, as $E_a[u_+]$ and $E_a[u_+v]$ are strictly positive for $g>0$, we find
\begin{equation}
\lambda_+=6a\frac{\wfz-\tfrac12 E_a[u_+ v]}{\wfz+E_a[u_+]}
<6a.
\label{L-eq:lp-below}
\end{equation}
Thus, the localisation result without instantons is incompatible with any quantum ground state for all $g>0$.

At weak coupling $\lambda_+\sim1/(18g^2)$ and $\lambda_-\to-9/2$, as expected for the fuzzy sphere and the trivial vacuum.
At strong coupling we find
\begin{equation}
\lambda_+=\frac1{24g^2}+O(g^{-3})\,,\qquad\lambda_-=-\frac32+O(g^{-3})\,.
\label{L-eq:strong}
\end{equation}
The instanton-less result thus exceeds the maximum by a factor tending to $4/3$.
The genuine ground state prepared by the fuzzy-sphere boundary has $C_{\W_{\rm F}}(2)\to-3/2$ at strong coupling after normalisation.
It shares the weak-coupling configuration of $\ket{\W_+}$ but approaches the opposite endpoint $\ket{\W_-}$.

\section{Bootstrap with localisation input}
We assign weights $1$, $2$ and $\frac32$ to $X$, $P$ and $\Theta$, respectively~\cite{Lin:2023owt,Lin:2024vvg}. The non-negativity of the norm of any state $\ket{\psi}=\sum_m c_m\mathcal O_m\ket{\Omega}$, with operators $\mathcal O_m$ of weight at most $W$, implies that the moment matrix
\begin{equation}
\mathcal{M}_{mn}=\ev{\mathcal O_m^\dagger\mathcal O_n}_\W
\end{equation}
is positive semi-definite. The moments satisfy linear relations following from the canonical algebra, the gauge constraint, $SO(3)\times SO(6)$ symmetry, stationarity ($\ev{[H,\mathcal O]}_\W=0$), and annihilation of the ground states by the supercharges. Extremising an observable subject to these conditions defines a semidefinite program (SDP).

We construct the operator basis directly from highest-weight operators of the gauge group and the $R$-symmetry by solving linear systems in exact arithmetic, avoiding the construction of the full moment matrix. We do not restrict the operators $\mathcal O_m$ to gauge singlets, since positivity also constrains gauge-invariant contractions of non-singlet operators. We exploit the same representation theory to generate the linear constraints from representative components of the supercharges and symmetry generators. 

\begin{figure*}[t]
\centering
\includegraphics[width=\textwidth]{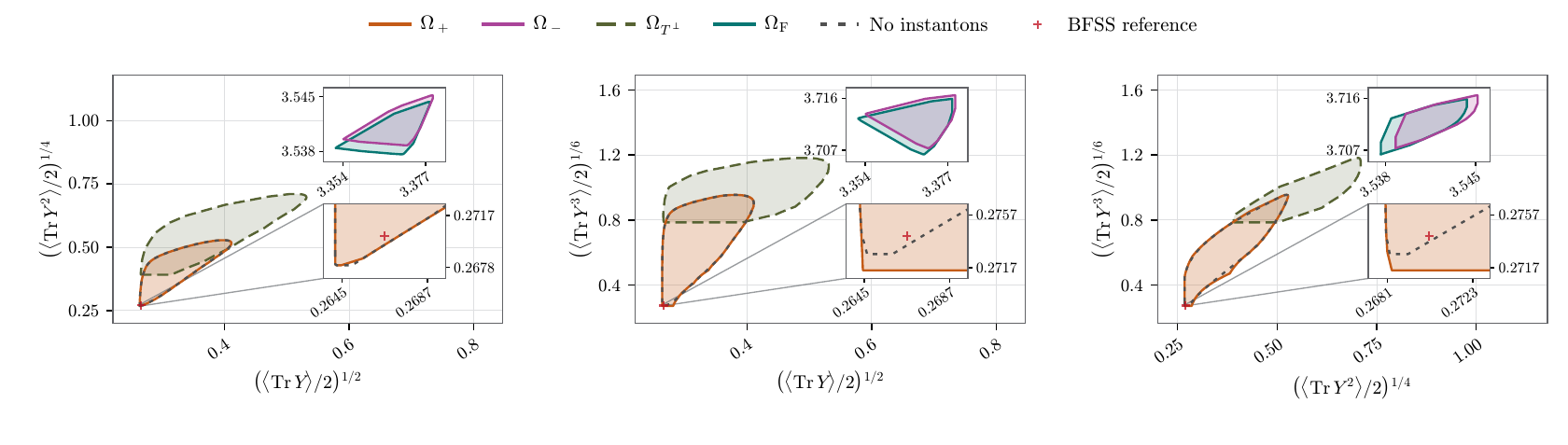}
\caption{Allowed values of ground-state moments ($Y=X^IX^I$) at $g=\ovg$, $W=4$, $n_{\rm max} = 3$. The red cross labels the BFSS result~\cite{Bajaj:2026sba,Michel:2026uce} converted in BMN units as a reference point. It is allowed by $\ket{\W_+}$ and no-instanton localisation~\cite{Asano:2012zt}, but excluded by $\ket{\W_{\rm T}^\perp}$ and $\ket{\W_{\rm F}}$. The bounds from $\ket{\W_-}$ and $\ket{\W_{\rm F}}$ are tighter but far away, thus shown in an inset.
}
\label{L-fig:island}
\end{figure*}

At $W=4$, this reduces the number of generated equations from $1.39\times10^{10}$ without symmetry reduction to $1734$. The original operator basis contains $95173$ operators, while the retained diagonal blocks, with gauge spin $j\leq2$, have a combined dimension of $707$ and a maximal dimension of $34$. Solving the linear constraints among the $1018$ invariant moments appearing in the matrix leaves $46$ free parameters (before imposing localisation input). We further reduce the SDP by removing common null directions and recession directions that leave the objective unchanged. Details are given in~\cite{bootstrap}. 

Without localisation input, the allowed region must accommodate the entire ground-state subspace, even at infinite truncation order. To select $\ket\W_\pm$, we impose
\begin{equation}
\ev{\Tr\phi^{2n}}_{\W_\pm}=C_{\W_\pm}(2n)\,,
\qquad n=1,\ldots,n_{\max},
\label{L-eq:input}
\end{equation}
with the protected correlators given by \eqref{L-eq:C2n}. 
By \eqref{L-eq:range}, $\ev{\Tr\phi^2}=\lambda_\pm$ uniquely selects $\ket{\W_\pm}$. 
At finite truncation, however, the allowed region may contain unphysical moment configurations. 
Increasing the truncation order and imposing higher protected moments\footnote{We require $n\leq W$ since moments in the SDP have weight at most $2W$. 
At $W=4$, the size bounds for $n_{\max}=3$ and $4$ agree to plotting precision at the couplings tested.} further tighten the bounds on unprotected observables.

\section{From BMN to BFSS}

With $X=g^{-1/3}\tilde X$ and $P=g^{1/3}\tilde P$, the Hamiltonian~\eqref{L-eq:H} becomes
\begin{equation}
\frac H{g^{2/3}}=H_\BFSS+\frac{H_1}{g^{2/3}}+\frac1{g^{4/3}}\Tr\!\left[\tfrac1{18}\tilde X^i\tilde X^i+\tfrac1{72}\tilde X^p\tilde X^p\right],
\label{L-eq:rescaled}
\end{equation}
where $H_\BFSS$ is the BFSS Hamiltonian with $g_{\rm YM}=1$, and $H_1$ contains the cubic term and the fermion mass. 

\emph{Restoration of $SO(9)$ invariance.} 
Now we can see why $\ket{\W_+}$ should become the BFSS ground state. 
In the BFSS units $X=g^{-1/3}\tilde X$, the protected moments are $\tilde C_\W(2n)=g^{2n/3}C_\W(2n)$. In the $SO(9)$-invariant BFSS ground state they vanish whenever they are finite. 
Its radial probability density falls as $\ell^{-10}$ at a large separation $\ell$ of the two D0-branes along the flat directions~\cite{Polchinski:1999br,Bajaj:2026sba,Michel:2026uce}, so they are finite only for $n\leq4$. 
Take $\ket{\Omega}=\cos\theta\ket{\Omega_{+}}+e^{i\varphi}\sin\theta\ket{\Omega_{-}}$ with $s\equiv\sin\theta$, then
\begin{equation}
\tilde C(2n)=\cos^2\theta\tilde C_{\Omega_{+}}(2n)+s^2\tilde{C}_{\W_-}(2n)+2s\cos\theta\cos\varphi\tilde \Gamma_n
\end{equation}
with $\Gamma_n=\bra{\Omega_{+}}\Tr\phi^{2n}\ket{\Omega_{-}},\tilde \Gamma_n=g^{2n/3}\Gamma_n$, evaluated 
using Eq.~\eqref{L-eq:Wt}. For $\ket{\W_+}$ all finite moment ($n\leq4$) tend to zero: $\tilde C_{\W_+}(2)\propto g^{-4/3}$, and $\tilde C_{\W_+}(2n)\propto g^{(2n-9)/3}$.
For $\ket{\W_-}$, $\tilde{C}_{\W_-}(2n)=O(g^{2n/3})$. Lastly, $\Gamma_n=O(g^{-3/2})$ for $n\geq2$.
Thus, in the ground space only a cone around $\ket{\W_+}$ with $\theta=o(g^{-4/3})$ can give protected correlators compatible with the BFSS ground state, and the cone shrinks to $\ket{\W_+}$ itself as $g\to\infty$.

\subsection{Bounds on unprotected moments}
Fig.~\ref{L-fig:size} shows the bootstrap bounds on the size of the ground states.
Without localisation input (gray), the allowed region accommodates the entire ground-state subspace.
With localisation input (colors), we obtain separate bounds for the two ground states.
At $g=\ovg$, we find $3.353\leq r\leq3.380$ for $\ket{\W_-}$ and $0.264\leq r\leq0.411$ for $\ket{\W_+}$.

The choice of basis in the ground-state subspace is particularly important for higher moments.
Consider instead the basis obtained by orthogonalising the ground states associated with the classical vacua, $\ket{\W_\T}$ and $\ket{\W_\T^\perp}$.
At $g=\ovg$, we find
$|\ev{\W_+|\W_\T^\perp}|^2\simeq99.986\%$ and $\ket{\W_\T^\perp}$ also has fuzzy sphere configuration at $g\to0$.
Despite this large overlap, the small admixture of $\ket{\W_-}$, whose size is parametrically larger, substantially affects the higher moments.
In particular, $C_{\W_\T^\perp}(6)=-1.8\times10^{-3}$ and the inequality $\ev{\Tr Y^3}\geq|C(6)|$, with $Y=X^IX^I$, imply a sixth radial moment at least twice the BFSS value.
The bootstrap bounds consequently exclude the BFSS moments for $\ket{\W_\T^\perp}$ but not for $\ket{\W_+}$ (Fig.~\ref{L-fig:island}).
The bounds for $\ket{\W_{\rm F}}$ also exclude the BFSS moments and are close to those for $\ket{\W_-}$, in agreement with \eqref{L-eq:strong}.
The instanton-less input gives bounds close to those for $\ket{\W_+}$, but it describes no ground state, so at larger $g$ and higher $W$ we expect its bounds to exclude the BFSS point.

\subsection{Overlap between
\texorpdfstring{$\W_+$}{Ω+} and
\texorpdfstring{$\W_{\rm BFSS}$}{ΩBFSS}}
Up to a factor $g^{1/3}$, the BMN supercharges are $\tilde Q_\alpha+g^{-2/3}\delta\tilde Q_\alpha$, where $\tilde Q_\alpha$ are the BFSS supercharges and $\delta\tilde Q_\alpha$ is linear in $\tilde X$ and in $\Theta$. We now bound the overlap of $\ket{\W_+}$ with $\ket{\W_\BFSS}$, as wavefunctions of $\tilde X$. 
First, expand the BFSS ground state in the eigenstates of the BMN Hamiltonian,
\begin{equation}
\ket{\W_\BFSS}=\alpha\ket{\W_+}+\beta\ket{\W_-}+\ket\chi\,,
\label{L-eq:expand}
\end{equation}
where $\ket\chi$ contains only excited states. Then $|\alpha|^2=1-|\beta|^2-\ev{\chi|\chi}$, and we bound the two weights $\ev{\chi|\chi}$ and $|\beta|^2$ separately. 
Three properties of $\ket{\W_\BFSS}$ are needed: it is unique, it is $SO(9)$ invariant, and the bootstrap of BFSS bounds its moments~\cite{Bajaj:2026sba}.

We bound $\ev{\chi|\chi}$ by an adaptation of the argument of Ref.~\cite{Michel:2026uce}, given in the End Matter. Since $\tilde Q_\alpha\ket{\W_\BFSS}=0$, only the mass term acts on $\ket{\W_\BFSS}$. A Hardy inequality with constant $K=1.80$, an upper value of the numerical result~\cite{supp}, extended from BFSS to BMN, and a gap of $\frac13$ above the ground states among singlets of $SO(3)\times SO(6)$ then give
\begin{equation}
\ev{\chi|\chi}\leq\frac K{32}\,\ev{(\Tr \tilde{Y})^2}_\BFSS\,g^{-4/3}\leq\frac{c_{\chi}}{g^{4/3}}\,,
\quad c_\chi=4.21\,,
\label{L-eq:chi}
\end{equation}
where $\ev{(\Tr \tilde{Y})^2}_\BFSS\leq74.75$ follows from the bounds of \cite{Bajaj:2026sba}. 
The constant $\frac K{32}\ev{(\Tr \tilde{Y})^2}_\BFSS$ does not depend on $g$, so as $g\to\infty$, $\ket{\W_\BFSS}$ lies entirely in the BMN ground-state space.

\begin{figure}[t]
\centering
\includegraphics[width=\columnwidth]{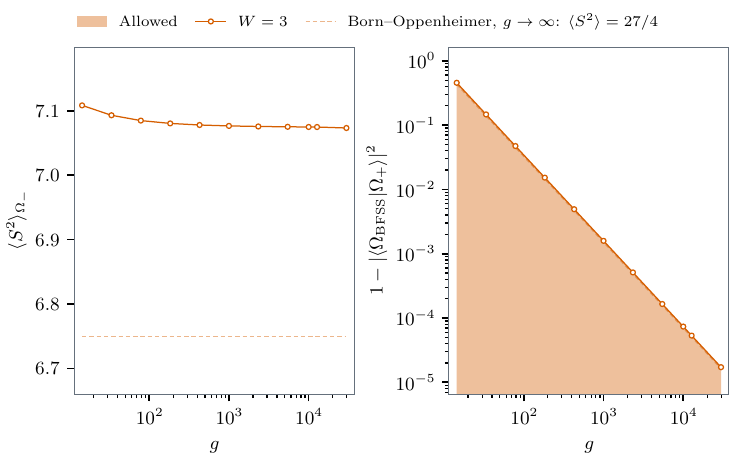}
\caption{Upper bound on $\ev{S^2}_{\W_-}$ and $1-|\ev{\W_\BFSS|\W_+}|^2$, at $W=3$. One the right plot, circles label the bound from \eqref{L-eq:chi} and~\eqref{L-eq:beta}; solid curve asymptotes to $15.858\,g^{-4/3}$, through the circles; dashed line is the same bound with $\ev{\mathcal S^2}_{\W_-}=\frac{27}4$, the limit of this method.}
\label{L-fig:overlap}
\end{figure}

Since $\ket{\W_\pm}$ are the eigenvectors of $\mathcal S$ on the ground space, Eq.~\eqref{L-eq:expand} then gives\footnote{The shift of $\mathcal{S}$ by $-\lambda_-$ adds nothing here, because $\ev{\W_-|\chi}=0$, but it removes the component of $\mathcal S\ket{\W_-}$ along $\ket{\W_-}$, so that the bound below contains the variance of $\mathcal S$ instead of $\ev{\mathcal S^2}$.}
\begin{equation}
\bra{\W_-}\mathcal S\ket{\W_\BFSS}=\beta\lambda_-+\bra{\W_-}(\mathcal S-\lambda_-)\ket\chi\,.
\end{equation}
By $SO(9)$ symmetry and Ref.~\cite{Bajaj:2026sba}, the modulus of the left-hand side is at most $\ev{\mathcal S^2}_\BFSS^{1/2}\leq c_{\mathcal{S}}\,g^{-2/3}$, with $c_{\mathcal{S}}=0.61$. The Cauchy--Schwarz inequality then gives
\begin{equation}
|\lambda_-|\,|\beta|\leq\frac{0.61}{g^{2/3}}+\sqrt{\ev{\chi|\chi}\big(\ev{\mathcal S^2}_{\W_-}-\lambda_-^2\big)}\,.
\label{L-eq:beta}
\end{equation}
Finally, an upper bound on $\ev{\mathcal S^2}_{\W_-}$ is obtained from the BMN bootstrap.
At $W=3$ we find $\ev{\mathcal S^2}_{\W_-}\leq7.08$ at $g=\ovg$, $10^3$ and $10^4$.
For two D0-branes whose relative position is in the ground state of a harmonic oscillator, $\ev{\mathcal S^2}=\frac{27}4$. Together, \eqref{L-eq:chi} and~\eqref{L-eq:beta} give
\begin{align}
&1-|\ev{\W_\BFSS|\W_+}|^2\leq c(g)\,g^{-4/3}\,,\nonumber\\
&c(g)=c_\chi+\frac{\big(c_{\mathcal S}+\sqrt{c_\chi\,(\ev{\mathcal S^2}_{\W_-}-\lambda_-^2)}\;\big)^2}{\lambda_-^2}\,.
\label{L-eq:analytic}
\end{align}
The coefficient depends on $g$ only through $\lambda_-$, which tends to $-\frac32$, and through the bootstrap bound on $\ev{\mathcal S^2}_{\W_-}$. At all the couplings that we computed, from $g=34$ to $10^4$, $c\leq15.9$, yielding $|\ev{\W_{\rm BFSS}|\W_{+}}|^2\geq \ovnummax$ at $g=10^4$, see Fig.~\ref{L-fig:overlap}. 
The overlap tends to one at strong coupling if $\ev{\mathcal S^2}_{\W_-}$ grows more slowly than $g^{4/3}$. 
The bounds in Fig.~\ref{L-fig:overlap} suggests $\ev{\mathcal{S}^2}_{\W_-}=O(g^0)$.
Let us remark that the same argument gives $|\ev{\W_{\rm BFSS}|\W_{T}^\perp}|^2\geq99.988\%$ at $g=10^4$, highlighting the greater sensitivity of the moment bounds.

\subsection{The BMN bound state postulate}
The evidences for \eqref{L-eq:main} also support the bound state postulate 
of Ref.~\cite{Komatsu:2024vnb} for $N=2$, which states that one BMN ground state is the BFSS ground state, slightly deformed by the harmonic trap, with the centre of mass in the trap ground state.

As for the other ground state $\W_-$, it also agrees with the expected picture. At strong coupling, \eqref{L-eq:C2n} gives
\begin{equation}
C_{\W_-}(2n)=2\,(2n-1)!!\,\big(-\tfrac34\big)^n+O(g^{-3})
\label{L-eq:twoD0}
\end{equation}
for every $n$.
These are the moments of two D0-branes whose relative position is a supersymmetric harmonic oscillator~\cite{Komatsu:2024vnb}. 
A ground state with a weight $\cos^2\theta$ on $\ket{\W_+}$ has $C_\W(2)=\lambda_-+(\lambda_+-\lambda_-)\cos^2\theta$, which tends to $-\frac32(1-\cos^2\theta)$ by \eqref{L-eq:strong}. 
Thus, $\ket{\W_-}$ is the only direction in the ground space which reproduce the correct moments.
The size bounds support this picture (Fig.~\ref{L-fig:size}), with the brane separation growing as $g^{1/3}$ in BFSS units.
Consistently, Eqs.~\eqref{L-eq:chi} and~\eqref{L-eq:beta} bound its squared overlap with the BFSS ground state by $0.006\%$ at $g=\ovgmax$, as expected for a state that becomes a scattering state.

\section{Outlook}
Beyond $N=2$ BMN, we expect the combination of localisation and bootstrap to apply widely to supersymmetric matrix quantum mechanics. The need for localisation and its availability have the same origin. Supersymmetry makes the ground states exactly degenerate, so the bootstrap alone cannot tell them apart. But supersymmetry also opens the door to localisation, which can. We further develop these ideas in~\cite{bootstrap}.
 
In the BMN model itself, the bootstrap with localisation input can be set up at any $N$, once the instanton corrections to localisation are known. 
For every finite $N$ we have derived them analytically. The result confirms the form suggested by a proposed relation to a three-dimensional gauge theory~\cite{Komatsu:2026tpi}, and will appear in Ref.~\cite{BMN_instanton}. 
A natural target is the M-theory limit, where $N\to\infty$ at fixed $g^2/N^3$.

\section{Acknowledgments}
We thank Nadav Drukker, Shota Komatsu, Henry Lin, Adrien Martina, João Penedones, Silviu Pufu, Antoine Vuignier and Zechuan Zheng for helpful discussions.
We thank Ayla Rossboth for collaboration at the early stage of this project.
Part of the numerical calculations was performed using the facilities of the Scientific IT and Application Support Center (SCITAS) of EPFL. 
We thank João Penedones for providing access to these computational resources.
JM was supported by FCT - Funda\c{c}\~ao para a Ci\^encia e Tecnologia, I.P., through doctoral grant 2021.04743.BD \href{https://doi.org/10.54499/2021.04743.BD}{https://doi.org/10.54499/2021.04743.BD}. JM also thanks the Centro de F\'isica do Porto, funded by FCT through Strategic Funding UIDB/04650/2020. JVB is
supported by the FCT grants 2024.00230.CERN and 2023.17511.ICDT.  This project has also received funding from the European Union's Horizon Europe research and innovation programme under the Marie Sk{\l}odowska-Curie grant agreement No. 101182937 (HeI).
XZ is supported by the European Research Council (ERC) under the European Union's Horizon Europe research and innovation programme (grant agreement No. 101231994, HARMONICON). 
ChatGPT Astra 6 and Claude Code Opus 5.5 were used in assistance with analytic computations of the instanton corrections in the supplement, verified by the authors and independent agents, and the manuscript preparation.

\bibliography{support/refs}

\clearpage
\onecolumngrid
\begin{center}\textbf{\large End Matter}\end{center}
\twocolumngrid
\emph{Appendix A: The instanton computation.}---We outline the derivation of \eqref{L-eq:Wt}. The details are in the Supplemental Material~\cite{supp}.

\emph{Method.} The derivation is a variant of supersymmetric localisation~\cite{Pestun:2007rz,Asano:2012zt} in the Hamiltonian formalism. The ends of the time interval are quantum states, so the properties that make the amplitudes independent of $\zeta$ are operator statements: the localising charge annihilates the boundary states, and the deformed evolution transports it. These statements replace off-shell supersymmetry, auxiliary fields and ghosts. We then compute the locus and the one-loop factors in the Lagrangian formalism, with the Gel'fand--Yaglom method for the determinants. Related ideas are the operator deformation of Ref.~\cite{Witten:1982im} and the localisation of the gluing of supersymmetric states in Ref.~\cite{Dedushenko:2018gluing2}. Boundary conditions of another kind, related to graviton scattering, were recently used to localise the BFSS model~\cite{Asano:2026loc}. To our knowledge the combination used here is new~\cite{supp}.

\emph{Boundary states.} We split the supercharges as $Q=Q^++Q^-$, with
\begin{equation}
Q^\pm=\Pi^\pm Q\,,\qquad\Pi^\pm=\tfrac12\big(1\pm i\gamma^{123}\big)\,.
\label{L-eq:Qpm}
\end{equation}
Each of $Q^\pm$ has eight independent components, $Q^-_\alpha=(Q^+_\alpha)^\dagger$, and $[H,Q^\pm_\alpha]=\pm\frac1{12}Q^\pm_\alpha$. We look for states that all the $Q^+$ annihilate. The first is
\begin{equation}
\ket\T=(12\pi)^{-9/4}\,\delta^{(9)}(X^i)\,e^{-\frac1{12}\Tr X^pX^p}\ket{0}\,,
\label{L-eq:T}
\end{equation}
where $\delta^{(9)}(X^i)=\prod_{i,a}\delta(X^i_a)$ is the delta function in the nine real components of the three traceless matrices $X^i=X^i_a\sigma^a/\sqrt2$, and $\ket0$ is the fermion state annihilated by all $\Theta^+=\Pi^+\Theta$. The second, denoted as $\ket{\F}$, is supported on matrices of the form
\begin{equation}
X^i=\mathsf r\,S^{ij}\,\frac{\sigma^j}{\sqrt2}\,,\qquad\mathsf r>0\,,\quad S\in SO(3)\,.
\label{L-eq:cone}
\end{equation}
We call this set the cone. It contains the fuzzy sphere, at $\mathsf r=\mathsf r_*=1/(3\sqrt2\,g)$, with all its rotations, and the instanton paths from it to the trivial vacuum at $\mathsf r=0$. The instanton of Ref.~\cite{Yee:2003ge} is the curve $S=1$, $\mathsf r(\tau)=\mathsf r_*/(1+e^{(\tau-\tau_0)/3})$, centred at the time $\tau_0$. Explicitly,
\begin{align}
\ket\F={}&\mathcal N_\F\int d\mathrm{vol}\;\mathsf r^2e^{\mathcal W(\mathsf r)}\,e^{-\frac12(\frac16+\sqrt2g\mathsf r)\Tr X^pX^p}e^{\mathcal P}\ket{8_S}\ket X\,,\nonumber\\
&\hspace{1.8cm}
\mathcal W(\mathsf r)=\tfrac12\mathsf r^2-\sqrt2\,g\,\mathsf r^3\,,
\label{L-eq:F}
\end{align}
where $X^i$ is given by \eqref{L-eq:cone}, $d\mathrm{vol}\propto\mathsf r^3d\mathsf r\,dS\,d^{18}X^p$ is the volume element of the cone, with the Haar measure $dS$, and $\ket X$ is the position eigenstate. The fermion state $\ket{8_S}$ fills the eight fermion modes that rotate with $S$, and $\mathcal P$, a bilinear in these modes that is linear in $X^p$, empties them in pairs. The constant $\mathcal N_\F$, $\mathcal P$ and the proof that $Q^+\ket\F=0$ are in Ref.~\cite{supp}. In the five directions normal to the cone, $\ket\F$ is a delta function. The superpotential $\mathcal W$, whose gradient flow is the instanton, increases from $\mathcal W(0)=0$ to $\mathcal W(\mathsf r_*)=a$ and then decreases. So the weight $e^{\mathcal W}$ is largest at the fuzzy sphere. We include the factor $e^{-a}=e^{-\mathcal W(\mathsf r_*)}$ in $\mathcal N_\F$, so that the exponential weight of $\ket\F$ is one at the fuzzy sphere and $e^{-a}$ at the trivial vacuum. As $g\to0$, $a\to\infty$ and $\ket\F$ concentrates on the fuzzy sphere and its rotations, while $\ket\T$ lies at the trivial vacuum at every $g$. This is the origin of the labels. Both states are distributions. A short Euclidean evolution makes them normalisable, and they remain annihilated by $Q^+$.

\begin{figure}[t]
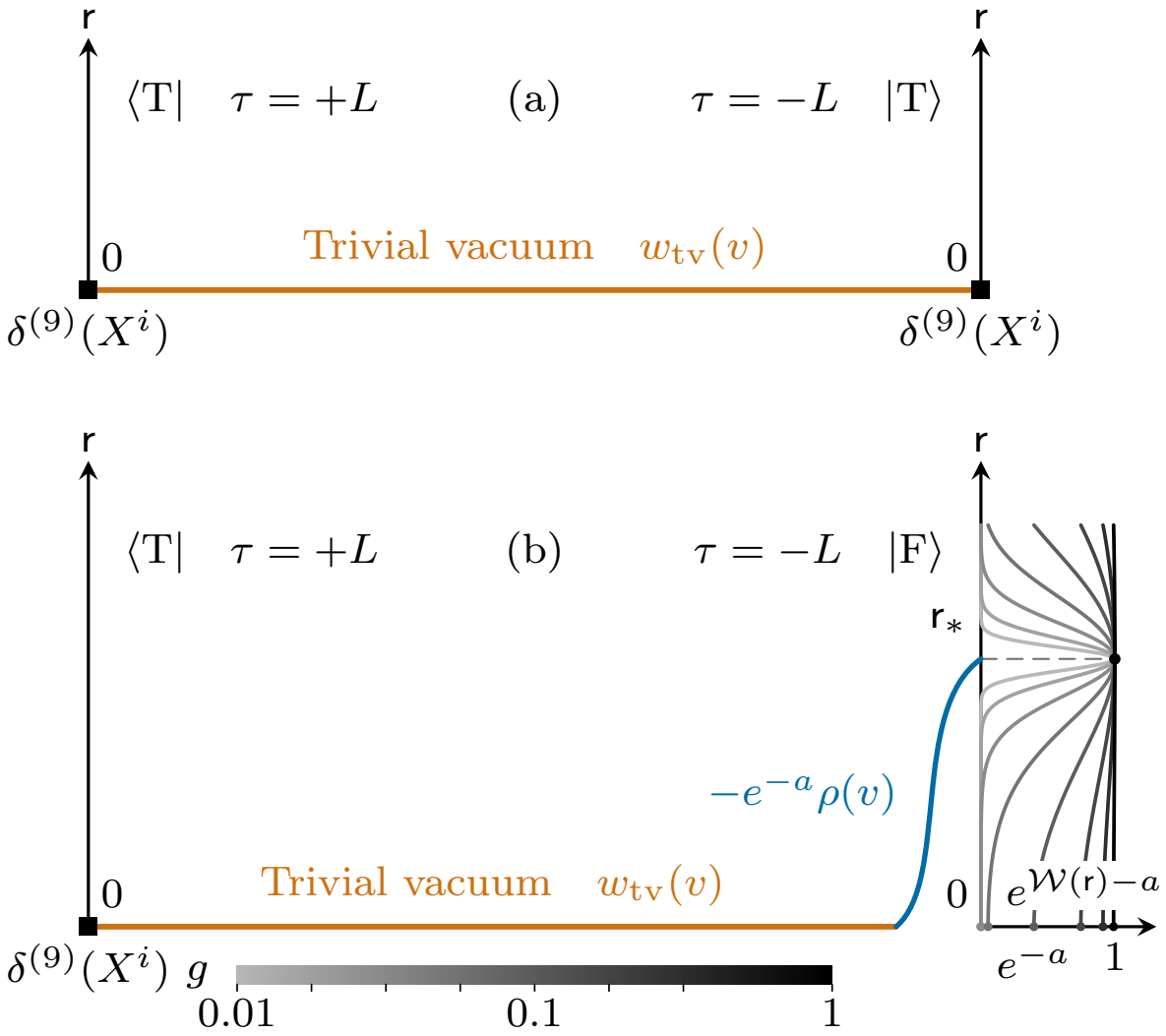

\centering
\begin{boundarydiagram}
  \begin{scope}[yshift=4.28cm,y=2.65cm]
    \panelEnds{a}{.48}{\T}{\T}
    \trivialFamily{-3}{3}
    \trivialEnd{-1}{.64}
    \trivialEnd{1}{.64}
  \end{scope}
  \begin{scope}[yshift=0cm]
    \panelEnds{b}{1.40}{\T}{\F}
    \trivialFamily{-3}{2.43}
    \trivialEnd{-1}{1.74}
    \fuzzyEnd{1}
  \end{scope}
  \profileKey
\end{boundarydiagram}
\caption{The remaining entries of Eq.~\eqref{L-eq:Wt}. The state $\ket\T$ fixes $X^i=0$ (black square), so only the trivial-vacuum family contributes. Its weight is multiplied by (a) $1$ and (b) $-e^{-a}\rho(v)$. The curves in (b) show the same boundary weights as in Fig.~\ref{L-fig:boundary-weights} for $0\leq\mathsf r/\mathsf r_*\leq1.5$.}
\label{L-fig:other-weights}
\end{figure}

\emph{Localisation.} The localising charge depends on time, because the supercharges do not commute with $H$. It is $Q(\tau)=\varepsilon_+(\tau)^\top Q^-+\varepsilon_-(\tau)^\top Q^+$, with $\varepsilon_\pm(\tau)=e^{\pm\tau/12}\varepsilon_{0\pm}$ where the constant spinors $\varepsilon_{0\pm}$ are eigenspinors of $\gamma^{123}$, $i\gamma^{123}\varepsilon_{0\pm}=\pm\varepsilon_{0\pm}$. 
The charge $Q(0)$ commutes with $\phi$. 
At finite $L$, the charge at each end contains a second component of relative size $e^{-L/6}$. We therefore modify the boundary states defined above. We denote the states at $\tau=-L$ by $\ket{\T_-}$ and $\ket{\F_-}$, and those at $\tau=+L$ by $\ket{\T_+}$ and $\ket{\F_+}$. The modification rotates the $X_3$ and $X_8$ directions and changes the Gaussian weights (Supplemental Material~\cite{supp}). For $\mathrm B=\T,\F$, the resulting states satisfy
\begin{equation*}
Q(-L)\ket{\mathrm B_-}=0\,,\quad \bra{\mathrm B_+}Q(L)=0\,,\quad
\lim_{L\to\infty}\ket{\mathrm B_\pm}=\ket{\mathrm B}\,.
\end{equation*}
The evolution carries the charge of one time into that of another,
\begin{equation}
Q(\tau_2)\,e^{-(\tau_2-\tau_1)H}=e^{-(\tau_2-\tau_1)H}\,Q(\tau_1)\,.
\label{L-eq:intertwine}
\end{equation}
With these properties, the amplitudes of $\Tr e^{t\phi}$ between boundary states do not depend on the strength $\zeta$ of the $Q$-exact localising term of Ref.~\cite{Asano:2012zt}. The argument is in the Supplemental Material~\cite{supp}.

As $\zeta\to\infty$ at fixed $L$, two families of configurations survive. Figures~\ref{L-fig:boundary-weights} and~\ref{L-fig:other-weights} show their contributions to each entry of \eqref{L-eq:Wt} using the limiting boundary states. In the first family, all matrices vanish except
\begin{equation}
X_9=\frac{M}{\cosh(\tau/6)}\,,\qquad v\equiv36g^2\,\Tr M^2\,,
\label{L-eq:family}
\end{equation}
with $M$ constant, hermitian and traceless. As $L\to\infty$, the weight of this family tends to $e^{-av}$, and the fluctuations give the factor $\wtv(v)$ between $\bra{\T_+}$ and $\ket{\T_-}$, as in Ref.~\cite{Asano:2012zt}.
The eigenvalues of $\phi$ are $\pm i\sqrt{3av/2}$, which gives the cosine. 

Consider now the amplitude from $\ket{\F_-}$ to $\bra{\T_+}$. The cone meets the trivial-vacuum family at $\mathsf r=0$. In the integral near $\mathsf r=0$, the initial boundary state supplies a factor $\Tr X_9^2(-L)=\Tr M^2/\cosh^2(L/6)$, which vanishes as $L\to\infty$. The fermion contractions supply a factor $\cosh^2(L/6)$, which cancels the denominator. The resulting overlap multiplies the integrand by $-e^{-a}\rho(v)$. The same factor occurs for a fuzzy-sphere state at the final end. The factor $e^{-a}$ is the weight of $\ket\F$ at the trivial vacuum, and the rest of the normalisation and the phase of $\ket\F$ fix $-\rho\to-1$ at large $v$.

The second family exists only between $\bra{\F_+}$ and $\ket{\F_-}$, and it tends to the fuzzy sphere as $L\to\infty$. There $\phi$ has eigenvalues $\pm\sqrt{3a}$. The limiting weight at each end is $e^{\mathcal W(\mathsf r_*)-a}=1$, so $\wfz$ has no exponential factor. The power $a^{3/2}$ follows from the dependence on $g$ of the Gaussian fluctuations and of the normalisation of $\ket\F$. This dependence on $g$ is exact within the Gaussian evaluation at $\zeta\to\infty$. The remaining constant does not depend on $g$, so we can fix it by the norm of the fuzzy-sphere state at weak coupling.

\emph{Appendix B: Proof of Eq.~\eqref{L-eq:chi}.}---Details are in Ref.~\cite{supp}.

\emph{Gap.} The state $\ket{\W_\BFSS}$ is $SO(9)$ invariant, so $\ket\chi$ contains only singlets of $SO(3)\times SO(6)$. Every such singlet with $E>0$ has $E\geq\frac13$, by the unitarity of $SU(2|4)$~\cite{Dasgupta:2002ru}. The lowest state of a multiplet has $12E=a_1+2a_2+3a_3+4a_4-2a_5$ with Dynkin labels $a_k$, and $a_4\geq a_5+1$ or $a_4=a_5=0$. In the first case $E\geq\frac13$. In the second, $12E$ and the $SU(4)$ quadrality agree at the lowest state, and each supercharge adds one to both, so a singlet has $12E\in4\mathbb Z$.

\emph{Hardy inequality.} The operator $H^{-1}$ in the proof below is large on states of low energy, which can spread over a large distance. We control it by
\begin{equation}
\bra\eta H\ket\eta\geq\frac1K\,\bra\eta (\Tr Y)^{-1}\ket\eta\,,\qquad Y=X^IX^I,
\label{L-eq:hardy}
\end{equation}
for all states $\ket\eta$ that transform like $Q_\alpha$ under $SO(3)\times SO(6)$. 
Ref.~\cite{Michel:2026uce} constructs operators $\tau^{IJ}_\alpha$, linear in $X$ and in $\Theta$, with $\sum_\alpha\{\tilde Q_\alpha,\tau^{IJ}_\alpha\}=J_{IJ}$, the generator of rotations.
This remains true for the BMN supercharges: the mass term of $Q_\alpha$ adds traces of an odd number, at most seven, of different $\gamma$ matrices, which vanish. On states that transform like $Q_\alpha$, the generators of $SO(3)\times SO(6)$ have a nonzero Casimir. 
The inverse radius enters only now: the anticommutator of $Q_\alpha$ with $(\Tr Y)^{-1}\tau^{IJ}_\alpha$, summed over $\alpha$, is $(\Tr Y)^{-1}J_{IJ}$ plus $\sum_\alpha[Q_\alpha,(\Tr Y)^{-1}]\tau^{IJ}_\alpha$, and this commutator is $(\Tr Y)^{-2}$ times an operator linear in $X$ and $\Theta$. The Cauchy--Schwarz inequality then gives \eqref{L-eq:hardy}.
The worst case over the Gram matrix of the states $X^I\Theta(\Tr Y)^{-1}\ket\eta$ is a small semidefinite program. Two independent codes give $K$ between $1.786$ and $1.80$, independent of $g$, and we use the upper value $K=1.80$.

\emph{Assembly.} The projectors $\Pi^\pm$ of \eqref{L-eq:Qpm} are hermitian, $\Pi^+\Pi^-=0$ and $\Pi^++\Pi^-=1$, so $\sum_\alpha\big(\Vert OQ^+_\alpha\psi\Vert^2+\Vert OQ^-_\alpha\psi\Vert^2\big)=\sum_\alpha\Vert OQ_\alpha\psi\Vert^2$ for every operator $O$ and state $\psi$. Write $\ket\chi=\sum_{E\geq1/3}\ket{\chi_E}$ in eigenstates of $H$. Then $16E\ev{\chi_E|\chi_E}=\sum_\alpha\big(\Vert Q^+_\alpha\chi_E\Vert^2+\Vert Q^-_\alpha\chi_E\Vert^2\big)$. The state $Q^+_\alpha\ket{\chi_E}$ has the energy $E+\frac1{12}\leq\frac54E$, and $Q^-_\alpha\ket{\chi_E}$ has $E-\frac1{12}<E$. The sum over $E$, with $Q_\alpha\ket{\W_\pm}=0$, gives
\begin{align}
\ev{\chi|\chi}\leq\frac1{16}\sum_\alpha\Big[&\tfrac54\bra{\W_\BFSS}Q^-_\alpha H^{-1}Q^+_\alpha\ket{\W_\BFSS}\nonumber\\
&+\bra{\W_\BFSS}Q^+_\alpha H^{-1}Q^-_\alpha\ket{\W_\BFSS}\Big].
\end{align}
Eq.~\eqref{L-eq:hardy} and the Cauchy--Schwarz inequality give $\bra\eta H^{-1}\ket\eta\leq K\bra\eta\Tr Y\ket\eta$ on these states. Only the mass term of $Q_\alpha$ acts on $\ket{\W_\BFSS}$, so by $SO(9)$ symmetry $\sum_\alpha\Vert(\Tr Y)^{1/2}Q_\alpha\W_\BFSS\Vert^2=\frac49\ev{(\Tr Y)^2}_\BFSS$. Its parts with $Q^+$ and $Q^-$ differ by no $SO(9)$ singlet, so each is $\frac29\ev{(\Tr Y)^2}_\BFSS$. With $\ev{(\Tr Y)^2}_\BFSS=g^{-4/3}\ev{(\Tr \tilde{Y})^2}_\BFSS$, this is \eqref{L-eq:chi}.

\clearpage
\onecolumngrid
\setcounter{equation}{0}
\setcounter{section}{0}
\setcounter{subsection}{0}
\setcounter{subsubsection}{0}
\setcounter{figure}{0}
\setcounter{table}{0}

\renewcommand{\theequation}{S\arabic{equation}}
\renewcommand{\thesection}{S\arabic{section}}
\renewcommand{\thetable}{S\Roman{table}}
\renewcommand{\thefigure}{S\arabic{figure}}
\renewcommand{\thesubsection}{\Alph{subsection}}

\def\theHequation{SM.\arabic{equation}}
\def\theHsection{SM.\arabic{section}}
\def\theHsubsection{\theHsection.\arabic{subsection}}
\def\theHsubsubsection{\theHsubsection.\arabic{subsubsection}}
\def\theHfigure{SM.\arabic{figure}}
\def\theHtable{SM.\arabic{table}}

\setcounter{secnumdepth}{2}

\begin{center}
  {\Large\bfseries \supplementtitle\par}
  \medskip
  {\normalsize \bmnAuthorList\par}
\end{center}

This document has three parts. The first part, Secs.~\ref{S-sec:method}--\ref{S-sec:adhm}, derives the matrix $W_t$ of $\Tr e^{t\phi}$ between two ground states of the $N=2$ BMN model, Eqs.~\lettereqref{L-eq:Wt} and \lettereqref{L-eq:wrho} of the Letter. The second part, Sec.~\ref{S-sec:overlap}, proves the bounds on the overlap with the BFSS ground state, Eqs.~\lettereqref{L-eq:chi} and \lettereqref{L-eq:beta} of the Letter, and gives the numbers behind Eq.~\lettereqref{L-eq:analytic}. The third part supports two further statements of the Letter. Section~\ref{S-sec:pert} gives the perturbative size that Fig.~\letterref{L-fig:size} of the Letter compares with the bootstrap bounds. Section~\ref{S-sec:mixed} shows that mixed ground states do not change our results: the inputs $C(2)$ and $C(4)$ select each ground state that we use as input uniquely among all density matrices on the ground space.

Section~\ref{S-sec:method} first compares our method with standard supersymmetric localisation. The derivation then has seven steps. Section~\ref{S-sec:setup} gives the supercharges and the spinor of the localising supercharge. Section~\ref{S-sec:states} defines the two boundary states and shows that eight supercharges annihilate them. Section~\ref{S-sec:ward} adds the localising term, and shows that the amplitudes do not depend on its strength $\zeta$. Section~\ref{S-sec:locus} finds the configurations that survive the limit $\zeta\to\infty$. They form two families. Sections~\ref{S-sec:first} and \ref{S-sec:second} compute the contribution of each family. Section~\ref{S-sec:assembly} assembles the result. Section~\ref{S-sec:premises} lists what we assume and what we have checked. Section~\ref{S-sec:adhm} compares the result with a three-dimensional ADHM theory.

\section{Relation to standard localisation}
\label{S-sec:method}

Our derivation is a variant of supersymmetric localisation~\cite{Pestun:2007rz,Asano:2012zt}. It differs in one respect: the ends of the time interval are quantum states, not classical vacua. This section explains why this difference requires the Hamiltonian formalism, maps each step of the standard method to ours, and compares the method with related work.

\emph{What needs the Hamiltonian formalism.} In the standard method the amplitudes do not depend on the strength of the localising term, because the action and the measure of the path integral are invariant under an off-shell supersymmetry. Off-shell closure of the algebra needs auxiliary fields, and the gauge fixing needs BRST ghosts. The boundary condition is that the fields decay to one classical vacuum as $\tau\to\pm\infty$. Our boundary conditions are quantum states at the finite times $\tau=\pm L$, and the properties that we need are operator statements:
\begin{itemize}
\item $Q(-L)$ annihilates the initial states and $Q(L)^\dagger$ annihilates the final states, Eq.~\eqref{S-eq:closed};
\item $Q(\tau)^2$ is a gauge transformation plus a rotation, Eq.~\eqref{S-eq:Qsq}, so on gauge-invariant states it commutes with the localising term;
\item therefore the deformed evolution $U_\zeta$ transports $Q(\tau)$, Eq.~\eqref{S-eq:transport}.
\end{itemize}
Together they give the independence of $\zeta$, Eq.~\eqref{S-eq:ward}, with no auxiliary fields, no ghosts and no off-shell closure. We work in temporal gauge and impose the Gauss law on the states, so there is no gauge fixing in the bulk that needs ghosts. The limit $L\to\infty$, which projects the boundary states onto ground states, is also an operator statement.

\emph{What does not need it.} Once the deformed Hamiltonian $H_\zeta$ is fixed, each amplitude is an ordinary Euclidean path integral, with the wave functions of the boundary states as weights at the ends. We compute the locus, the classical weight and the Gaussian fluctuations in the Lagrangian formalism. The Legendre transformation of Sec.~\ref{S-sec:ward} only translates the localising term from one formalism to the other. The transport of the fermions, Eq.~\eqref{S-eq:Ftransport}, is an operator shortcut: a fermionic path integral with the boundary conditions of the states computes the same matrix element.

\emph{Dictionary.} Table~\ref{S-tab:dictionary} maps each step of the standard method to the corresponding step here. The one-loop factors are an example. In Ref.~\cite{Asano:2012zt} they follow from the kernel and the cokernel of a first-order operator, with an index computation that uses the decay at $\tau\to\pm\infty$. We use the Gel'fand--Yaglom method instead, Eq.~\eqref{S-eq:Db}, because it applies to any linear boundary conditions at finite $L$.
\begin{table}[h]
\caption{The steps of standard localisation~\cite{Pestun:2007rz,Asano:2012zt} and the corresponding steps of this work.}
\label{S-tab:dictionary}
\begin{ruledtabular}
\begin{tabular}{ll}
Standard localisation & This work\\
\hline
off-shell supersymmetry, auxiliary fields & operator algebra on states, Eqs.~\eqref{S-eq:closed} and \eqref{S-eq:transport}\\
BRST symmetry and ghosts & temporal gauge and the Gauss law on states\\
$t\,QV$ added to the action & $\{Q(\tau),Y_\zeta\}$ added to $H$\\
decay to a classical vacuum at $\tau\to\pm\infty$ & boundary states at $\tau=\pm L$\\
index of a first-order operator & Gel'fand--Yaglom determinant, Eq.~\eqref{S-eq:Db}\\
\end{tabular}
\end{ruledtabular}
\end{table}

\emph{Related work.} The operator form of a $Q$-exact deformation goes back to Witten's deformation of supersymmetric quantum mechanics by a Morse function~\cite{Witten:1982im}. Dedushenko~\cite{Dedushenko:2018gluing1,Dedushenko:2018gluing2} localises the gluing of two states that a supercharge annihilates. He treats boundary conditions as Lagrangian submanifolds of phase space, integrates out the auxiliary fields before he chooses the boundary conditions, and imposes the Gauss law on wave functions. We use the same principles. But his localisation acts on the finite-dimensional pairing of two states at one time, with supercharges that commute with $H$, and gives finite-dimensional determinants. Ours acts on the evolution over a finite interval, with a supercharge that depends on $\tau$, and gives functional determinants. Asano, Ishiki and Murayama~\cite{Asano:2026loc} localise the BFSS model on a half line with boundary conditions related to graviton scattering. These are classical conditions on the fields, with boundary terms in the action, not quantum states.

To our knowledge the combination used here is new:
\begin{itemize}
\item quantum boundary states, not classical vacua, that a localising charge which depends on time annihilates at finite $L$;
\item a localising term defined as an operator anticommutator, so that the independence of $\zeta$ needs no auxiliary fields, no ghosts and no off-shell closure;
\item the instanton mixing, which follows from the overlap of these states with the locus;
\item one-loop factors from the Gel'fand--Yaglom method, with the boundary conditions of these states.
\end{itemize}

\section{Set-up}
\label{S-sec:setup}

\subsection{Model and supercharges}

We use the conventions of the Letter. Energies and times are in units of $\mu$ and $1/\mu$, $N=2$, and all matrices are traceless. We expand every matrix in $T_\ca=\sigma_\ca/\sqrt2$, with a colour index $\ca=1,2,3$. So $X^I=X_{I\ca}T_\ca$, $\Tr X^IX^J=X_{I\ca}X_{J\ca}$ and $[T_\ca,T_\cb]=i\sqrt2\,\epsilon_{\ca\cb\cc}T_\cc$. Repeated indices are summed. There are $27$ bosonic coordinates $X_{I\ca}$, with momenta $P_{I\ca}=-i\partial/\partial X_{I\ca}$, and $48$ hermitian fermions with
\begin{equation}
\{\Theta_{\ca\alpha},\Theta_{\cb\beta}\}=\delta_{\ca\cb}\delta_{\alpha\beta}\,.
\end{equation}
The $\gamma^I$ are real symmetric $16\times16$ matrices with $\{\gamma^I,\gamma^J\}=2\delta^{IJ}$ and $\gamma^1\gamma^2\cdots\gamma^9=1$. We write $\gamma^{IJ\cdots}$ for antisymmetrised products. The sixteen hermitian supercharges are
\begin{equation}
Q_\alpha=\Tr\Big[\Big(P^I\gamma^I-\tfrac13X^i\gamma^i\gamma^{123}-\tfrac16X^p\gamma^p\gamma^{123}-\tfrac{ig}2[X^I,X^J]\gamma^{IJ}\Big)\Theta\Big]_\alpha\,.
\label{S-eq:Q}
\end{equation}
They satisfy $\sum_\alpha Q_\alpha Q_\alpha=16H$ with the Hamiltonian of Eq.~\lettereqref{L-eq:H} of the Letter. So $H\geq0$, and a ground state with $H=0$ is annihilated by all $Q_\alpha$. 
The anticommutators $\{Q_\alpha,Q_\beta\}$ also contain the generators of $SO(3)\times SO(6)$ and of the gauge group~\cite{Kim:2002if},
\begin{equation}
\{Q_\alpha,Q_\beta\}=2\delta_{\alpha\beta}H-\tfrac13\big(\gamma^{123}\gamma^{ij}\big)_{\alpha\beta}M^{ij}+\tfrac16\big(\gamma^{123}\gamma^{pq}\big)_{\alpha\beta}M^{pq}+(\text{gauge generators})\,,
\label{S-eq:susy-alg}
\end{equation}
where $M^{ij}$ and $M^{pq}$ are the generators of $SO(3)$ and $SO(6)$, and the last term vanishes on gauge-invariant states. A ground state is annihilated by all $Q_\alpha$, and the matrices $\gamma^{123}\gamma^{ij}$ and $\gamma^{123}\gamma^{pq}$ are linearly independent. So a gauge-invariant ground state is an $SO(3)\times SO(6)$ singlet.
The spectrum of $H$ is discrete. 
For every $g>0$ there are two ground states~\cite{Dasgupta:2002ru}.

As in Eq.~\lettereqref{L-eq:Qpm} of the Letter, we split $Q=Q^++Q^-$ with $Q^\pm=\Pi^\pm Q$ and $\Pi^\pm=\frac12(1\pm i\gamma^{123})$. Since $\gamma^{123}$ is real and antisymmetric, $\Pi^\pm$ are hermitian projectors of rank eight, $(\Pi^\pm)^\top=\Pi^\mp$, and $Q^-_\alpha=(Q^+_\alpha)^\dagger$. 
For a complex spinor $\xi_\pm$ with $i\gamma^{123}\xi_\pm=\pm \xi_\pm$, this gives $\xi_\pm^\top Q=\xi_\pm^\top Q^\mp$. 
On gauge-invariant states,
\begin{equation}
[H,Q^\pm_\alpha]=\pm\tfrac1{12}Q^\pm_\alpha\,.
\label{S-eq:shift}
\end{equation}
So $Q^+$ raises the energy by $\frac1{12}$, and $Q^-$ lowers it.

\subsection{The localising supercharge}

Let $\vep_0$ be a spinor with $\vep_0^\dagger\vep_0=1$ and
\begin{equation}
i \gamma^{123}\vep_0=\vep_0\,,\quad\ \gamma^{89}\vep_0=i\vep_0\,,\quad\ \vep_0^*=\gamma^9\vep_0\,,\quad\ \gamma^{12}\vep_0=\gamma^{47}\vep_0\,,\quad\ \gamma^{23}\vep_0=\gamma^{45}\vep_0\,,\quad\ \gamma^{31}\vep_0=\gamma^{46}\vep_0\,.
\label{S-eq:e0}
\end{equation}
These conditions fix $\vep_0$ up to a sign. The last three say that $\vep_0$ is invariant under a rotation of $(X_1,X_2,X_3)$ together with a rotation of $(X_4,\ldots,X_7)$. We define
\begin{equation}
\vep_\pm(\tau)=e^{\pm\tau/12}\,\vep_{0\pm}\,,\quad\vep_{0+}=\vep_0\,,\quad\vep_{0-}=-\gamma^{38}\vep_0\,,\qquad\vep=\vep_++\vep_-\,,\qquad Q(\tau)=\vep(\tau)^\top Q\,.
\label{S-eq:eps}
\end{equation}
Here $\vep_{0-}$ has the opposite eigenvalue of $\gamma^{123}$. So $Q(\tau)=\vep_+(\tau)^\top Q^-+\vep_-(\tau)^\top Q^+$, as in the Letter. Up to the growing factor $e^{\vert\tau\vert/12}$, it approaches a component of $Q^+$ in the infinite past and a component of $Q^-$ in the infinite future:
\begin{equation}
e^{-\vert\tau\vert/12}\,Q(\tau)\to\vep_{0-}^\top Q^+\quad(\tau\to-\infty)\,,\qquad e^{-\vert\tau\vert/12}\,Q(\tau)\to\vep_{0+}^\top Q^-\quad(\tau\to+\infty)\,,
\label{S-eq:Qlimits}
\end{equation}
and the other term is smaller by $e^{-\vert\tau\vert/6}$. This is the supercharge of Ref.~\cite{Asano:2012zt} in our conventions.
Ref.~\cite{Komatsu:2024ydh} uses the same construction for the polarised IKKT matrix integral. Its explicit $\gamma$ matrices (Appendix A there) are real and symmetric and have $\gamma^1\cdots\gamma^9=1$, and they agree with our conventions.
We need four of its properties.

(i) By Eq.~\eqref{S-eq:shift}, the Euclidean evolution carries the charge of one time into that of another. This is Eq.~\lettereqref{L-eq:intertwine} of the Letter,
\begin{equation}
Q(\tau_2)\,e^{-(\tau_2-\tau_1)H}=e^{-(\tau_2-\tau_1)H}\,Q(\tau_1)\,.
\label{S-eq:intertwine}
\end{equation}

(ii) Only the term with $P^I$ in Eq.~\eqref{S-eq:Q} fails to commute with a function of the $X^I$. Hence $[Q(\tau),c_IX_{I\ca}]=-i(c_I\gamma^I\vep)^\top\Theta_\ca$. From Eq.~\eqref{S-eq:e0} one finds
\begin{equation}
\Big(\gamma^3-i\cosh\tfrac\tau6\,\gamma^9-\sinh\tfrac\tau6\,\gamma^8\Big)\vep(\tau)=0\,.
\label{S-eq:null}
\end{equation}
So $Q(\tau)$ commutes with $X_3-i\cosh\frac\tau6X_9-\sinh\frac\tau6X_8$. At $\tau=0$ this is $\phi=X_3-iX_9$, and so $[Q(0),\Tr e^{t\phi}]=0$.

(iii) The square of the charge is a gauge transformation and a rotation,
\begin{equation}
Q(\tau)^2=g\,\big(\vep^\top\gamma^I\vep\big)X_{I\ca}\,\mathcal G_\ca+\mathcal R\,,
\label{S-eq:Qsq}
\end{equation}
where $\mathcal G_\ca$ generates the gauge transformations and annihilates physical states. The operator $\mathcal R$ generates rotations in the planes $(1,2)$, $(4,7)$ and $(5,6)$, and does not depend on $\tau$.

(iv) The spinor satisfies
\begin{equation}
\vep^*=\gamma^9\vep\,,\qquad\vep^\dagger\vep=2\cosh\tfrac\tau6\,,\qquad\gamma^{12}\vep=\gamma^{47}\vep=-\gamma^{56}\vep=-\gamma^{38}\gamma^9\vep\,.
\label{S-eq:epsprop}
\end{equation}
With $\hvep=\vep/\nrm\vep$, the sixteen spinors
\begin{equation}
\gamma^I\hvep\,,\qquad\gamma^I\hvep^*\,,\qquad I=1,\ldots,8,
\label{S-eq:basis}
\end{equation}
form an orthonormal basis of $\mathbb C^{16}$ at each $\tau$. We denote by a subscript $\parallel$ the projection on the span of the $\gamma^I\hvep$, and by $\perp$ the projection on the span of the $\gamma^I\hvep^*$. By Eq.~\eqref{S-eq:null}, $\gamma^9\hvep$ lies in the first space. Any two spinors $\xi,\xi'$ of the first space obey $\xi^\top\xi'=0$, and the same holds for the second space.

\section{The two boundary states}
\label{S-sec:states}

The goal of this section is to define $\ket\T$ and $\ket\F$ completely, and to show that all eight $Q^+$ annihilate them. We use a standard method of supersymmetric quantum mechanics~\cite{Witten:1982im}. With one variable $x$, the supercharge $(p+iW'(x))\psi$ equals $e^{W}p\psi\,e^{-W}$, so each of its zero modes is $e^{W}$ times a zero mode of the free charge $p\psi$. Below we write the eight $Q^+$ in this form, with the superpotential $\mathcal W$ of Eq.~\eqref{S-eq:similarity} and a simpler operator $\mathsf q$. The conjugation is not unitary, because $e^{\mathcal W}$ grows like $e^{\Tr X^iX^i/6}$. So a zero mode of $\mathsf q$ times $e^{\mathcal W}$ is in general not normalisable, and $\ket\T$ and $\ket\F$ are distributions. The last subsection turns them into normalisable states.

\subsection{The charges $Q^+$ in terms of $\Theta^\pm$}

We split the fermions in the same way as the supercharges,
\begin{equation}
\Theta_\ca=\Theta^+_\ca+\Theta^-_\ca\,,\qquad\Theta^\pm_\ca=\Pi^\pm\Theta_\ca\,.
\end{equation}
Since $\Theta$ is hermitian and $(\Pi^+)^*=\Pi^-$, each component of $\Theta^-_\ca$ is the adjoint of the same component of $\Theta^+_\ca$, and
\begin{equation}
\{\Theta^+_{\ca\alpha},\Theta^-_{\cb\beta}\}=\delta_{\ca\cb}\,\Pi^+_{\alpha\beta}\,,\qquad\{\Theta^+_{\ca\alpha},\Theta^+_{\cb\beta}\}=0\,.
\label{S-eq:Thetapm}
\end{equation}
Since $\Pi^+$ has rank eight, the $\Theta^+$ are the annihilation operators of $3\times8=24$ fermion modes, and the $\Theta^-$ their creation operators. Let $\ket0$ be the state with $\Theta^+_\ca\ket0=0$. The fermion mass term of Eq.~\lettereqref{L-eq:H} of the Letter is $\frac i8\Tr\Theta^\top\gamma^{123}\Theta=\frac14N_\Theta-3$, where $N_\Theta=\sum_\ca(\Theta^-_\ca)^\top\Theta^+_\ca$ counts the occupied modes. So each mode has the mass $\frac14$, and $\ket0$ is the fermion ground state at $g=0$. The triplet matrices $\gamma^i$ commute with $\gamma^{123}$, and the $\gamma^p$ anticommute with it. So $\gamma^i\Theta^+$ and $\gamma^p\Theta^-$ lie in the image of $\Pi^+$. 
The charges $Q^+$ then take the form
\begin{equation}
Q^+=e^{\mathcal W}\,\mathsf q\,e^{-\mathcal W}\,,\qquad
\mathcal W=\tfrac16X_{i\ca}X_{i\ca}-\tfrac g{3\sqrt2}\,\epsilon_{ijk}\epsilon_{\ca\cb\cc}X_{i\ca}X_{j\cb}X_{k\cc}-\tfrac1{12}X_{p\ca}X_{p\ca}\,,
\label{S-eq:similarity}
\end{equation}
\begin{equation}
\mathsf q=P_{i\ca}\gamma^i\Theta^+_\ca+P_{p\ca}\gamma^p\Theta^-_\ca+\sqrt2\,g\,\epsilon_{\ca\cb\cc}X_{i\ca}X_{p\cb}\,\gamma^i\gamma^p\,\Theta^-_\cc+\tfrac g{\sqrt2}\epsilon_{\ca\cb\cc}X_{p\ca}X_{q\cb}\,\gamma^p\gamma^q\,\Theta^+_\cc\,.
\label{S-eq:qsmall}
\end{equation}
Like $Q^+$, the operator $\mathsf q$ has sixteen components, of which eight are independent. All the mass terms, and the commutator of two triplets, have the form $\pm i\,\partial\mathcal W$ next to a momentum. In the triplet directions, $\mathcal W$ is the superpotential $\Tr[\frac16X^iX^i+\frac{ig}3\epsilon_{ijk}X^iX^jX^k]$, whose gradient flow is the instanton~\cite{Yee:2003ge}. It now suffices to find states that $\mathsf q$ annihilates, and to multiply them by $e^{\mathcal W}$.

\subsection{The state $\ket\T$}

Let $\delta^{(9)}(X^i)=\prod_{i,\ca}\delta(X_{i\ca})$ be the delta function in the nine real components of the three traceless matrices $X^i=X_{i\ca}T_\ca$. The state $\delta^{(9)}(X^i)\ket0$ is annihilated by $\mathsf q$. 
The first and the last term of Eq.~\eqref{S-eq:qsmall} contain an annihilation operator $\Theta^+$. The second term differentiates with respect to $X^p$, on which the state does not depend. In the third term, $X_{i\ca}\,\delta^{(9)}(X^i)=0$. On the support of the delta function $\mathcal W=-\frac1{12}\Tr X^pX^p$. Hence the $Q^+$ annihilate
\begin{equation}
\ket\T=(12\pi)^{-9/4}\,\delta^{(9)}(X^i)\,e^{-\frac1{12}\Tr X^pX^p}\,\ket0\,,
\label{S-eq:T}
\end{equation}
which is Eq.~\lettereqref{L-eq:T} of the Letter. The normalisation is chosen as follows. At $g=0$ the normalised ground state at the trivial vacuum is $\psi_0\ket0$ with $\psi_0=(3\pi)^{-9/4}(6\pi)^{-9/2}e^{-\frac16\Tr X^iX^i-\frac1{12}\Tr X^pX^p}$. Its overlap with $\ket\T$ is $(12\pi)^{-9/4}(3\pi)^{-9/4}(6\pi)^{9/2}=1$.

\subsection{The state $\ket\F$}

The second state is supported on the matrices of Eq.~\lettereqref{L-eq:cone} of the Letter,
\begin{equation}
X_{i\ca}=\rr\,S^{i\ca}\,,\qquad\rr>0\,,\quad S\in SO(3)\,,
\label{S-eq:cone}
\end{equation}
with arbitrary $X_{p\ca}$. We call this set the cone. 
Its dimension is $1+3+18$, where 1 comes from the radial direction and 3 comes from the $SO(3)$ ratations; the $X_{p\ca}$ give the other $6\times3=18$ directions. 
The Euclidean metric of the $X_{I\ca}$ induces on it the volume element
\begin{equation}
d\mathrm{vol}=16\sqrt6\,\pi^2\,\rr^3\,d\rr\,dS\,d^{18}X^p\,,\qquad\int dS=1\,.
\label{S-eq:vol}
\end{equation}
Here $\sqrt3\,d\rr$ is the length in the radial direction. The factor $16\sqrt2\,\pi^2\rr^3=8\pi^2(\sqrt2\,\rr)^3$ is the volume of the $SO(3)$ orbit, since a rotation by an angle $\vartheta$ displaces $X_{i\ca}$ by $\sqrt2\,\rr\,\vartheta$.

The fermion state depends on $S$, and to fill eight modes we need a basis. Let the eight columns of the $16\times8$ matrix $U$ be an orthonormal basis of the spinors with $i\gamma^{123}\xi=\xi$, so that $\Pi^+=UU^\dagger$. Then
\begin{equation}
\Theta^+_\ca=Ub_\ca\,,\qquad\Theta^-_\ca=U^*b_\ca^\dagger\,,\qquad\{b_{\ca j},b^\dagger_{\cb k}\}=\delta_{\ca\cb}\delta_{jk}\,,\qquad j,k=1,\ldots,8,
\label{S-eq:Ub}
\end{equation}
and $b_{\ca j}\ket0=0$. The gamma matrices enter through the $8\times8$ blocks
\begin{equation}
\mathsf C_i=U^\dagger\gamma^iU\,,\qquad \mathsf D_p=U^\dagger\gamma^pU^*\,,
\end{equation}
which obey
\begin{equation}
\mathsf C_i\mathsf C_j=\delta_{ij}-i\epsilon_{ijk}\mathsf C_k\,,\qquad \mathsf D_p\mathsf D_q^\dagger+\mathsf D_q\mathsf D_p^\dagger=2\delta_{pq}\,,\qquad \mathsf D_p^\top=\mathsf D_p\,,\qquad \mathsf C_i\mathsf D_p=-\mathsf D_p\mathsf C_i^*\,.
\label{S-eq:blocks}
\end{equation}
Since $\gamma^iU=U\mathsf C_i$ and $\gamma^pU^*=U\mathsf D_p$, Eq.~\eqref{S-eq:qsmall} becomes $\mathsf q=U\hat{\mathsf q}$ with
\begin{equation}
\hat{\mathsf q}=P_{i\ca}\mathsf C_ib_\ca+P_{p\ca}\mathsf D_pb_\ca^\dagger+\sqrt2\,g\,\epsilon_{\ca\cb\cc}X_{i\ca}X_{p\cb}\,\mathsf C_i\mathsf D_p\,b^\dagger_\cc+\tfrac g{\sqrt2}\epsilon_{\ca\cb\cc}X_{p\ca}X_{q\cb}\,\mathsf D_p\mathsf D_q^\dagger\,b_\cc\,.
\label{S-eq:qblocks}
\end{equation}
Out of the $24$ modes we select eight,
\begin{equation}
d=\tfrac1{\sqrt3}\,S^{i\ca}\,\mathsf C_ib_\ca\,,\qquad\{d_j,d_k^\dagger\}=\delta_{jk}\,,
\label{S-eq:d}
\end{equation}
and fill them: $\ket8=d_1^\dagger\cdots d_8^\dagger\ket0$. The state $\ket\F$ also contains components in which the modes $d$ are emptied in pairs. They are generated by
\begin{equation}
\mathcal P=-\frac1{12\,\rr}\,S^{i\ca}X_{p\ca}\;d^\top(\mathsf C_i\mathsf D_p)^*d\,.
\label{S-eq:P}
\end{equation}
These components are needed because the modes $d$ depend on $S$. The first term of Eq.~\eqref{S-eq:qblocks}, along the rotations, differentiates $\ket8$ through this dependence and produces the sixteen creation operators other than the $d^\dagger$. Without $e^{\mathcal P}$ nothing cancels these terms. The second term, $P_{p\ca}\mathsf D_pb^\dagger_\ca$, acting on $e^{\mathcal P}$ gives terms of the same kind, and the coefficient in Eq.~\eqref{S-eq:P} is fixed by their cancellation; see the paragraph on the remaining terms below. The state $\ket\T$ needs no such factor, because $\ket0$ does not depend on a rotation.

Our second state is the distribution
\begin{equation}
\ket\F=\mathcal N_\F\int_{\rm cone}d\mathrm{vol}\;\rr^2\,e^{\rr^2/2-\sqrt2\,g\rr^3}\,e^{-(\frac16+\sqrt2\,g\rr)\frac12\Tr X^pX^p}\;e^{\mathcal P}\,\ket8\,\ket X\,,
\label{S-eq:F}
\end{equation}
where $\ket X$ is the position eigenstate. The integral runs over the cone~\eqref{S-eq:cone} with the measure~\eqref{S-eq:vol}: the integration variables are $\rr$, $S$ and $X_{p\ca}$, and each term is a position eigenstate $\ket X$ with $X_{i\ca}=\rr\,S^{i\ca}$. So $\ket\F$ vanishes away from the cone, and in the five normal directions it is a delta function. The factor $e^{\rr^2/2-\sqrt2g\rr^3}$ is $e^{\mathcal W(\rr)}$ of Eq.~\lettereqref{L-eq:F} of the Letter. We choose the constant
\begin{equation}
|\mathcal N_\F|=(12\pi)^{-9/4}\,\frac{81\,g^2}{2\sqrt6\,\pi^2}\,e^{-a}
\label{S-eq:NF}
\end{equation}
and the phase of $\mathcal N_\F$ such that the result takes the form of Eq.~\lettereqref{L-eq:Wt} of the Letter; see Sec.~\ref{S-sec:first}. The factor $e^{-a}=e^{-\mathcal W(\rr_*)}$ makes the exponential weight of $\ket\F$ one at the fuzzy sphere and $e^{-a}$ at the trivial vacuum.
In Figs.~\letterref{L-fig:boundary-weights} and~\letterref{L-fig:other-weights}(b) of the Letter, the peak at $\rr/\rr_*=1$ broadens as $g$ increases from $0.01$ (light grey) to $1$ (black).

We now show that $\mathsf q$ annihilates
\begin{equation}
e^{-\mathcal W}\ket\F=\mathcal N_\F\int_{\rm cone}d\mathrm{vol}\;\rr^2\,e^{-\frac g{\sqrt2}\rr\Tr X^pX^p}\,e^{\mathcal P}\,\ket8\,\ket X\,,
\label{S-eq:Freduced}
\end{equation}
which is Eq.~\eqref{S-eq:F} with the scalar factor of the integrand replaced by $\rr^2e^{-\frac g{\sqrt2}\rr\Tr X^pX^p}$. Indeed, on the cone $S^{i\ca}S^{i\ca}=3$ and $\epsilon_{ijk}\epsilon_{\ca\cb\cc}S^{i\ca}S^{j\cb}S^{k\cc}=6\det S=6$, so that $\mathcal W=\frac12\rr^2-\sqrt2\,g\rr^3-\frac1{12}\Tr X^pX^p$ there. Since $Q^+=e^{\mathcal W}\mathsf q\,e^{-\mathcal W}$, and $\mathsf q=U\hat{\mathsf q}$ where $U$ has orthonormal columns, it suffices to show that the eight components of $\hat{\mathsf q}$, Eq.~\eqref{S-eq:qblocks}, annihilate the state~\eqref{S-eq:Freduced}. By gauge invariance we can evaluate at $S=1$, that is, at the point $X_{i\ca}=\rr\,\delta_{i\ca}$ of the cone, where $d=\frac1{\sqrt3}\mathsf C_\ca b_\ca$.

\subsubsection{The state near a point of the cone} 

As a wave function, the state~\eqref{S-eq:Freduced} is $\mathcal N_\F\,\delta_{\rm cone}\ket{\mathcal I}$. Here $\delta_{\rm cone}$ is the delta function of the cone with respect to the volume element~\eqref{S-eq:vol}, that is, $\int d^{27}X\,\delta_{\rm cone}\,f=\int_{\rm cone}d\mathrm{vol}\,f$ for every function $f$, and
\begin{equation}
\ket{\mathcal I}=\rr^2\,e^{-\frac g{\sqrt2}\rr\Tr X^pX^p}\,e^{\mathcal P}\ket8
\label{S-eq:FqI}
\end{equation}
is a fermion state that depends on the point of the cone. At $S=1$ the nine triplet directions split into three orthogonal sets: the radial direction $\delta_{i\ca}$, of length $\sqrt3$; the three rotations, $S^{i\ca}=\delta_{i\ca}-\epsilon_{ki\ca}\vartheta_k+O(\vartheta^2)$, which are antisymmetric matrices and move the point by the length $\sqrt2\,\rr$ per unit angle; and the five directions normal to the cone, the traceless symmetric matrices. The directions $X_{p\ca}$ are tangent. Let $s^{(1)},\ldots,s^{(5)}$ be an orthonormal basis of the normal directions, and $\partial_s$ the derivative along $s$. Then
\begin{equation}
\frac{\partial}{\partial X_{i\ca}}\big(\delta_{\rm cone}\ket{\mathcal I}\big)=\sum_{m=1}^5s^{(m)}_{i\ca}\big(\partial_{s^{(m)}}\delta_{\rm cone}\big)\ket{\mathcal I}+\delta_{\rm cone}\Big(\frac13\delta_{i\ca}\partial_\rr-\frac1{2\rr}\epsilon_{ki\ca}\partial_{\vartheta_k}+\bar s_{i\ca}\Big)\ket{\mathcal I}\,.
\label{S-eq:Fqderiv}
\end{equation}
The first two terms in the bracket are the gradient along the cone in the coordinates $\rr$ and $\vartheta_k$. Here $(\partial_s\delta_{\rm cone})\ket{\mathcal I}$ is the distribution $f\mapsto-\int_{\rm cone}d\mathrm{vol}\,\ket{\mathcal I}\,\partial_sf$. The last term is the mean curvature vector $\bar s$ of the cone. It is normal, and it vanishes, because the rotations that fix the point act on the normal directions as spin two. The factors of the volume element are contained in $\delta_{\rm cone}$ and are not differentiated.

Since $\mathcal P$ is bilinear in the $d$, every term of $e^{\mathcal P}\ket8$ is a product of operators $d^\dagger$ acting on $\ket0$. We call the span of these states $\mathcal H_d$, so $\ket{\mathcal I}\in\mathcal H_d$. The $\mathsf C_i$ are hermitian, and $\frac13\sum_\ca\mathsf C_\ca\mathsf C_\ca^\dagger=1$ by Eq.~\eqref{S-eq:blocks}. So the eight modes $d$ are orthonormal combinations of the $24$ modes $b_\ca$, and we can split
\begin{equation}
b_\ca=\tfrac1{\sqrt3}\,\mathsf C_\ca d+\tilde b_\ca\,,\qquad\{\tilde b_{\ca j},\tilde b^\dagger_{\cb k}\}=\delta_{\ca\cb}\delta_{jk}-\tfrac13(\mathsf C_\ca\mathsf C_\cb)_{jk}\,,
\label{S-eq:Fqsplit}
\end{equation}
where the $\tilde b_\ca$ are combinations of the sixteen modes orthogonal to the $d$. They anticommute with the $d$ and the $d^\dagger$ and annihilate $\ket0$, so they annihilate every state of $\mathcal H_d$. On $\mathcal H_d$, therefore, $b_\ca$ acts as $\frac1{\sqrt3}\mathsf C_\ca d$. The $\tilde b^\dagger_\ca$ span the sixteen creation operators other than the $d^\dagger$.

\subsubsection{Directions normal to the cone} 

Only the first term of Eq.~\eqref{S-eq:qblocks}, $P_{i\ca}\mathsf C_ib_\ca$, differentiates along the triplet directions; the second differentiates along the tangent $X_{p\ca}$, and the last two only multiply. By Eq.~\eqref{S-eq:Fqderiv}, the derivative of the delta function along $s$ comes with the operator $s_{i\ca}\mathsf C_ib_\ca$:
\begin{equation*}
\hat{\mathsf q}\,\delta_{\rm cone}\ket{\mathcal I}=-i\sum_{m=1}^5\big(\partial_{s^{(m)}}\delta_{\rm cone}\big)\,s^{(m)}_{i\ca}\mathsf C_ib_\ca\ket{\mathcal I}+\delta_{\rm cone}\times(\text{terms without derivatives of }\delta_{\rm cone})\,.
\end{equation*}
The five distributions $\partial_{s^{(m)}}\delta_{\rm cone}$ are linearly independent and more singular than $\delta_{\rm cone}$, so no other term can cancel them, and each coefficient must vanish by itself. It does: with Eqs.~\eqref{S-eq:Fqsplit} and \eqref{S-eq:blocks},
\begin{equation*}
s_{i\ca}\mathsf C_ib_\ca\ket{\mathcal I}=\tfrac1{\sqrt3}\,s_{i\ca}\mathsf C_i\mathsf C_\ca\,d\ket{\mathcal I}=\tfrac1{\sqrt3}\big(s_{ii}-i\epsilon_{i\ca k}s_{i\ca}\mathsf C_k\big)d\ket{\mathcal I}=0
\end{equation*}
for every traceless symmetric $s$: the first term vanishes because $s$ is traceless, the second because $s$ is symmetric. No derivative of a delta function survives. The same argument removes the curvature term $\bar s$ of Eq.~\eqref{S-eq:Fqderiv}. It uses only $\ket{\mathcal I}\in\mathcal H_d$, so the normal directions do not constrain the factor $\rr^2$, the Gaussian or $\mathcal P$.

\subsubsection{Terms linear in $X^p$ with a creation operator} 
To see that the width, $\mathcal P$ and the factor $\rr^2$ are fixed, we replace $\ket{\mathcal I}$ by the trial state $\ket{\mathcal I'}=R(\rr)\,e^{-\varkappa\Tr X^pX^p}\,e^{\mathcal P'}\ket8$, where $\mathcal P'$ is Eq.~\eqref{S-eq:P} with the coefficient $-\frac1{12}$ replaced by $c_{\mathcal P}$. So $\ket{\mathcal I}$ is the case $R=\rr^2$, $\varkappa=\frac g{\sqrt2}\rr$, $c_{\mathcal P}=-\frac1{12}$. Equation~\eqref{S-eq:Fqderiv} and the previous paragraph hold for $\ket{\mathcal I'}$ unchanged, since they use only $\ket{\mathcal I'}\in\mathcal H_d$. Two terms of Eq.~\eqref{S-eq:qblocks} give terms linear in $X^p$ with a creation operator and no derivative of $\mathcal P'$. The second, $P_{p\cc}\mathsf D_pb_\cc^\dagger$, differentiates the Gaussian and gives $2i\varkappa\,X_{p\cc}\mathsf D_pb_\cc^\dagger$; its action on $e^{\mathcal P'}$ belongs to the remaining terms. The third is evaluated at $X_{i\ca}=\rr\,\delta_{i\ca}$. Together they give
\begin{equation}
X_{p\cb}\big(2i\varkappa\,\delta_{\cb\cc}+\sqrt2\,g\rr\,\epsilon_{\ca\cb\cc}\mathsf C_\ca\big)\mathsf D_pb_\cc^\dagger=i\sqrt2\,g\rr\,X_{p\cb}\big(\delta_{\cb\cc}+(t_\ca)_{\cb\cc}\mathsf C_\ca\big)\mathsf D_pb_\cc^\dagger+i\big(2\varkappa-\sqrt2\,g\rr\big)X_{p\cb}\mathsf D_pb_\cb^\dagger\,,
\label{S-eq:Fqlin}
\end{equation}
with the spin-one generators $(t_\ca)_{\cb\cc}=-i\epsilon_{\ca\cb\cc}$. For fixed $p$, the $24$ operators $\mathsf D_pb_\cc^\dagger$ create orthonormal modes, since $\mathsf D_p\mathsf D_p^\dagger=1$, and $t_\ca\mathsf C_\ca$ acts on their colour and spinor indices. By Eq.~\eqref{S-eq:blocks}, $[\mathsf C_\ca,\mathsf C_\cb]=-2i\epsilon_{\ca\cb\cc}\mathsf C_\cc$, so $-\frac12\mathsf C_\ca$ are generators of spin $\frac12$. Hence $t_\ca\mathsf C_\ca=-2\,t_\ca(-\frac12\mathsf C_\ca)=-\big(j(j+1)-2-\frac34\big)$ on the combined spin $j$: $t_\ca\mathsf C_\ca=-1$ on $j=\frac32$ (sixteen states) and $t_\ca\mathsf C_\ca=2$ on $j=\frac12$ (eight states). So $1+t_\ca\mathsf C_\ca$ is three times the projector on $j=\frac12$. The eight orthonormal vectors $\frac1{\sqrt3}(\mathsf C_\cc)_{lj}$, $j=1,\ldots,8$, with colour index $\cc$ and spinor index $l$, span $j=\frac12$. Projecting on them and using $\mathsf C_\cc\mathsf D_p=-\mathsf D_p\mathsf C_\cc^*$ from Eq.~\eqref{S-eq:blocks}, one finds that the spin-$\frac12$ part consists of the modes $d^\dagger$:
\begin{equation}
X_{p\cb}\big(2i\varkappa\,\delta_{\cb\cc}+\sqrt2\,g\rr\,\epsilon_{\ca\cb\cc}\mathsf C_\ca\big)\mathsf D_pb_\cc^\dagger=-i\sqrt6\,g\rr\,X_{p\cb}\,\mathsf C_\cb\mathsf D_p\,d^\dagger+i\big(2\varkappa-\sqrt2\,g\rr\big)X_{p\cb}\mathsf D_pb_\cb^\dagger\,.
\label{S-eq:Fqlinfinal}
\end{equation}
The last term contains all $24$ creation operators, hence the sixteen $\tilde b^\dagger$, and is linear in $X^p$. On the component $\ket8$ the first term vanishes, and no other term of $\hat{\mathsf q}\,\delta_{\rm cone}\ket{\mathcal I'}$ produces states with nine occupied modes. So the last term must vanish, which requires $\varkappa=\frac g{\sqrt2}\rr$. Together with the factor $e^{-\frac1{12}\Tr X^pX^p}$ of $e^{\mathcal W}$, this fixes the width $\frac16+\sqrt2g\rr$ in Eq.~\eqref{S-eq:F}. The first term of Eq.~\eqref{S-eq:Fqlinfinal} does not vanish on the components in which $\mathcal P'$ has emptied two modes $d$, because its $d^\dagger$ refill them. It belongs to the remaining terms.

\subsubsection{The remaining terms} 

To see that $\mathcal P$ and the factor $\rr^2$ are fixed, we now set $\varkappa=\frac g{\sqrt2}\rr$ and keep $R$ and $c_{\mathcal P}$ free. At $S=1$, $\partial_{\vartheta_k}d=-\frac1{\sqrt3}\epsilon_{ki\ca}\mathsf C_ib_\ca$. With Eq.~\eqref{S-eq:Fqderiv}, what remains after the two previous paragraphs is $\delta_{\rm cone}$ times
\begin{equation}
\begin{split}
&-\tfrac i{\sqrt3}\,d\,\partial_\rr\ket{\mathcal I'}-\tfrac{i\sqrt3}{2\rr}\,\big(\partial_{\vartheta_k}d\big)\,\partial_{\vartheta_k}\ket{\mathcal I'}-i\,\mathsf D_pb_\ca^\dagger\,\frac{\partial\ket{\mathcal I'}}{\partial X_{p\ca}}\\
&+\sqrt2\,g\rr\,\epsilon_{\ca\cb\cc}X_{p\cb}\mathsf C_\ca\mathsf D_pb_\cc^\dagger\ket{\mathcal I'}+\tfrac g{\sqrt2}\epsilon_{\ca\cb\cc}X_{p\ca}X_{q\cb}\,\mathsf D_p\mathsf D_q^\dagger b_\cc\ket{\mathcal I'}\,,
\end{split}
\label{S-eq:Fqrest}
\end{equation}
where, by Eq.~\eqref{S-eq:Fqlinfinal}, the derivative of the Gaussian in the third term and the fourth term together reduce to $-i\sqrt6\,g\rr\,X_{p\cb}\mathsf C_\cb\mathsf D_p\,d^\dagger\ket{\mathcal I'}$. The radial derivative acts on $R$, on the Gaussian, whose width depends on $\rr$, and on $\mathcal P'\propto1/\rr$. The rotations act on $\mathcal P'$, through $S^{i\ca}$ and through $d$, and on $\ket8$ through $d$. By Eq.~\eqref{S-eq:Fqsplit} and $\epsilon_{ki\ca}\mathsf C_i\mathsf C_\ca=-2i\,\mathsf C_k$,
\begin{equation}
\partial_{\vartheta_k}d=\tfrac{2i}3\,\mathsf C_kd-\tfrac1{\sqrt3}\,\epsilon_{ki\ca}\mathsf C_i\tilde b_\ca\,.
\label{S-eq:Fqrot}
\end{equation}
In $\partial_{\vartheta_k}\ket8$ the first part contributes only through $\Tr\mathsf C_k=0$, since $-\frac12\mathsf C_k$ is a spin-$\frac12$ generator. So $\partial_{\vartheta_k}\ket8$ replaces one mode $d$ by a combination of the modes $\tilde b$. These are the sixteen creation operators produced by the rotations.

We first take the component $\ket8$ at order $g^0$ and without $X^p$. Three operators contribute: the radial derivative, the rotations, and the second term acting on $e^{\mathcal P'}$, with $\partial\mathcal P'/\partial X_{p\ca}=\frac{c_{\mathcal P}}\rr\,d^\top(\mathsf C_\ca\mathsf D_p)^*d$. Together they give states of two kinds: states with six modes $d$ and one mode $\tilde b$ (the first kind), and states with seven modes $d$ (the second kind). Terms of the second kind are multiples of $d\ket8$. The radial derivative gives $R'/R$. The rotations give $1/\rr$: the part $\tilde b$ of Eq.~\eqref{S-eq:Fqrot} removes, through the anticommutator in Eq.~\eqref{S-eq:Fqsplit}, the mode $\tilde b$ that $\partial_{\vartheta_k}\ket8$ has created, which leaves seven modes $d$, with the coefficient $\frac12\epsilon_{ki'\ca}\epsilon_{ki\cb}\mathsf C_{i'}\big(\delta_{\ca\cb}-\frac13\mathsf C_\ca\mathsf C_\cb\big)\mathsf C_i=\frac12\big(6-\frac13(9+3)\big)=1$, where we used $\sum_\cb\mathsf C_\cb\mathsf C_i\mathsf C_\cb=-\mathsf C_i$. The second term gives $36\,c_{\mathcal P}/\rr$: its part $\frac1{\sqrt3}\mathsf C_\ca^*d^\dagger$ refills a mode that $\partial\mathcal P'/\partial X_{p\ca}$ has emptied, and with $(\mathsf C_\ca\mathsf D_p)^*=-\mathsf D_p^\dagger\mathsf C_\ca$, which follows from Eq.~\eqref{S-eq:blocks}, and $\mathsf D_p\mathsf D_p^\dagger=\mathsf C_\ca^2=1$, each of the $6\times3$ pairs $(p,\ca)$ contributes $2c_{\mathcal P}/\rr$. In total,
\begin{equation}
-\frac i{\sqrt3}\Big(\frac{R'}R+\frac{1+36\,c_{\mathcal P}}\rr\Big)R\,d\ket8=0\,.
\label{S-eq:Fqradial}
\end{equation}
This is the equation for the radial factor. Terms of the first kind come from two sources: the rotations with the part $\frac1{\sqrt3}\mathsf C_\ca d$ of $b_\ca$, and the second term acting on $e^{\mathcal P'}$ with the part $\tilde b^\dagger_\ca$ of $b^\dagger_\ca$. Both are combinations of the states $\tilde b^\dagger_{\cb l}\,d_jd_k\ket8$, and they cancel if and only if $c_{\mathcal P}=-\frac1{12}$. This is an identity among the $\mathsf C_i$ and $\mathsf D_p$ that we have verified with explicit gamma matrices but not reduced to a short argument. It fixes $\mathcal P$. Equation~\eqref{S-eq:Fqradial} then says that the logarithmic derivative of $R$ is $2/\rr$, which fixes the factor $\rr^2$.

At order $g$, three terms are quadratic in $X^p$ and give multiples of $d\ket8$: the radial derivative of the Gaussian, $\frac{ig}{\sqrt6}\Tr X^pX^p\,d\ket8$; the fourth term of Eq.~\eqref{S-eq:qblocks}, whose $b_\cc$ acts as $\frac1{\sqrt3}\mathsf C_\cc d$; and the first term of Eq.~\eqref{S-eq:Fqlinfinal} acting on the component $\mathcal P'\ket8$, whose $d^\dagger$ refill the modes that $\mathcal P'$ empties. With $c_{\mathcal P}=-\frac1{12}$ their sum is $\frac g{\sqrt6}$ times
\begin{equation}
\Big(i\,X_{p\ca}X_{p\ca}+\epsilon_{\ca\cb\cc}X_{p\ca}X_{q\cb}\,\mathsf D_p\mathsf D_q^\dagger\mathsf C_\cc-i\,X_{p\cb}X_{q\cc}\,\mathsf C_\cb\mathsf D_p\mathsf D_q^\dagger\mathsf C_\cc\Big)d\ket8\,,
\label{S-eq:Fqg}
\end{equation}
and the matrix in brackets vanishes; we have verified this with explicit gamma matrices for random $X^p$. The same operators act on the components $\mathcal P'^{\,\ell}\ket8$ with $\ell=1,\ldots,4$, with more terms; we have not written them out. We have verified numerically that the complete sum~\eqref{S-eq:Fqrest}, with all components and without expansion in $g$ or $X^p$, vanishes at randomly chosen points of the cone; see Sec.~\ref{S-sec:premises}.

\subsubsection{The end point $\rr=0$} 

Each factor of $\mathcal P$ carries $1/\rr$ and empties two of the eight modes $d$. So the component with $\ell$ factors of $\mathcal P$ has $0\leq\ell\leq4$, and with $\rr^3d\rr$ from Eq.~\eqref{S-eq:vol} and the factor $\rr^2$ its radial density is $\rr^3\cdot\rr^2\cdot\rr^{-\ell}\,d\rr=\rr^{5-\ell}d\rr$. The smallest power, $\rr\,d\rr$, is integrable at $\rr=0$, where $e^{\rr^2/2-\sqrt2g\rr^3}\to1$, and at large $\rr$ the factor $e^{-\sqrt2g\rr^3}$ decays. The integrals over $X^p$ converge because the width of the Gaussian in Eq.~\eqref{S-eq:F} is at least $\frac16$, and those over $S$ because $SO(3)$ is compact. So $\ket\F$ is a finite measure. The cancellations above hold at every point with $\rr>0$, and a source at $\rr=0$ would be a term supported at the apex. To see that there is none, cut the integral~\eqref{S-eq:Freduced} off at $\rr=\delta$. Only the radial part of the first term of Eq.~\eqref{S-eq:qblocks}, $-\frac i{\sqrt3}\,d\,\partial_\rr$, acts on the cut-off, and it gives the boundary term
\begin{equation}
-\frac i{\sqrt3}\,\mathcal N_\F\;16\sqrt6\,\pi^2\,\delta^3\int dS\,d^{18}X^p\;d\,\ket{\mathcal I}\,\ket X\Big\vert_{\rr=\delta}\,,
\label{S-eq:Fqbdy}
\end{equation}
supported on the sphere $\rr=\delta$. With $\ket{\mathcal I}\propto\delta^{2-\ell}$ in the component with $\ell$ factors of $\mathcal P$, this component is of order $\delta^{5-\ell}$. Since $\ell\leq4$, the boundary term vanishes as $\delta\to0$. The bound matters: a fifth factor of $\mathcal P$ would give a term of order $\delta^0$, but the eight modes $d$ allow at most four pairs.

So all eight $Q^+$ annihilate $\ket\F$.

\subsection{From distributions to ground states}

Neither state is normalisable. For $\ket\T$ and every $\tau>0$, the state $e^{-\tau H}\ket\T$ is normalisable: the Euclidean kernel of $H$ is bounded by the kernel of the free particle times $e^{{\rm const}\cdot(|X|+|X'|)}$, because the bosonic potential is positive and the Yukawa term grows linearly in $X$. The delta functions then spread into Gaussians, which dominate the exponential. The same holds for $\ket\F$. 
By Eq.~\eqref{S-eq:shift},
\begin{equation}
Q^+_\alpha\,e^{-\tau H}=e^{\tau/12}\,e^{-\tau H}\,Q^+_\alpha\,,
\end{equation}
so $Q^+$ also annihilates $e^{-\tau H}\ket\T$ and $e^{-\tau H}\ket\F$. A long evolution projects on the ground states,
\begin{equation}
\ket{\W_\T}=\lim_{\tau\to\infty}e^{-\tau H}\ket\T\,,\qquad\ket{\W_\F}=\lim_{\tau\to\infty}e^{-\tau H}\ket\F\,.
\end{equation}
Both states are gauge invariant and $SO(3)\times SO(6)$ invariant. Their Gram matrix is $G_{ij}=\ev{\W_i|\W_j}$, with $i,j\in\{\T,\F\}$. Since $\Tr\mathds 1=2$ for $N=2$, it is $G=\frac12W_0$, with $W_t$ of Eq.~\lettereqref{L-eq:Wt} of the Letter. That the two projections are not parallel follows from $\det G>0$, which we show in Sec.~\ref{S-sec:assembly}. 

\section{The localising term and the independence of $\zeta$}
\label{S-sec:ward}

The goal of this section is to define amplitudes on a finite time interval $-L\leq\tau\leq L$, to add a localising term of strength $\zeta$, and to show that the amplitudes do not depend on $\zeta$.

\subsection{Boundary states at finite $L$}

At the initial time we need a state that $Q(-L)$ annihilates. At the final time we need a state that $Q(L)^\dagger$ annihilates, so that its bra annihilates the range of $Q(L)$. With $z=e^{-L/6}$ and up to the factor $e^{L/12}$, these charges are
\begin{equation}
Q(-L)\propto\big(\vep_{0-}+z\,\vep_{0+}\big)^\top Q\,,\qquad Q(L)^\dagger\propto\big(\vep_{0+}^*+z\,\vep_{0-}^*\big)^\top Q\,.
\end{equation}
At $z=0$ both are among the $Q^+$. At $z>0$ they are not, and we must modify $\ket\T$ and $\ket\F$. The modification is a rotation by a small angle in the plane of $X_3$ and $X_8$, because
\begin{equation}
\vep_{0-}+z\,\vep_{0+}=(1+z\gamma^{38})\,\vep_{0-}\,,\qquad
\vep_{0+}^*+z\,\vep_{0-}^*=(1-z\gamma^{38})\,\vep_{0+}^*\,.
\end{equation}
The matrices $\Sigma_\mp=(1\pm z\gamma^{38})/\sqrt{1+z^2}$ are real orthogonal matrices, $\Sigma_\mp^\top\Sigma_\mp=1$, because $\gamma^{38}$ is real and antisymmetric with $(\gamma^{38})^2=-1$. With $\tan\alpha=z$ they are $\Sigma_\mp=\cos\alpha\pm\sin\alpha\,\gamma^{38}=e^{\pm\alpha\gamma^{38}}$, the spinor form of a rotation by the angle $2\alpha$ in the plane of $X_3$ and $X_8$, with $\cos2\alpha=\tanh\frac L6$ and $\sin2\alpha=\sech\frac L6$. The upper sign and $\Sigma_-$ refer to the initial time $\tau=-L$, the lower sign and $\Sigma_+$ to the final time $\tau=L$. They represent the rotation
\begin{equation}
X'_3=\tanh\tfrac L6\,X_3\mp\sech\tfrac L6\,X_8\,,\qquad X'_8=\pm\sech\tfrac L6\,X_3+\tanh\tfrac L6\,X_8\,,\qquad X'_I=X_I\ \text{otherwise}.
\label{S-eq:rot}
\end{equation}
In the rotated variables the charge contains again only one of the $Q^+$. But the mass terms of Eq.~\eqref{S-eq:Q} are not invariant under the rotation. This changes the Gaussian factors. The result is
\begin{align}
\ket{\T_\mp}&=(12\pi)^{-9/4}\,\delta^{(9)}(X'^i)\,e^{-\frac1{12}\tanh\frac L6\,\Tr X'^pX'^p}\,\ket{0_\mp}\,,\label{S-eq:TL}\\
\ket{\F_\mp}&=\mathcal N_\F\int_{{\rm cone}'}d\mathrm{vol}'\;\rr^2\,e^{\tanh\frac L6\,\frac{\rr^2}2-\sqrt2g\rr^3}\,e^{-(\frac16\tanh\frac L6+\sqrt2g\rr)\frac12\Tr X'^pX'^p}\,e^{\pm\frac12\sech\frac L6\,\Tr X'_3X'_8}\;\big(e^{\mathcal P}\ket8\big)_\mp\,\ket{X}\,.\label{S-eq:FL}
\end{align}
Here $\ket{0_\mp}$ and $(e^{\mathcal P}\ket8)_\mp$ are the fermion states of Sec.~\ref{S-sec:states}, with $X$ replaced by $X'$ and with the mode expansion rotated by $\Sigma_\mp$. So $\ket{0_\mp}$ is annihilated by $(\Sigma_\mp\xi)^\top\Theta_\ca$ for all $\xi$ with $\gamma^{123}\xi=i\xi$. One can check directly that
\begin{equation}
Q(-L)\ket{\T_-}=Q(-L)\ket{\F_-}=0\,,\qquad Q(L)^\dagger\ket{\T_+}=Q(L)^\dagger\ket{\F_+}=0\,.
\label{S-eq:closed}
\end{equation}
As $L\to\infty$ we have $z\to0$, and the modified states tend to $\ket\T$ and $\ket\F$.

\subsection{The localising term}

We use the localising term of Ref.~\cite{Asano:2012zt}. It is usually written in a Lagrangian, as the square of the supersymmetry variation of the fermions. We recall it in this form, translate it into the Hamiltonian by a Legendre transformation, and then write it as an anticommutator with $Q(\tau)$, which fixes the ordering of the operators.

\emph{The variation of the fermions.} The anticommutator of the charge with the fermions is
\begin{equation}
\{Q(\tau),\Theta\}=P^I\gamma^I\vep(\tau)+\Phi\,,\qquad
\Phi=\tfrac13X^i\gamma^{123}\gamma^i\vep(\tau)+\tfrac16X^p\gamma^{123}\gamma^p\vep(\tau)+\tfrac{ig}2[X^I,X^J]\gamma^{IJ}\vep(\tau)\,.
\label{S-eq:Phi}
\end{equation}
Here $\Phi$ is a spinor of $2\times2$ matrices, and a function of $X$ and $\tau$. We split it as $\Phi=\Phi_\parallel+\Phi_\perp$ with the projections defined below Eq.~\eqref{S-eq:basis}. By Eq.~\eqref{S-eq:null}, all $\gamma^I\vep(\tau)$ with $I=1,\ldots,9$ lie in the first space, so the momentum term of Eq.~\eqref{S-eq:Phi} has no component $\perp$. We also define
\begin{equation}
V_I=\frac{\re\big[(i\gamma^I\vep(\tau))^\dagger\Phi\big]}{2\cosh\frac\tau6}\,,\qquad
n\in\{\gamma^1\vep(\tau),\ \gamma^2\vep(\tau),\ \gamma^4\vep(\tau),\ \gamma^5\vep(\tau),\ \gamma^6\vep(\tau),\ \gamma^7\vep(\tau),\ i\gamma^{12}\vep(\tau)\}\,,
\end{equation}
where $\re$ takes the hermitian part. The nine spinors $i\gamma^I\vep(\tau)$ and the seven $n$ lie in the first space, and they are orthogonal in the real inner product $\re(\xi^\dagger\xi')$, each with norm squared $\vep^\dagger\vep=2\cosh\frac\tau6$. They form a real basis of the first space, which has real dimension sixteen: over the real numbers a spinor $\xi$ and $i\xi$ are two independent directions, orthogonal because $\xi^\dagger(i\xi)$ is imaginary. So
\begin{equation}
\nrm{\Phi_\parallel}^2=2\cosh\tfrac\tau6\sum_IV_I^2+\frac1{2\cosh\frac\tau6}\sum_n\big(\re n^\dagger\Phi\big)^2\,,
\label{S-eq:Phipar}
\end{equation}
with $\nrm\Phi^2=\Phi_\alpha^\dagger\Phi_\alpha$.

\emph{Lagrangian form.} In the Euclidean path integral the momentum corresponds to $i\dot X$, with $\dot X=dX/d\tau$, so Eq.~\eqref{S-eq:Phi} becomes the variation $\delta\Theta=i\dot X^I\gamma^I\vep(\tau)+\Phi$. Ref.~\cite{Asano:2012zt} adds $\zeta\nrm{\delta\Theta}^2$, where $\delta\Theta$ also contains seven auxiliary fields along the seven $n$. After the auxiliary fields are integrated out, the bosonic Lagrangian is
\begin{equation}
\mathcal L^{\rm (bos)}_\zeta=\mathcal L^{\rm (bos)}+\zeta\,\Tr\Big[2\cosh\tfrac\tau6\sum_I\big(\dot X_I+V_I\big)^2+\nrm{\Phi_\perp}^2+\frac1{2A\cosh\frac\tau6}\sum_{n}\big(\re n^\dagger\Phi\big)^2\Big]\,,\qquad A(\tau)=1+4\zeta\cosh\tfrac\tau6\,,
\label{S-eq:Lzeta}
\end{equation}
where
\begin{equation}
\mathcal L^{\rm (bos)}=\Tr\Big[\tfrac12\dot X^I\dot X^I-\tfrac{g^2}4[X^I,X^J]^2+\tfrac1{18}X^iX^i+\tfrac1{72}X^pX^p+\tfrac{ig}3\epsilon_{ijk}X^iX^jX^k\Big]
\label{S-eq:Lbos}
\end{equation}
is the Euclidean bosonic Lagrangian of the model, with the potential of Eq.~\lettereqref{L-eq:H} of the Letter. The localising term is a sum of squares. Its first square comes from the momentum term of $\delta\Theta$ and $\Phi_\parallel$, by Eq.~\eqref{S-eq:Phipar}. The factor $\frac1A$ in the last term comes from the auxiliary fields. Without them, $\nrm{\delta\Theta}^2$ gives the same Lagrangian with $\frac1{2\cosh\frac\tau6}$ in the last term. Each auxiliary field $K_n$ enters $\delta\Theta$ as $K_n\,n$, with $\nrm n^2=\vep^\dagger\vep$~\cite{Asano:2012zt}, and the action contains $\frac12\Tr K_nK_n$. So the terms quadratic in $K_n$ add up to $\frac A2\Tr K_nK_n$, like those in $\dot X$, and the integral over $K_n$ reduces the coefficient $\frac\zeta{2\cosh\frac\tau6}$ to $\frac\zeta{2A\cosh\frac\tau6}$.

\emph{Legendre transformation.} The term $2\zeta\cosh\frac\tau6\,\dot X^2$ changes the kinetic term $\frac12\dot X^2$ to $\frac A2\dot X^2$. Eliminating $P$ from the phase-space action $\int d\tau\,(-iP_I\dot X_I+H_\zeta)$ reproduces Eq.~\eqref{S-eq:Lzeta} if the bosonic part of the Hamiltonian is
\begin{equation}
H_\zeta^{\rm bos}=H^{\rm bos}+\frac\zeta A\,\Tr\Big[-2\cosh\tfrac\tau6\,P_IP_I-2i\cosh\tfrac\tau6\,\{P_I,V_I\}+\nrm{\Phi_\parallel}^2\Big]+\zeta\,\Tr\nrm{\Phi_\perp}^2\,.
\label{S-eq:Hbos}
\end{equation}
Indeed, the $P$-dependent part is $\frac1{2A}(P_I-4i\zeta\cosh\frac\tau6\,V_I)^2$ plus terms without $P$, and Eq.~\eqref{S-eq:Phipar} turns the terms without $P$ into those of Eq.~\eqref{S-eq:Lzeta}. The kinetic coefficient $\frac12-\frac{2\zeta}A\cosh\frac\tau6$ equals $\frac1{2A}$.

\emph{The operator $Y_\zeta$.} Eq.~\eqref{S-eq:Hbos} is the bosonic part of an anticommutator with $Q(\tau)$. For any two operators $a^\top\Theta$ and $b^\top\Theta$ whose coefficients $a,b$ are bosonic, $\{\Theta_\alpha,\Theta_\beta\}=\delta_{\alpha\beta}$ gives the bosonic part $\frac12(a^\top b+b^\top a)$ of $\{a^\top\Theta,b^\top\Theta\}$. With $Q(\tau)=\Tr[(P^I\gamma^I\vep+\Phi)^\top\Theta]$ and
\begin{equation}
H_\zeta(\tau)=H+\{Q(\tau),Y_\zeta(\tau)\}\,,\qquad
Y_\zeta=\Tr\Big[\frac\zeta A\big(-P^I\gamma^I\vep(\tau)^*+\Phi_\parallel^*\big)^{\!\top}\Theta+\zeta\,(\Phi_\perp^*)^{\!\top}\Theta\Big]\,,\qquad\zeta\geq0\,,
\label{S-eq:Hzeta}
\end{equation}
this bosonic part is Eq.~\eqref{S-eq:Hbos}. The star conjugates the numerical spinors and leaves the hermitian matrices $X^I$ and $i[X^I,X^J]$ unchanged. The computation uses only that the first space is spanned by the $\gamma^I\vep$, that $\xi^\top\xi'=0$ for two spinors of the same space, and that the symmetric part of $(\gamma^I\vep)^\top(\gamma^J\vep^*)$ is $2\cosh\frac\tau6\,\delta^{IJ}$. Each feature of $Y_\zeta$ has a source in Eq.~\eqref{S-eq:Lzeta}. The sign of $-P^I\gamma^I\vep^*$ is that of $(i\dot X)^*=-i\dot X$. The factor $\frac1A$ appears because the localising term changes the kinetic term. And $\Phi_\perp$ keeps the weight $\zeta$, because it does not combine with $\dot X$. The anticommutator also contains fermion bilinears, which are the fermionic part of the localising term.

\emph{Operator ordering.} In Eq.~\eqref{S-eq:Lzeta}, the coupling $\dot X_IV_I(X)$ is ambiguous after quantisation, because $P$ and $X$ do not commute. The anticommutator removes the ambiguity: by the rule above, every product of $P$ with a function of $X$ appears symmetrised, as $\frac12\{P_I,V_I\}$ in Eq.~\eqref{S-eq:Hbos}, which is the Weyl ordering. The commutators of $P$ with $V_I(X)$ go into the fermion bilinears. We therefore take Eq.~\eqref{S-eq:Hzeta} as the definition of the deformed Hamiltonian, and Eq.~\eqref{S-eq:Lzeta} as its Lagrangian form. Only this definition makes $H_\zeta-H$ an anticommutator with $Q(\tau)$, which is what the next subsection uses.

\subsection{The amplitudes do not depend on $\zeta$}

Let $U_\zeta(\tau_2,\tau_1)$ be the evolution with $\partial_{\tau_2}U_\zeta=-H_\zeta(\tau_2)U_\zeta$. For $\mathrm B,\mathrm B'\in\{\T,\F\}$ we define the amplitude
\begin{equation}
\mathcal A_{\mathrm B'\mathrm B}(\zeta,L)=\bra{\mathrm B'_+}\,U_\zeta(L,0)\,\Tr e^{t\phi}\,U_\zeta(0,-L)\,\ket{\mathrm B_-}\,.
\label{S-eq:amp}
\end{equation}
First, $Y_\zeta$ is gauge invariant and commutes with the rotations $\mathcal R$ of Eq.~\eqref{S-eq:Qsq}. So, on gauge-invariant states, $[Q(\tau)^2,Y_\zeta]=0$, and therefore $[\{Q,Y_\zeta\},Q]=[Y_\zeta,Q^2]=0$. With Eq.~\eqref{S-eq:intertwine} it follows that the deformed evolution still transports the undeformed charge,
\begin{equation}
Q(\tau_2)\,U_\zeta(\tau_2,\tau_1)=U_\zeta(\tau_2,\tau_1)\,Q(\tau_1)\,.
\label{S-eq:transport}
\end{equation}
Second, the derivative of the amplitude is
\begin{equation}
\partial_\zeta\mathcal A_{\mathrm B'\mathrm B}=-\int_{-L}^Ld\tau\,\big\langle\mathrm B'_+\big|\cdots\big\{Q(\tau),\partial_\zeta Y_\zeta(\tau)\big\}\cdots\big|\mathrm B_-\big\rangle\,,
\end{equation}
where the dots stand for evolutions and the insertion. We move $Q(\tau)$ to the right or to the left with Eq.~\eqref{S-eq:transport}. It passes the insertion because $[Q(0),\Tr e^{t\phi}]=0$. At the ends it annihilates the boundary states, by Eq.~\eqref{S-eq:closed}. Hence
\begin{equation}
\partial_\zeta\mathcal A_{\mathrm B'\mathrm B}(\zeta,L)=0\,.
\label{S-eq:ward}
\end{equation}
This holds for every entry, not only for ratios. So the amplitude at $\zeta=0$ equals its limit $\zeta\to\infty$. As $L\to\infty$, the amplitude at $\zeta=0$ tends to the matrix element between ground states. Altogether,
\begin{equation}
\ev{\W_{\mathrm B'}|\Tr e^{t\phi}|\W_{\mathrm B}}=\lim_{L\to\infty}\ \lim_{\zeta\to\infty}\mathcal A_{\mathrm B'\mathrm B}(\zeta,L)\,.
\label{S-eq:limits}
\end{equation}
We do not interchange the limits. We first take $\zeta\to\infty$ at fixed $L$.

\section{The configurations that survive}
\label{S-sec:locus}

As $\zeta\to\infty$, only configurations survive on which the squares multiplied by $\zeta$ in Eq.~\eqref{S-eq:Lzeta} vanish. The last square is of order $\zeta^0$ because of the factor $1/A$. So we must solve $\dot X_I=-V_I$ and $\Phi_\perp=0$, with end points in the supports of the boundary states. In this section we find all regular solutions with hermitian $X^I$.

\subsection{The equations}

We work in temporal gauge, with constant ($\tau$-independent) gauge transformations left over. With Eqs.~\eqref{S-eq:e0} and \eqref{S-eq:Phi}, the equations are equivalent to the following list. In terms of
\begin{equation}
Z\equiv X_3-\sinh\tfrac\tau6\,X_8\,,\qquad X_8\equiv\cosh\tfrac\tau6\,\hat X_8\,,
\end{equation}
the condition $\Phi_\perp=0$ is equivalent to the algebraic equations
\begin{align}
&i[Z,X_1]=-\tfrac1{3g}X_2\,,&&i[Z,X_2]=\tfrac1{3g}X_1\,,&&[Z,\hat X_8]=0\,,\nonumber\\
&i[Z,X_4]=\tfrac1{6g}X_7\,,&&i[Z,X_7]=-\tfrac1{6g}X_4\,,&&[X_9,X_I]=0\,,\label{S-eq:alg}\\
&i[Z,X_6]=\tfrac1{6g}X_5\,,&&i[Z,X_5]=-\tfrac1{6g}X_6\,,\nonumber
\end{align}
The sixteen real components of $\Phi_\perp=0$ give exactly these fifteen independent equations. Given Eq.~\eqref{S-eq:alg}, the condition $\dot X_I=-V_I$ is equivalent to the differential equations
\begin{align}
\dot Z&=0\,,\qquad\dot X_9=-\tfrac16\tanh\tfrac\tau6\,X_9\,,\nonumber\\
\dot{\hat X}_8&=\sech^2\tfrac\tau6\,\Big(\tfrac13Z+ig[X_1,X_2]+ig[X_4,X_7]-ig[X_5,X_6]\Big)\,,\label{S-eq:diff}\\
\dot X_1&=ig\cosh^2\tfrac\tau6\,[X_2,\hat X_8]+ig[X_4,X_5]-ig[X_6,X_7]\,,\qquad
\dot X_2=-ig\cosh^2\tfrac\tau6\,[X_1,\hat X_8]+ig[X_4,X_6]+ig[X_5,X_7]\,,\nonumber
\end{align}
and similar equations for $\dot X_4,\ldots,\dot X_7$, which we shall not need.

The boundary states constrain the end points. Let $X'_3$ be the combination~\eqref{S-eq:rot}. At $\tau=\mp L$ it is
\begin{equation}
X'_3(\mp L)=\tanh\tfrac L6\,Z\mp\cosh^2\tfrac L6\,\hat X_8\,.
\label{S-eq:endcol}
\end{equation}
At $\tau=\mp L$ the boundary states are $\ket{\T_\mp}$ and $\ket{\F_\mp}$ of Eqs.~\eqref{S-eq:TL} and~\eqref{S-eq:FL}, which are supported in the rotated variables $X'$. A state $\ket{\T_\mp}$ requires $X_1=X_2=X'_3=0$ at its end. A state $\ket{\F_\mp}$ requires that the three colour vectors of $X_1$, $X_2$ and $X'_3$ form $\rr$ times a rotation matrix, with $\rr\geq0$.

Since $Z$ is constant, we can distinguish cases by its value. For traceless $2\times2$ matrices, $[Z,[Z,X]]=2\Tr(Z^2)\,X$ for every $X$ orthogonal to $Z$. So Eq.~\eqref{S-eq:alg} implies that
\begin{equation}
X_1,X_2\neq0\ \text{ only if }\ \Tr Z^2=\frac1{18g^2}\,,\qquad X_4,\ldots,X_7\neq0\ \text{ only if }\ \Tr Z^2=\frac1{72g^2}\,.
\label{S-eq:cases}
\end{equation}

\subsection{The first family}

Suppose first that $X_1=X_2=0$ at all times. At an end with a state $\ket{\T_\mp}$, $X'_3=0$. At an end with a state $\ket{\F_\mp}$, the colour vectors of $X_1$, $X_2$ and $X'_3$ form $\rr$ times a rotation matrix, and $X_1=X_2=0$ forces $\rr=0$, so again $X'_3=0$. So $X'_3=0$ at both ends, for any choice of the two boundary states.

This case is the only one if one of the boundary states is $\ket{\T_-}$ or $\ket{\T_+}$. Indeed, suppose that $X_1$ or $X_2$ is not zero. Then Eq.~\eqref{S-eq:cases} gives $\Tr(Z^2)=\frac1{18g^2}$, so $X_4,\ldots,X_7$ vanish at all times, and $X_1$, $X_2$ obey linear homogeneous differential equations. Since $\ket{\T_\mp}$ requires $X_1=X_2=0$ at its end, they vanish at all times, which is a contradiction.

By Eq.~\eqref{S-eq:endcol}, $\hat X_8(\mp L)=\pm\sinh\frac L6\,\sech^3\frac L6\,Z$. 
So
\begin{equation}
\mathrm{Tr}Z\hat X_8(L)-\mathrm{Tr}Z\hat X_8(-L)=-2\sinh\tfrac{L}{6} \mathrm{sech}^3\tfrac{L}{6}\mathrm{Tr}(Z^2)\leq0\,.
\end{equation}
But Eqs.~\eqref{S-eq:alg} and \eqref{S-eq:diff} give
\begin{equation}
\frac d{d\tau}\Tr Z\hat X_8=\sech^2\tfrac\tau6\Big(\tfrac13\Tr Z^2+\tfrac16\Tr X_6^2+\tfrac16\Tr X_7^2\Big)\geq\tfrac13\sech^2\tfrac\tau6\,\Tr Z^2\,.
\end{equation}
Since $Z$ is constant, integrating from $-L$ to $L$ with $\int_{-L}^L\sech^2\frac\tau6\,d\tau=12\tanh\frac L6$ and comparing with the end values gives
\begin{equation}
-2\sinh\tfrac L6\,\sech^3\tfrac L6\,\Tr(Z^2)=\Tr Z\hat X_8\Big|_{-L}^{L}\geq4\tanh\tfrac L6\,\Tr(Z^2)\,.
\end{equation}
So $\Tr(Z^2)\leq0$. Since $Z$ is hermitian, $\Tr(Z^2)\geq0$, so $\Tr(Z^2)=0$ and $Z=0$. 
Then Eq.~\eqref{S-eq:alg} gives $X_4=\cdots=X_7=0$, and Eq.~\eqref{S-eq:diff} gives $\dot{\hat X}_8=0$. Finally, the end condition $X'_3=0$ gives $\hat X_8=0$. Only $X_9$ remains, and
\begin{equation}
X_9=\frac M{\cosh(\tau/6)}\,,\qquad X_I=0\ \text{ for }I\neq9\,,
\label{S-eq:fam1}
\end{equation}
with a constant, hermitian and traceless matrix $M$. This is Eq.~\lettereqref{L-eq:family} of the Letter. The boundary states do not constrain $X_9$. So this family exists between any two boundary states.

\subsection{The second family}

Now suppose that $X_1$ and $X_2$ do not vanish, then the boundary states must be $\ket{\F_-}$ and $\ket{\F_+}$. By Eq.~\eqref{S-eq:cases}, $\Tr Z^2=1/(18g^2)$ and $X_4=\cdots=X_7=0$. Up to a constant gauge transformation, $Z=J_3/(3g)$ with $J_i=\sigma_i/2$, and $X_1\propto J_1$, $X_2\propto J_2$ with the same coefficient. Also $X_9=0$, because it commutes with $X_1$ and $X_2$. We are left with two functions $f>0$ and $\nu$,
\begin{equation}
X_1=\frac{f}{3g}J_1\,,\qquad X_2=\frac f{3g}J_2\,,\qquad X_8=\cosh\tfrac\tau6\,\frac\nu{3g}J_3\,,\qquad X_3=\Big(1+\sinh\tfrac\tau6\cosh\tfrac\tau6\,\nu\Big)\frac{J_3}{3g}\,,
\label{S-eq:fam2}
\end{equation}
\begin{equation}
\dot f=-\tfrac13\cosh^2\tfrac\tau6\,\nu\,f\,,\qquad\dot\nu=\tfrac13\sech^2\tfrac\tau6\,(1-f^2)\,,\qquad
\nu(\mp L)=\pm\sech^2\tfrac L6\,\big(\tanh\tfrac L6-f(\mp L)\big)\,.
\label{S-eq:fam2eq}
\end{equation}
The end conditions say that $X'_3$ has the same length as $X_1$ and $X_2$, and the orientation of Eq.~\eqref{S-eq:cone}.

We do not solve Eqs.~\eqref{S-eq:fam2eq} in closed form. Section~\ref{S-sec:second} needs only three properties: there is exactly one solution for each $L$, $\phi=J_3/(3g)$ at $\tau=0$, and the solution tends to the fuzzy sphere as $L\to\infty$. We prove them from the functional~\eqref{S-eq:convex} below, without the solution.

With $f=e^\chi$, these equations are the conditions for an extremum of 
\begin{equation}
\int_{-L}^Ld\tau\,\sech^2\tfrac\tau6\Big[\tfrac12\dot\chi^2+\tfrac1{18}e^{2\chi}-\tfrac19\chi\Big]+\tfrac13\sech^2\tfrac L6\sum_{\tau=\pm L}\Big[e^\chi-\tanh\tfrac L6\,\chi\Big]\,.
\label{S-eq:convex}
\end{equation}
Indeed, with $f=e^\chi$ the first equation of~\eqref{S-eq:fam2eq} gives $\nu=-3\sech^2\frac\tau6\,\dot\chi$, and the second becomes
\begin{equation}
\frac d{d\tau}\Big(\sech^2\tfrac\tau6\,\dot\chi\Big)=\tfrac19\sech^2\tfrac\tau6\,\big(e^{2\chi}-1\big)\,,
\label{S-eq:chiEL}
\end{equation}
which is the Euler--Lagrange equation of the integrand of Eq.~\eqref{S-eq:convex}. The variation at the ends gives the natural conditions $\pm\dot\chi(\pm L)+\frac13\big(f(\pm L)-\tanh\frac L6\big)=0$. With $\dot\chi=-\frac13\cosh^2\frac L6\,\nu$ at the ends, these are the end conditions of Eq.~\eqref{S-eq:fam2eq}. 

\subsubsection{Exactly one solution} 
The functional~\eqref{S-eq:convex} is strictly convex in $\chi$: $\frac12\dot\chi^2$ is a non-negative quadratic form, $e^{2\chi}$ and $e^\chi$ are strictly convex, the other terms are linear, and $\sech^2\frac\tau6>0$. It grows as $\chi\to+\infty$ through $e^{2\chi}$, and as $\chi\to-\infty$ through the linear terms, because $\tanh\frac L6>0$. So it has exactly one critical point, its minimum, and there is exactly one solution for each $L$. We do not give the functional-analytic details of the existence of the minimum.

\subsubsection{The bounds $\tanh\frac L6<f<1$} 
The end conditions give the slopes $\dot\chi(L)=\frac13\big(\tanh\frac L6-f(L)\big)$ and $\dot\chi(-L)=\frac13\big(f(-L)-\tanh\frac L6\big)$. Suppose that $\max f\geq1$. At an interior maximum, $\dot\chi=0$ and $\ddot\chi\leq0$, so Eq.~\eqref{S-eq:chiEL} gives $f\leq1$. The case $f=1$ there gives $\chi\equiv0$, by uniqueness of the initial-value problem, which contradicts $\dot\chi(L)<0$. At an end, $f\geq1$ makes the slope point into the interval, so $f$ is larger nearby and the end is not the maximum. So $f<1$. At an interior minimum, Eq.~\eqref{S-eq:chiEL} would need $f\geq1$, so the minimum is at an end, where the slopes require $f\geq\tanh\frac L6$. Equality is excluded, because there $\dot\chi=0$ and Eq.~\eqref{S-eq:chiEL} with $f<1$ makes $f$ smaller nearby. So $f>\tanh\frac L6$.

\subsubsection{The limit $L\to\infty$} 
Since $\tanh\frac L6\to1$, the bounds give $f\to1$ uniformly. Since $f<1$, Eq.~\eqref{S-eq:fam2eq} gives $\dot\nu>0$, so $\nu$ increases from $\nu(-L)=-\sech^2\frac L6\,\big(f(-L)-\tanh\frac L6\big)$ to $\nu(L)=\sech^2\frac L6\,\big(f(L)-\tanh\frac L6\big)$, and $\vert\nu\vert<\sech^2\frac L6\,\big(1-\tanh\frac L6\big)$. For $\vert\tau\vert\leq L$ this gives $\vert\cosh\frac\tau6\,\nu\vert<\sech\frac L6$ and $\vert\sinh\frac\tau6\cosh\frac\tau6\,\nu\vert<\tanh\frac L6\,\big(1-\tanh\frac L6\big)$. Both tend to zero, so by Eq.~\eqref{S-eq:fam2} the solution tends to the fuzzy sphere $X^i=J^i/(3g)$, $X_8=0$, uniformly in $\tau$. At $\tau=0$, $\sinh0=0$ gives $X_3=J_3/(3g)$ for every $L$ and every $\nu$, and $X_9=0$ on the whole family. So $\phi=J_3/(3g)$ at $\tau=0$.

\section{The contribution of the first family}
\label{S-sec:first}

In this section we compute the contribution of the family~\eqref{S-eq:fam1}. The variable of integration is the matrix $M$, or
\begin{equation}
v=36g^2\,\Tr M^2\,,\qquad k\equiv\sqrt{2v}\,.
\end{equation}
By a gauge transformation we take $M=\frac{\sqrt v}{6g}T_3$. The colour components $1,2$ of the fluctuations are charged under $M$, and the component $3$ is neutral.

Its contribution to each entry of $W_t$ follows from the amplitude~\eqref{S-eq:amp}, a matrix element between two boundary states, through the limits~\eqref{S-eq:limits}. We evaluate the amplitude with two tools. For the bosons we use the Euclidean path integral, with the wave functions of the states as weights at the two ends (Sec.~\ref{S-sec:method}). For the fermions we use operators, because the transport~\eqref{S-eq:transport} gives their evolution directly from the bosonic solutions. In both cases the states enter only at the ends. The classical weight is the same for every entry. The bosonic determinant $D_{\rm b}$ and the fermionic determinant $D_{\rm f}$ are computed with the state $\ket\T$ at both ends, and with the weight they give the entry $\T$--$\T$. The entries $\T$--$\F$ and $\F$--$\F$ then change only the ends where $\ket\F$ replaces $\ket\T$.

\subsection{A one-dimensional model of the computation}
\label{S-sub:toy}

The computation of this section combines three standard steps: a Gaussian integral whose end values are integration variables, the evolution of fermions between two different Fock states, and Wick's theorem for such matrix elements. We first show them in the quantum mechanics of one boson $x$ and two complex fermions $\psi_1,\psi_2$, where each step takes one line. Table~\ref{S-tab:toy} then maps each step of the model to the computation of this section.

\emph{The model and the amplitude.} Let
\begin{equation}
H=\tfrac12p^2+V_{\rm b}(x)+H_{\rm f}\,,\qquad H_{\rm f}=\varpi_{\rm f}\big(\bar\psi_1\psi_1+\bar\psi_2\psi_2\big)+\varsigma\big(\bar\psi_1\bar\psi_2+\psi_2\psi_1\big)\,,
\label{S-eq:toyH}
\end{equation}
with $\{\psi_j,\bar\psi_k\}=\delta_{jk}$, and let $V_{\rm b}$ have a minimum at $x_0$, with $V_{\rm b}''(x_0)=\varpi_{\rm b}^2$. The term with $\varsigma$ makes $H_{\rm f}$ quadratic but not diagonal in the modes of the Fock vacuum $\ket0$, which obeys $\psi_j\ket0=0$. In general the coefficients of $H_{\rm f}$ depend on $x$. Around $x_0$, their dependence on $x-x_0$ gives terms with one bosonic fluctuation and two fermions, which are cubic in the fluctuations. At quadratic order only their values at $x_0$ remain. So at this order $H_{\rm f}$ commutes with $x$ and $p$, and the evolution is the product $U=U_{\rm b}U_{\rm f}$ of a bosonic and a fermionic evolution. The boundary states are
\begin{equation}
\bra{\rm out}=\int dx_{\rm out}\,\varphi_{\rm out}(x_{\rm out})^*\bra{x_{\rm out}}\otimes\bra0\,,\qquad
\ket{\rm in}=\int dx_{\rm in}\,\varphi_{\rm in}(x_{\rm in})\ket{x_{\rm in}}\otimes\big(1+c(x_{\rm in})\,\bar\psi_1\bar\psi_2\big)\ket0\,.
\label{S-eq:toystates}
\end{equation}
The fermion part of $\ket{\rm in}$ depends on the end value $x_{\rm in}$, as the fermion part of $\ket\F$ depends on $\rr$ and $S$. With an operator $\mathcal O(x)$ inserted at $\tau=0$, as in Eq.~\eqref{S-eq:amp}, the amplitude on the interval $-L\leq\tau\leq L$ is
\begin{equation}
\bra{\rm out}U(L,0)\,\mathcal O\,U(0,-L)\ket{\rm in}=\int dx_{\rm in}\,dx_{\rm out}\,\varphi_{\rm out}(x_{\rm out})^*\varphi_{\rm in}(x_{\rm in})\,\mathcal F(x_{\rm in})\int_{x(-L)=x_{\rm in}}^{x(L)=x_{\rm out}}\mathcal Dx\,\mathcal O\big(x(0)\big)\,e^{-S_{\rm b}[x]}\,,
\label{S-eq:toyamp}
\end{equation}
where $S_{\rm b}$ is the Euclidean action of the boson. The insertion acts only on the boson, so $U_{\rm f}(L,0)\,U_{\rm f}(0,-L)=U_{\rm f}(L,-L)$, and the fermion factor is
\begin{equation}
\mathcal F(x_{\rm in})=\bra0U_{\rm f}\big(1+c(x_{\rm in})\,\bar\psi_1\bar\psi_2\big)\ket0=\bra0U_{\rm f}\ket0\Big[1+c(x_{\rm in})\ev{\bar\psi_1\bar\psi_2}\Big]\,,\qquad
\ev{\bar\psi_1\bar\psi_2}\equiv\frac{\bra0U_{\rm f}\,\bar\psi_1\bar\psi_2\ket0}{\bra0U_{\rm f}\ket0}\,,
\label{S-eq:toyF}
\end{equation}
with $U_{\rm f}=U_{\rm f}(L,-L)$. The bosons and the fermions are coupled only through the end value $x_{\rm in}$, which is integrated last.

\emph{Bosons.} Write $x=x_0+q$. Then $S_{\rm b}[x]=S_{\rm b}[x_0]+S^{(2)}[q]+O(q^3)$, with
\begin{equation}
S^{(2)}[q]=\frac12\int_{-L}^Ld\tau\,\big(\dot q^2+\varpi_{\rm b}^2q^2\big)\,.
\end{equation}
There is no linear term, because $V_{\rm b}'(x_0)=0$. The end values of $q$ are not zero: they are $q_{\rm in}=x_{\rm in}-x_0$ and $q_{\rm out}=x_{\rm out}-x_0$, which are integrated with the wave functions. A Gaussian integral with nonzero end values needs a second split, $y=q_{\rm cl}+\delta q$. Here $q_{\rm cl}$ solves $\ddot q_{\rm cl}=\varpi_{\rm b}^2q_{\rm cl}$ with the end values $q_{\rm in}$ and $q_{\rm out}$, and $\delta q$ vanishes at both ends. The cross term vanishes,
\begin{equation}
\int_{-L}^Ld\tau\,\big(\dot q_{\rm cl}\,\delta\dot q+\varpi_{\rm b}^2q_{\rm cl}\,\delta q\big)=\Big[\dot q_{\rm cl}\,\delta q\Big]_{-L}^L-\int_{-L}^Ld\tau\,\delta q\,\big(\ddot q_{\rm cl}-\varpi_{\rm b}^2q_{\rm cl}\big)=0\,,
\end{equation}
the first term because $\delta q$ vanishes at the ends, and the second because $q_{\rm cl}$ solves the equation of motion. So $S^{(2)}[q]=S^{(2)}[q_{\rm cl}]+S^{(2)}[\delta q]$. On the solution, $S^{(2)}$ is a boundary term,
\begin{equation}
S^{(2)}[q_{\rm cl}]=\frac12\Big[q_{\rm cl}\,\dot q_{\rm cl}\Big]_{-L}^L=\frac{\varpi_{\rm b}}{2\sinh2\varpi_{\rm b}L}\Big[\big(q_{\rm in}^2+q_{\rm out}^2\big)\cosh2\varpi_{\rm b}L-2q_{\rm in}q_{\rm out}\Big]\,,
\label{S-eq:toycl}
\end{equation}
and the integral over $\delta q$ does not depend on the end values. By the method of Gel'fand and Yaglom,
\begin{equation}
\int_{\delta q(\pm L)=0}\mathcal D\delta q\,e^{-S^{(2)}[\delta q]}=\Big(\frac{\varpi_{\rm b}}{2\pi\sinh2\varpi_{\rm b}L}\Big)^{1/2}\,.
\label{S-eq:toyGY}
\end{equation}
So the path integral in Eq.~\eqref{S-eq:toyamp} becomes $e^{-S_{\rm b}[x_0]}$ times Eq.~\eqref{S-eq:toyGY} times $e^{-S^{(2)}[q_{\rm cl}]}$, an ordinary function of the end values, which is then integrated with the wave functions. The insertion is $\mathcal O(x(0))=\mathcal O(x_0)+\mathcal O'(x_0)\big[q_{\rm cl}(0)+\delta q(0)\big]+\ldots$. Its first term leaves the path integral. In the computation below the other terms vanish as $\zeta\to\infty$, because the fluctuations are of order $\zeta^{-1/2}$ and the amplitude does not depend on $\zeta$. As $L\to\infty$, the term $-2q_{\rm in}q_{\rm out}$ in Eq.~\eqref{S-eq:toycl} falls like $e^{-2\varpi_{\rm b}L}$ relative to the others, and the amplitude factorises into one factor for each end. As a check, with the normalised ground state $(\varpi_{\rm b}/\pi)^{1/4}e^{-\varpi_{\rm b}q^2/2}$ as the wave function at both ends, no fermions and $\mathcal O=1$, Eqs.~\eqref{S-eq:toycl} and \eqref{S-eq:toyGY} give $e^{-\varpi_{\rm b}L}$, which is $e^{-2E_0L}$ with the ground-state energy $E_0=\varpi_{\rm b}/2$. Here we set $V_{\rm b}(x_0)=0$.

\emph{Fermions: one contraction.} The bra $\bra0$ obeys $\bra0\bar\psi_1=0$. We move $\bar\psi_1$ through $U_{\rm f}=e^{-2LH_{\rm f}}$,
\begin{equation}
0=\bra0\bar\psi_1U_{\rm f}=\bra0U_{\rm f}\,\bar\psi_1(2L)\,,\qquad\bar\psi_1(\tau)=e^{\tau H_{\rm f}}\,\bar\psi_1\,e^{-\tau H_{\rm f}}\,.
\end{equation}
The Heisenberg equations $\partial_\tau\bar\psi_1=\varpi_{\rm f}\bar\psi_1+\varsigma\psi_2$ and $\partial_\tau\psi_2=\varsigma\bar\psi_1-\varpi_{\rm f}\psi_2$ are linear, because $H_{\rm f}$ is quadratic. Their solution gives $\bar\psi_1(2L)=\mathsf E_{11}\bar\psi_1+\mathsf E_{12}\psi_2$, with
\begin{equation}
\mathsf E_{11}=\cosh2\bar\varpi L+\frac{\varpi_{\rm f}}{\bar\varpi}\sinh2\bar\varpi L\,,\qquad\mathsf E_{12}=\frac{\varsigma}{\bar\varpi}\sinh2\bar\varpi L\,,\qquad\bar\varpi=\big(\varpi_{\rm f}^2+\varsigma^2\big)^{1/2}\,.
\end{equation}
So the bra $\bra0U_{\rm f}$ is annihilated by a mixture of a creation and an annihilation operator of $\ket0$,
\begin{equation}
\bra0U_{\rm f}\big(\mathsf E_{11}\bar\psi_1+\mathsf E_{12}\psi_2\big)=0\,.
\label{S-eq:toyrel}
\end{equation}
We act with it on $\bar\psi_2\ket0$, and use $\psi_2\bar\psi_2\ket0=\ket0$. This gives the contraction. A direct computation in the sector spanned by $\ket0$ and $\bar\psi_1\bar\psi_2\ket0$ gives the denominator:
\begin{equation}
\ev{\bar\psi_1\bar\psi_2}=-\frac{\mathsf E_{12}}{\mathsf E_{11}}\,,\qquad\bra0U_{\rm f}\ket0=e^{-2\varpi_{\rm f}L}\,\mathsf E_{11}\,.
\label{S-eq:toycontr}
\end{equation}
The second result is the method of Gel'fand and Yaglom for fermions: up to the factor $e^{-2\varpi_{\rm f}L}$, which comes from the ordering constant of $H_{\rm f}$ and does not depend on $\varsigma$, the amplitude is a block of the evolution matrix, here the $1\times1$ block $\mathsf E_{11}$. It enters the amplitude in the numerator. The contraction is nonzero only because $\varsigma\neq0$.

\emph{Fermions: several contractions.} With more modes and more creation operators, write $\bra\Lambda=\bra0U_{\rm f}$. As in Eq.~\eqref{S-eq:toyrel}, $\bra\Lambda$ is annihilated by linear combinations of the $\psi_j$ and the $\bar\psi_j$. If the matrix of the coefficients of the $\bar\psi_j$ is invertible, we solve these relations for the creation operators,
\begin{equation}
\bra\Lambda\bar\psi_l=\sum_j\mathcal C_{lj}\bra\Lambda\psi_j\,.
\label{S-eq:toyC}
\end{equation}
For four creation operators, we first replace $\bar\psi_1$,
\begin{equation}
\bra\Lambda\bar\psi_1\bar\psi_2\bar\psi_3\bar\psi_4\ket0=\sum_j\mathcal C_{1j}\bra\Lambda\psi_j\bar\psi_2\bar\psi_3\bar\psi_4\ket0\,.
\end{equation}
Then we move $\psi_j$ to the right with $\{\psi_j,\bar\psi_k\}=\delta_{jk}$. At the right end $\psi_j\ket0=0$. One term remains for each creation operator that $\psi_j$ passes,
\begin{equation}
\psi_j\bar\psi_2\bar\psi_3\bar\psi_4\ket0=\big(\delta_{j2}\,\bar\psi_3\bar\psi_4-\delta_{j3}\,\bar\psi_2\bar\psi_4+\delta_{j4}\,\bar\psi_2\bar\psi_3\big)\ket0\,.
\end{equation}
So $\bar\psi_1$ is now paired with $\bar\psi_2$, $\bar\psi_3$ or $\bar\psi_4$, with the weight $\mathcal C_{12}$, $\mathcal C_{13}$ or $\mathcal C_{14}$, and with a sign that counts the operators that $\psi_j$ passed. The same two steps give $\bra\Lambda\bar\psi_l\bar\psi_m\ket0=\mathcal C_{lm}\ev{\Lambda|0}$. So $\mathcal C_{lm}=\ev{\bar\psi_l\bar\psi_m}$ is the contraction, defined as in Eq.~\eqref{S-eq:toyF}, and
\begin{equation}
\ev{\bar\psi_1\bar\psi_2\bar\psi_3\bar\psi_4}=\mathcal C_{12}\mathcal C_{34}-\mathcal C_{13}\mathcal C_{24}+\mathcal C_{14}\mathcal C_{23}={\rm Pf}\,\mathcal C\,.
\label{S-eq:toyPf}
\end{equation}
With $2n$ creation operators the same recursion gives the Pfaffian of the $2n\times2n$ matrix of contractions, a sum of $(2n-1)(2n-3)\cdots1$ terms. This is Wick's theorem~\cite{Wick:1950ee} for matrix elements between two different Fock vacua~\cite{Balian:1969}. It has two conditions. $H_{\rm f}$ must be quadratic, so that the relations~\eqref{S-eq:toyC} are linear. And the overlap $\ev{\Lambda|0}$ must not vanish, which is equivalent to the invertibility above~\cite[Sec.~5]{Balian:1969}. In the model with two modes, $\mathcal C_{12}=-\mathsf E_{12}/\mathsf E_{11}$.

\emph{What changes in the computation below.} Three things. First, $x_0$ is replaced by the family~\eqref{S-eq:fam1}, and its variable $M$ is integrated last, with the classical weight and the insertion on the family. Second, $S^{(2)}$ carries the factor $\zeta$, so the fluctuations are of order $\zeta^{-1/2}$, and the quadratic order is exact as $\zeta\to\infty$. Third, we do not solve the Heisenberg equations of the fermions. Eq.~\eqref{S-eq:transport} moves the whole charge $Q$, which contains bosons and fermions, so it involves the full evolution $U_\zeta$. But $U_\zeta=U_{\rm b}U_{\rm f}$ at quadratic order, $U_{\rm b}$ commutes with $\Theta$, and $U_{\rm b}$ moves the bosonic operators along classical solutions. So Eq.~\eqref{S-eq:Ftransport} is a statement about $U_{\rm f}$ alone, and it gives each fermion solution from a bosonic one. In particular, at an end with $\ket\F$, the bosonic solution that gives the contractions is the solution $X_{\rm cl}$ of the second split. So the same coefficients appear in the bosonic exponent and in the contractions.

\begin{table}[h]
\caption{The model of Sec.~\ref{S-sub:toy} and the computation of Secs.~\ref{S-sub:weight}--\ref{S-sub:FF}.}
\label{S-tab:toy}
\begin{ruledtabular}
\begin{tabular}{ll}
Model & This section\\
\hline
boson $x$ and saddle $x_0$ & fluctuations around the family~\eqref{S-eq:fam1}; $M$ integrated last\\
end values $x_{\rm in}$, $x_{\rm out}$ & $X_{\rm n}=\rr S$ at an end with $\ket\F$; $X_{\rm n}=0$ at an end with $\ket\T$\\
$S^{(2)}[q]$ & Eq.~\eqref{S-eq:S2}\\
second split $y=q_{\rm cl}+\delta q$ & $X=X_{\rm cl}+\delta X$, Eq.~\eqref{S-eq:split}\\
$S^{(2)}[q_{\rm cl}]$, Eq.~\eqref{S-eq:toycl} & Eqs.~\eqref{S-eq:alpha} and \eqref{S-eq:FFbos}\\
cross term $-2q_{\rm in}q_{\rm out}$ & cross term of the entry $\F$--$\F$, Eq.~\eqref{S-eq:FFbos}\\
integral over $\delta q$, Eq.~\eqref{S-eq:toyGY} & $1/D_{\rm b}$, Eq.~\eqref{S-eq:Db}\\
insertion $\mathcal O(x_0)$ & $\Tr e^{t\phi}$ on the family, Sec.~\ref{S-sub:weight}\\
modes $\psi_j$ and vacuum $\ket0$ & modes $\beta_{i\ca}$ and vacuum $\ket{0_-}$, Eqs.~\eqref{S-eq:Vminus} and \eqref{S-eq:beta}\\
bra $\bra0$ & bra $\bra{\T_+}$\\
pairing term with $\varsigma$ & terms of $H_\zeta$ not diagonal in the modes of $\ket{0_-}$; they pair the charges $+k$ and $-k$\\
$\bra0U_{\rm f}\ket0$, Eq.~\eqref{S-eq:toycontr} & $D_{\rm f}$, Eq.~\eqref{S-eq:Df}\\
Heisenberg equations solved directly & Eq.~\eqref{S-eq:Ftransport}: fermion solutions from bosonic ones\\
relation~\eqref{S-eq:toyrel} & relation~\eqref{S-eq:Frel}\\
$\ev{\bar\psi_1\bar\psi_2}=-\mathsf E_{12}/\mathsf E_{11}$ & contractions~\eqref{S-eq:contr}\\
$c(x_{\rm in})$ & $e^{\mathcal P}$ and the modes $d$, which depend on $\rr$ and $S$\\
Pfaffian~\eqref{S-eq:toyPf} & Pfaffian~\eqref{S-eq:Pf} and that of the entry $\F$--$\F$\\
integral over $x_{\rm in}$ & integral over the cone\\
no counterpart & the limit $\zeta\to\infty$, which makes the quadratic order exact\\
\end{tabular}
\end{ruledtabular}
\end{table}

\subsection{Classical weight and insertion}
\label{S-sub:weight}

The localising term vanishes on the family, except for the last square in Eq.~\eqref{S-eq:Lzeta}. 
On the family only $X_9$ is nonzero, so $\Phi=\frac16X_9\gamma^{123}\gamma^9\vep(\tau)$. Of the seven $n$, only $n=i\gamma^{12}\vep(\tau)$ gives a nonzero $\re n^\dagger\Phi$, namely $-\frac13X_9$, so that this square gives $\frac1{72}\Tr X_9^2/\cosh^2\frac\tau6$ for $\zeta\to\infty$. Together with $\mathcal L^{\rm (bos)}$, we have
\begin{equation}
\mathcal L^{\rm (bos)}_\infty=\Tr\Big[\tfrac12\dot X_9^2+\tfrac1{72}X_9^2+\tfrac1{72}\sech^2\tfrac\tau6\,X_9^2\Big]=\tfrac1{36}\sech^2\tfrac\tau6\,\Tr M^2\,.
\end{equation}
The integral over $-L<\tau<L$ is $\frac13\tanh\frac L6\,\Tr M^2$. Both boundary states contain the Gaussian $e^{-\frac1{12}\tanh\frac L6\Tr X_9^2}$, with $X_9=M\sech\frac L6$. The total exponent is $-\frac16(3\tanh\frac L6-\tanh^3\frac L6)\Tr M^2$. As $L\to\infty$, the weight tends to
\begin{equation}
e^{-\frac13\Tr M^2}=e^{-av}\,,\qquad a=\frac1{108g^2}\,.
\label{S-eq:weight1}
\end{equation}
At $\tau=0$, $\phi=-iM$ has the eigenvalues $\pm i\sqrt v/(6\sqrt2g)=\pm i\sqrt{3av/2}$. So $\Tr e^{t\phi}=2\cos(t\sqrt{3av/2})$. The measure of the three components of $M$ is flat. After the angular integration it is proportional to $\sqrt v\,dv$.

\subsection{Bosonic fluctuations}
 
The fluctuations of $X_9$ do not depend on $M$. We expand $X_1,\ldots,X_8$ to second order, with the rescaled time $\theta$,
\begin{equation}
\sin\theta=\tanh\tfrac\tau6\,,\qquad d\tau=6\cosh\tfrac\tau6\,d\theta\,,\qquad\tan\theta=\sinh\tfrac\tau6\,,\qquad-\theta_L\leq\theta\leq\theta_L\,.
\end{equation}
From Eqs.~\eqref{S-eq:Phi} and \eqref{S-eq:Lzeta} one finds, for $\zeta\to\infty$, for each colour component,
\begin{equation}
S^{(2)}=\frac\zeta3\int_{-\theta_L}^{\theta_L}d\theta\Big[\sum_{I=1}^8u_I^2+(k^2+4)(X_1^2+X_2^2)+(k^2+1)(X_4^2+\cdots+X_7^2)+k^2(X_3^2+X_8^2)\Big]\,,
\label{S-eq:S2}
\end{equation}
\begin{align}
u_{1,2}&=\partial_\theta X_{1,2}-2\tan\theta\,X_{1,2}\,,&u_3&=\partial_\theta X_3-2\tan\theta\,X_3-X_8\,,\nonumber\\
u_{4,\ldots,7}&=\partial_\theta X_{4,\ldots,7}+\tan\theta\,X_{4,\ldots,7}\,,&u_8&=\partial_\theta X_8+\tan\theta\,X_8-2X_3\,,\label{S-eq:u}
\end{align}
This holds for the charged components. 
For the neutral one set $k=0$. The $u_I^2$ come from the squares $(\dot X_I+V_I)^2$ and the other terms from $\nrm{\Phi_\perp}^2$. The terms with $k$ come from the commutators $[X_I,X_9]$. The terms of $\mathcal L^{\rm (bos)}$ are of order $\zeta^0$ and drop out. This includes the terms linear in the fluctuations, which are present because the family does not solve the equations of motion of $\mathcal L^{\rm (bos)}$. They shift the fluctuations by an amount of order $\zeta^{-1}$.
 
At each end we distinguish three normal components, $X_{\rm n}=(X_1,X_2,X'_3)$, and five tangential ones, $X_{\rm t}=(X_4,\ldots,X_7,X'_8)$, with $X'_{3,8}$ from Eq.~\eqref{S-eq:rot}. They are normal and tangential to the support $X'^i=0$ of $\ket\T$, Eq.~\eqref{S-eq:TL}. We define $u_{\rm n}$ and $u_{\rm t}$ in the same way. The state $\ket\T$ sets $X_{\rm n}=0$. Its Gaussian in $X_{\rm t}$ is negligible as $\zeta\to\infty$. So $X_{\rm t}$ is integrated freely, and the variation of $S^{(2)}$ gives the natural condition $u_{\rm t}=0$. The variable $u_I$ is proportional to the momentum conjugate to $X_I$. So the equations of motion determine $(X,u)$ at $\theta_L$ as linear functions of $(X,u)$ at $-\theta_L$. By the method of Gel'fand and Yaglom, the Gaussian integral between two states $\ket\T$ over the charged components, which form one complex field for each $I$, is, up to a constant, $1/D_{\rm b}$ with
\begin{equation}
D_{\rm b}(k)=\det\frac{\partial(X_{\rm n},u_{\rm t})|_{\theta_L}}{\partial(u_{\rm n},X_{\rm t})|_{-\theta_L}}\,,\qquad(X_{\rm n},u_{\rm t})|_{-\theta_L}=0\,.
\label{S-eq:Db}
\end{equation}
We use this method because it applies to any linear boundary conditions: the same computation covers the conditions of $\ket{\T_\mp}$ and $\ket{\F_\mp}$ at either end, at finite $L$. The index method of Ref.~\cite{Asano:2012zt} instead assumes an infinite time interval, with fluctuations that vanish at infinity around a classical vacuum; our boundary states at finite $L$, in particular those of type $\F$, are of a different kind.

\subsection{Fermionic fluctuations}

Here the goal is the fermion determinant $D_{\rm f}$, which by the method of Gel'fand and Yaglom needs the solutions of the fermion equations of motion; we do not solve these equations directly, because supersymmetry obtains their solutions from the bosonic ones. 
The argument has three steps.

\emph{The charge at second order.} 
Expand around the family. 
To second order in the fluctuations, $Q(\tau)=\Tr[(P^I\gamma^I\vep(\tau)+\Phi)^\top\Theta]$ is bilinear: each term is one bosonic fluctuation times one fermion. 
The family itself also gives a term linear in the fermions without a bosonic fluctuation. On the family $P_9=i\dot X_9$, and $P_9\gamma^9\vep(\tau)+\frac16X_9\gamma^{123}\gamma^9\vep(\tau)$ lies along $i\gamma^{12}\vep(\tau)$. Since $X_9\propto T_3$, this term contains only the neutral fermions $\Theta_3$. Its coefficient does not depend on $\zeta$, and the term is negligible as $\zeta\to\infty$; we drop it.

\emph{From the charge to one solution.} 
At second order $H_\zeta$ is quadratic and has no term with one bosonic fluctuation and one fermion, because such a term would be odd in the fermions. 
So $U_\zeta$ is the product of a bosonic and a fermionic evolution, and the bosonic operators evolve by the linear classical equations of motion. 
By Eq.~\eqref{S-eq:transport}, $U_\zeta$ carries $Q(\tau)$ along. 
Commuting both sides of Eq.~\eqref{S-eq:transport} with a linear combination of the bosonic fluctuations replaces the bosonic operators in $Q$ by the values of one classical solution of the bosonic equations in Euclidean time. 
Only the parts of $P$, $\Phi$ and $V$ linear in the fluctuations $\delta X$ around the family enter. 
On such a solution the momentum takes the value $\delta P_I=i(A\,\delta\dot X_I+4\zeta\cosh\frac\tau6\,\delta V_I)$, from the Legendre transformation of Eq.~\eqref{S-eq:Hbos}. The linear part $\delta\Phi$ of $\Phi$ contains the commutators $ig[X_9,\delta X^J]\gamma^{9J}\vep(\tau)$, which carry all the dependence on $k$. The result is a numerical spinor $\Psi(\tau)=\delta P^I\gamma^I\vep(\tau)+\delta\Phi$, and Eq.~\eqref{S-eq:transport} becomes
\begin{equation}
U_\zeta(\tau_2,\tau_1)\,\Psi(\tau_1)^\top\Theta=\Psi(\tau_2)^\top\Theta\;U_\zeta(\tau_2,\tau_1)\,.
\label{S-eq:Ftransport}
\end{equation}
Eq.~\eqref{S-eq:transport} is an operator identity for the whole charge, which contains bosons and fermions. Eq.~\eqref{S-eq:Ftransport} contains only fermions: $\Psi(\tau)$ is a numerical spinor built from one bosonic solution, and $\Psi(\tau)^\top\Theta$ is a linear combination of fermion operators. 
It says that $\Psi(\tau)^\top\Theta$ is conserved: $U_\zeta^{-1}\Psi(\tau)^\top\Theta\,U_\zeta$ does not depend on $\tau$. Equivalently, $\Psi(\tau)$ solves the equation of motion of the fermions, $d\Psi/d\tau=-\mathcal K\Psi$, where $\frac12\Theta^\top\mathcal K\Theta$ is the part of $H_\zeta$ quadratic in the fermions. Eq.~\eqref{S-eq:Ftransport} holds up to the term linear in the fermions that we dropped above. With that term written as $\Xi_0^\top\Theta$, the exact statement is $d\Psi/d\tau+\mathcal K\Psi=-(\partial_X\mathcal K\cdot\delta X)\,\Xi_0$. The right side vanishes for the neutral components and is of relative order $1/\zeta$ for the charged ones. 
So supersymmetry maps each solution of the bosonic equations to a solution of the fermionic ones. For a charged component with $k\neq0$ there are sixteen bosonic solutions, and the fermions have sixteen spinor components. So Eq.~\eqref{S-eq:Ftransport} fixes the evolution of the charged fermions completely.
 
We evaluate $\Psi$ with Eqs.~\eqref{S-eq:e0}, \eqref{S-eq:epsprop} and \eqref{S-eq:Hzeta}. In the basis~\eqref{S-eq:basis}, up to a common factor and to corrections of relative order $1/\zeta$, it is
\begin{equation}
\Psi\propto\sum_{I=1}^8\Big(A\,u_I\,\gamma^I\hvep-y_I\,\gamma^I\hvep^*\Big)\,,
\label{S-eq:Fspinor}
\end{equation}
where the $u_I$ are those of Eq.~\eqref{S-eq:u}, and the $y_I$ are
\begin{align}
y_1&=kX_1+2X_2\,,&y_4&=kX_4-X_7\,,&y_5&=kX_5+X_6\,,&y_3&=kX_3\,,\nonumber\\
y_2&=kX_2-2X_1\,,&y_7&=kX_7+X_4\,,&y_6&=kX_6-X_5\,,&y_8&=kX_8\,.
\label{S-eq:y}
\end{align}
For the component of the opposite charge, $k$ is replaced by $-k$. The terms with $A\,u_I$ are the momenta. The determinants of these $2\times2$ systems are $k^2+4$, $k^2+1$, $k^2+1$, and $k^2$.

Next we need the boundary states. In the basis~\eqref{S-eq:basis}, the spinors $\Sigma_\mp\xi$ of Sec.~\ref{S-sec:ward} are the following. At $\tau=-L$, $\ket{\T_-}$ is annihilated by
\begin{equation}
\xi^\top\Theta_\ca\quad\text{with}\quad\xi\in\mathcal V_-={\rm span}\big\{\gamma_{\rm n}\hvep,\ \gamma_{\rm t}\hvep^*\big\}\,,
\label{S-eq:Vminus}
\end{equation}
where $\gamma_{\rm n}$ and $\gamma_{\rm t}$ denote the gamma matrices in the three normal and the five tangential directions. At $\tau=L$, $\ket{\T_+}$ is annihilated by the $\xi^\top\Theta_\ca$ with $\xi\in\mathcal V_+={\rm span}\{\gamma_{\rm n}\hvep^*,\gamma_{\rm t}\hvep\}$. So, in terms of the charged fermions, the initial state is annihilated by the eight modes of $\mathcal V_-$, and the final state by those of $\mathcal V_+$. The amplitude between them is the determinant of the $8\times8$ matrix that evolves $\mathcal V_-$ from $-L$ to $L$ and projects on $\mathcal V_+$. By Eqs.~\eqref{S-eq:Ftransport} and \eqref{S-eq:Fspinor}, up to powers of $A(\pm L)$ that do not depend on $k$, it is
\begin{equation}
D_{\rm f}(k)=\det\frac{\partial(y_{\rm n},u_{\rm t})|_{\theta_L}}{\partial(u_{\rm n},y_{\rm t})|_{-\theta_L}}\,,\qquad(y_{\rm n},u_{\rm t})|_{-\theta_L}=0\,.
\label{S-eq:Df}
\end{equation}
This is the method of Gel'fand and Yaglom for fermions. The eight annihilation conditions of each Fock state act as eight linear boundary conditions on the first-order fermion equation, and the amplitude is the determinant of the corresponding $8\times8$ block of the evolution matrix. It enters the amplitude in the numerator, while $D_{\rm b}$ enters in the denominator. The two blocks are related by supersymmetry: by Eqs.~\eqref{S-eq:Ftransport} and \eqref{S-eq:Fspinor}, the fermion evolution matrix in the variables $(u,y)$ is the bosonic one in the variables $(u,X)$, conjugated by the constant map $X\mapsto y$.
Now $y_{\rm n}=0$ is the same as $X_{\rm n}=0$. So this is the same boundary problem as in Eq.~\eqref{S-eq:Db}. The two determinants differ only by the change of variables from $X$ to $y$,
\begin{equation}
\frac{D_{\rm f}}{D_{\rm b}}=\det\frac{\partial y_{\rm n}}{\partial X_{\rm n}}\bigg/\det\frac{\partial y_{\rm t}}{\partial X_{\rm t}}=\frac{(k^2+4)\,k}{(k^2+1)^2\,k}=\frac{k^2+4}{(k^2+1)^2}\,.
\label{S-eq:ratio}
\end{equation}
The solutions themselves, and all dependence on $L$, have cancelled. Normalised to one at $k=0$,
\begin{equation}
\wtv(v)=\frac{k^2+4}{4(k^2+1)^2}\bigg|_{k^2=2v}=\frac{v+2}{2(1+2v)^2}\,,
\label{S-eq:w}
\end{equation}
which is $\wtv$ of Eq.~\lettereqref{L-eq:wrho} of the Letter. This is the one-loop factor that Ref.~\cite{Asano:2012zt} finds for the trivial vacuum.

\emph{No phase.} For real fermions the Gaussian integral is in general a Pfaffian, which can carry a phase. Here no phase depends on $v$. The charged components form complex fermions of charge $\pm k$, and the quadratic part of $H_\zeta$ couples only $+k$ to $-k$, so the Pfaffian is the determinant $D_{\rm f}$, up to a sign independent of $k$. By Eq.~\eqref{S-eq:ratio}, $D_{\rm f}/D_{\rm b}$ is real and positive for all real $k$, so $D_{\rm f}$ does not change sign as $v$ varies. The neutral fermions do not couple to $M$, so their contribution is a constant, which goes into the overall normalisation of Sec.~\ref{S-sec:assembly}. 

\subsection{The entry $\T$--$\T$}

The contribution of the first family to $\mathcal A_{\T\T}$ is thus $\int d^3M\,e^{-\frac13\Tr M^2}\wtv(v)\,2\cos(t\sqrt{3av/2})$ for $L\to\infty$, up to a constant. To pass from $M$ to $v$, write $M=M_\ca T_\ca$, so that $\Tr M^2=M_\ca M_\ca\equiv|M|^2$ and $v=36g^2|M|^2$. The integrand depends on $M$ only through $v$, so the integral over the directions of $(M_1,M_2,M_3)$ gives $d^3M\to4\pi|M|^2d|M|$. With $|M|=\sqrt v/(6g)$ we have $|M|^2d|M|=\frac12|M|\,d|M|^2=\sqrt v\,dv/(432g^3)$, and with $a=\frac1{108g^2}$ the exponent is $\frac13\Tr M^2=av$. So, for any function $f(v)$,
\begin{equation}
\int d^3M\,e^{-\frac13\Tr M^2}f(v)=\frac{\pi}{108g^3}\int_0^\infty dv\,\sqrt v\,e^{-av}f(v)=(3\pi)^{3/2}\,E_a[f]\,,
\label{S-eq:dMdv}
\end{equation}
with $E_a$ of Eq.~\eqref{S-eq:Ea}; we used $\frac1{108g^3}=6\sqrt3\,a^{3/2}$. The normalisation $E_a[1]=1$ reproduces the Gaussian integral $\int d^3M\,e^{-\frac13\Tr M^2}=(3\pi)^{3/2}$. The constant depends neither on $M$ nor on $g$, because $g$ enters the fluctuations only through $k$. We fix it at $g\to0$ and $t=0$. 
There $\wtv\to1$, and $\frac12\mathcal A_{\T\T}$ is the squared overlap of $\ket\T$ with the ground state at $g=0$, which is $1$ by the choice of normalisation in Eq.~\eqref{S-eq:T}. 
Hence the contribution is
\begin{equation}
\ev{\W_\T|\Tr e^{t\phi}|\W_\T}=2E_a\Big[\wtv\cos\Big(t\sqrt{\tfrac{3av}2}\Big)\Big]\,,\qquad
E_a[f]=\frac2{\sqrt\pi}a^{3/2}\int_0^\infty dv\sqrt v\,e^{-av}f(v)\,.
\label{S-eq:Ea}
\end{equation}
By Sec.~\ref{S-sec:locus}, there is no other contribution to this entry.

\subsection{The entry $\T$--$\F$}
\label{S-sub:TF}

The goal is the off-diagonal entry, which carries the instanton effect $e^{-a}\rho(v)$. Let the initial state be $\ket{\F_-}$ and the final state $\ket{\T_+}$. The state $\ket\F$ reaches the first family~\eqref{S-eq:fam1} only at the apex $\rr=0$ of the cone, where the cone meets the trivial vacuum. We cannot simply set $\rr=0$, because the fermion state is singular there: $\mathcal P$ of Eq.~\eqref{S-eq:P} contains $1/\rr$, and the modes $d$ of Eq.~\eqref{S-eq:d} depend on the direction $S$, which has no limit at the apex. Instead we integrate over the region $\rr\sim\zeta^{-1/2}$. There the exponents of Eq.~\eqref{S-eq:FL} that depend on $\rr$ can be set to their values at $\rr=0$, and the Gaussian in $X_{\rm t}$ is of order $\zeta^0$ and is dropped, as for $\ket\T$. So the bosonic part of $\ket{\F_-}$ differs from that of $\ket{\T_-}$ in one respect: $X_{\rm n}=0$ is replaced by $X_{\rm n}=\rr S$, and this is integrated over the cone.

The one-loop factor is the same as for the entry $\T$--$\T$. For the bosons, the fluctuations $X$ around the family now have a nonzero end value, $X_{\rm n}=\rr S$ at $-\theta_L$. This end value does not lie on the locus, but $\rr\sim\zeta^{-1/2}$ is of the size of the fluctuations, so it belongs to them. A Gaussian integral with a nonzero end value needs one more split: write $X=X_{\rm cl}+\delta X$, where $X_{\rm cl}$ solves the equations of motion with $X_{\rm n}=\rr S$ and $u_{\rm t}=0$ at $-\theta_L$, and with the conditions of $\ket{\T_+}$ at $\theta_L$. The fluctuation $\delta X$ then obeys the conditions of the entry $\T$--$\T$ at both ends. The cross term between $X_{\rm cl}$ and $\delta X$ in $S^{(2)}$ is a boundary term, and it vanishes because $\delta X_{\rm n}=0$ and $u_{\rm t}=0$ at both ends. So
\begin{equation}
\int\mathcal DX\,e^{-S^{(2)}[X]}=e^{-S^{(2)}[X_{\rm cl}]}\int\mathcal D\delta X\,e^{-S^{(2)}[\delta X]}\propto\frac{e^{-S^{(2)}[X_{\rm cl}]}}{D_{\rm b}}\,,
\label{S-eq:split}
\end{equation}
with the same constant as in Eq.~\eqref{S-eq:Db}: the integral over $\delta X$ gives again $1/D_{\rm b}$, and the shift enters only through the action of $X_{\rm cl}$. In the entry $\T$--$\T$, and in standard localisation, where the fields decay to a classical vacuum, the end values vanish, $X_{\rm cl}=0$, and this split is not needed. For the fermions, each component of the fermion state of $\ket\F$ is a product of creation operators acting on $\ket{0_-}$. By Wick's theorem~\cite{Wick:1950ee}, in its extension to matrix elements between two different Fock vacua~\cite{Balian:1969}, its amplitude is the fermion amplitude of the entry $\T$--$\T$, which gives $D_{\rm f}$, times a Pfaffian of contractions with the final state. The extension applies because the fermionic part of $H_\zeta$ is quadratic, so that $\bra{\T_+}U_\zeta$ is again annihilated by linear combinations of the fermions. Its only condition is a nonzero overlap~\cite[Sec.~5]{Balian:1969}, which holds because $D_{\rm f}\neq0$ by Eq.~\eqref{S-eq:ratio}. Hence the computation needs four new pieces: the action of $X_{\rm cl}$; the contractions; a count of the powers of $\zeta$, which selects the one term that survives; and the integral over the cone, in which all dependence on $L$ cancels.

\subsubsection{Bosons} 

We solve the bosonic equations with the conditions of $\ket{\T_+}$ at $\theta_L$, and with given $X_{\rm n}$ and $u_{\rm t}=0$ at $-\theta_L$. Then $u_{\rm n}$ at $-\theta_L$ is determined. By the symmetries of Eq.~\eqref{S-eq:S2}, for a charged colour,
\begin{equation}
u_1=-h_1X_1\,,\qquad u_2=-h_1X_2\,,\qquad u_{3'}=-h_3X'_3\,,
\label{S-eq:h}
\end{equation}
where $u_{3'}$ is the normal component of $(u_3,u_8)$. The coefficients $h_1$ and $h_3$ depend on $k$ and $L$. For the neutral colour, $h_1$ is replaced by $h_0=h_1|_{k=0}$, and $h_3$ by $h_3|_{k=0}=0$. The last equality holds because for $k=0$ the equations $u_3=u_8=0$ have a solution with $X'_3\neq0$ at $-\theta_L$ and $X'_3=0$ at $\theta_L$. On the solution, $S^{(2)}$ is a boundary term, and the bosons give the factor
\begin{equation}
e^{-\frac\zeta3\eta\,\rr^2}\,,\qquad
\eta=h_1(1+x^2)+(h_0+h_3)(1-x^2)\,,\qquad x\equiv S^{33}\,,
\label{S-eq:alpha}
\end{equation}
relative to the state $\ket{\T_-}$. Here we used $X_{i\ca}=\rr S^{i\ca}$ and the orthogonality of $S$.

\subsubsection{Fermions} 

The goal here is the contraction of two creation operators in the presence of the final state $\bra{\T_+}$. By Wick's theorem, this is all that the fermion state of $\ket\F$ needs besides $D_{\rm f}$. We follow the four steps of the model of Sec.~\ref{S-sub:toy}: we define the modes and the contraction, find a mixture of creation and annihilation operators that annihilates the final state, and solve it for the contraction.

\emph{The modes.} On the state $\ket{0_-}$, the annihilation operators are $\xi^\top\Theta_\ca$ with $\xi\in\mathcal V_-$, Eq.~\eqref{S-eq:Vminus}. The creation operators are their adjoints. Nine of them belong to the normal directions,
\begin{equation}
\beta_{i\ca}^\dagger=(\gamma_{{\rm n}_i}\hvep^*)^\top\Theta_\ca\,,\qquad\gamma_{{\rm n}_i}=(\gamma^1,\gamma^2,\gamma_{3'})\,.
\label{S-eq:beta}
\end{equation}
Their adjoints are $\beta_{i\ca}=(\gamma_{{\rm n}_i}\hvep)^\top\Theta_\ca$. They play the role of the $\bar\psi_j$ and $\psi_j$ of the model, and $\ket{0_-}$ plays the role of $\ket0$.

\emph{The contraction.} We define
\begin{equation}
\ev{\beta^\dagger\beta^\dagger}\equiv\frac{\bra{\T_+}U_\zeta(L,-L)\,\beta^\dagger\beta^\dagger\ket{0_-}}{\bra{\T_+}U_\zeta(L,-L)\ket{0_-}}\,.
\label{S-eq:contrdef}
\end{equation}
As in the model, $U_\zeta$ may be replaced by its fermionic part, because the bosonic part gives the same factor in the numerator and the denominator. The denominator is the fermion amplitude of the entry $\T$--$\T$, which gives $D_{\rm f}\neq0$. The contraction is not a vacuum expectation value, which would vanish. The final state $\bra{\T_+}$ is the Fock vacuum of other modes, those of $\mathcal V_+$ at $\tau=L$, and $H_\zeta$ is quadratic but not diagonal in the modes of $\ket{0_-}$: it mixes the creation operator of a mode of charge $+k$ with the annihilation operator of a mode of charge $-k$, as the term with $\varsigma$ in Eq.~\eqref{S-eq:toyH} mixes $\bar\psi_1$ with $\psi_2$. So the operators that annihilate $\bra{\T_+}$, transported back to $\tau=-L$, are mixtures of the annihilation and creation operators of $\ket{0_-}$. The charge under $T_3$ is conserved, so each contraction pairs a charge $+k$ with a charge $-k$.

\emph{A mixture that annihilates the final state.} In the model we found it by solving the Heisenberg equations of the fermions, Eq.~\eqref{S-eq:toyrel}. Here Eq.~\eqref{S-eq:Ftransport} gives it from one bosonic solution. We take the bosonic solution of Eq.~\eqref{S-eq:h}: it satisfies the conditions of $\ket{\T_+}$ at $\theta_L$, and at $-\theta_L$ it has given $X_{\rm n}$, $u_{\rm t}=0$, and $u_{\rm n}$ from Eq.~\eqref{S-eq:h}. At $\tau=L$ its spinor $\Psi(L)$ is orthogonal to $\mathcal V_+$, so that $\bra{\T_+}\Psi(L)^\top\Theta=0$. By Eq.~\eqref{S-eq:Ftransport}, $\Psi(L)^\top\Theta\,U_\zeta(L,-L)=U_\zeta(L,-L)\,\Psi(-L)^\top\Theta$, hence $\bra{\T_+}U_\zeta(L,-L)\,\Psi(-L)^\top\Theta=0$. We evaluate $\Psi(-L)$ with Eq.~\eqref{S-eq:Fspinor}. For a charged colour the solution has a colour vector $e_\ca$ of charge $+k$, which multiplies every term. So $\Psi^\top\Theta$ contains $e_\ca\beta^\dagger_{i\ca}$, which creates the charge $+k$, and $e_\ca\beta_{i\ca}$, which is the adjoint of $e^*_\ca\beta^\dagger_{i\ca}$ and removes the charge $-k$. Below we write $\beta^\dagger_i$ for $e_\ca\beta^\dagger_{i\ca}$ and $\beta_i$ for $e_\ca\beta_{i\ca}$. For the neutral colour, $e_\ca=\delta_{\ca3}$. For the normal directions, its components along $\gamma_{{\rm n}_i}\hvep^*$ give the creation operators $\beta^\dagger_i$ with the coefficients $-y_i$, and its components along $\gamma_{{\rm n}_i}\hvep$ give the annihilation operators $\beta_i$ with the coefficients $Au_i=-Ah_iX_i$, by Eq.~\eqref{S-eq:h}. For the tangential directions, the components along $\gamma_{\rm t}\hvep$ vanish because $u_{\rm t}=0$, and those along $\gamma_{\rm t}\hvep^*$ give annihilation operators. After multiplication by $-1$,
\begin{equation}
\bra{\T_+}U_\zeta\Big(y_i\,\beta_i^\dagger+A\,h_i\,X_i\,\beta_i+\ldots\Big)=0\,,\qquad h_i=(h_1,h_1,h_3)\,,
\label{S-eq:Frel}
\end{equation}
where the dots contain the annihilation operators of the tangential directions. This is the counterpart of Eq.~\eqref{S-eq:toyrel}, with $y_i$ in the role of $\mathsf E_{11}$ and $Ah_iX_i$ in the role of $\mathsf E_{12}$.

\emph{Solving for the contraction.} As in the model, where Eq.~\eqref{S-eq:toyrel} acts on $\bar\psi_2\ket0$, we act with Eq.~\eqref{S-eq:Frel} on $\beta^\dagger_j\ket{0_-}$, where now $\beta^\dagger_j=e^*_\cb\beta^\dagger_{j\cb}$ has the charge $-k$. The tangential annihilation operators anticommute with $\beta^\dagger_j$ and annihilate $\ket{0_-}$, and $\beta_i\beta^\dagger_j\ket{0_-}=\delta_{ij}\ket{0_-}$. After division by the denominator of Eq.~\eqref{S-eq:contrdef},
\begin{equation}
\sum_iy_i\ev{\beta^\dagger_i\beta^\dagger_j}=-A\,h_j\,X_j\,.
\label{S-eq:contrsolve}
\end{equation}
Eq.~\eqref{S-eq:contrsolve} holds for every $X_{\rm n}$, and by Eq.~\eqref{S-eq:y} the $y_i$ are linear in $X_{\rm n}$, $y_i=Y_{im}X_m$. So the matrix of the contractions $\ev{\beta^\dagger_i\beta^\dagger_j}$, with $i$ of charge $+k$ and $j$ of charge $-k$, is $-A\,(Y^\top)^{-1}{\rm diag}(h_j)$, where $Y$ is taken at the charge $+k$. For $i=1,2$ the matrix $Y$ has the determinant $k^2+4$, and for the direction $3'$ it is the factor $k$. For the neutral colour, $k=0$ in Eq.~\eqref{S-eq:y} gives $y_1=2X_2$ and $y_2=-2X_1$, and $h_1$ is replaced by $h_0$. In the direction $3'$ of the neutral colour, $y_{3'}=kX'_3$ and $h_3$ both vanish at $k=0$, and Eq.~\eqref{S-eq:contrsolve} gives no condition. These contractions vanish for another reason. By Eq.~\eqref{S-eq:epsprop}, $(\gamma^{12}+\gamma^{56})\vep=0$, so a rotation by the same angle in the planes $(1,2)$ and $(5,6)$ leaves $\vep(\tau)$, the family, $H_\zeta$ and both boundary states invariant. Under it $\beta^\dagger_{13}\pm i\beta^\dagger_{23}$ have the charges $\pm1$ and $\beta^\dagger_{33}$ has the charge $0$, so $\beta^\dagger_{33}$ has no contraction with $\beta^\dagger_{13}$ or $\beta^\dagger_{23}$. Returning to the real colours $1,2,3$, we obtain the contractions
\begin{align}
\ev{\beta^\dagger_{i\ca}\beta^\dagger_{j\cb}}&=-\frac{A\,h_1}{k^2+4}\,\big(2\,\epsilon_{ij}\delta_{\ca\cb}+ik\,\delta_{ij}\epsilon_{\ca\cb}\big)&&i,j,\ca,\cb\in\{1,2\}\,,\nonumber\\
\ev{\beta^\dagger_{i3}\beta^\dagger_{j3}}&=-\tfrac12A\,h_0\,\epsilon_{ij}\,,\quad i,j\in\{1,2\}\,,&
\ev{\beta^\dagger_{3\ca}\beta^\dagger_{3\cb}}&=-\frac{iA\,h_3}k\,\epsilon_{\ca\cb}\,,\quad\ca,\cb\in\{1,2\}\,,
\label{S-eq:contr}
\end{align}
with $\epsilon_{12}=1$, and all others vanish. Here $A=A(-L)\simeq4\zeta\cosh\frac L6$. The sign of $k$ does not matter for what follows. In the same way, the contraction of a normal and a tangential creation operator is of order $A^0$, and that of two tangential ones is of order $A^{-1}$.

\subsubsection{Which component survives} 

The component of $e^{\mathcal P}\ket8$ with $\ell$ factors of $\mathcal P$ contains $8-2\ell$ creation operators. The projection of the eight operators $d^\dagger$ on the nine $\beta^\dagger_{i\ca}$ has rank four. So at most four of the $8-2\ell$ fermions are normal. With $\ell$ factors $1/\rr$ from $\mathcal P$, and with $\rr\sim\zeta^{-1/2}$, the power of $\zeta$ is at most
\begin{equation}
-\tfrac12(6-\ell)+\delta_\ell\,,\qquad\delta_\ell=0,1,2,1,0\ \text{ for }\ \ell=0,1,2,3,4\,.
\end{equation}
It is $-3,-\frac32,0,-\frac12,-1$. So only $\ell=2$ survives as $\zeta\to\infty$, with all four fermions normal. Its contribution is finite.

\subsubsection{The four-fermion operator} 

From Eqs.~\eqref{S-eq:d} and \eqref{S-eq:P} at $X_p=0$ for $p\neq9$, the component of $\frac12\mathcal P^2\ket8$ with four normal fermions is, up to a phase,
\begin{equation}
\frac{\Tr X_9^2}{324\,\rr^2}\;B_{ii}\prod_{l=1}^3\big(\epsilon_{ljk}B_{jk}\big)\ket{0_-}\,,\qquad B_{ij}=S^{i\ca}\beta^\dagger_{j\ca}\,.
\label{S-eq:four}
\end{equation}
Here $\frac1{36}$ comes from $\frac12\mathcal P^2$ and $\frac19$ from the four factors $\frac1{\sqrt3}$ in $d^\dagger$. The four operators are the trace and the antisymmetric part of $B$. By Wick's theorem~\cite{Wick:1950ee,Balian:1969}, the expectation value~\eqref{S-eq:contrdef} of their product is the Pfaffian of the antisymmetric $4\times4$ matrix of their pairwise contractions. With the contractions~\eqref{S-eq:contr}, this Pfaffian is
\begin{equation}
\frac{A^2h_1}{k^2+4}\Big[h_1(1-x^2)+(h_0+h_3)(1+x^2)\mp ix\Big(kh_0-\frac{4h_3}k\Big)\Big]\,.
\label{S-eq:Pf}
\end{equation} 

\subsubsection{The integral over the cone} 

We collect the factors: the volume element~\eqref{S-eq:vol}, the factor $\rr^2$ of $\ket\F$, Eqs.~\eqref{S-eq:alpha}, \eqref{S-eq:four} and \eqref{S-eq:Pf}. We use $\Tr X_9^2=v/(36g^2\cosh^2\frac L6)$ and $A^2=16\zeta^2\cosh^2\frac L6$, so that the dependence on $\cosh\frac L6$ cancels. With $\int_0^\infty d\rr\,\rr^3e^{-\frac\zeta3\eta\,\rr^2}=9/(2\zeta^2\eta^2)$, the powers of $\zeta$ cancel too. Relative to the entry $\T$--$\T$, the integrand is multiplied by a phase and by
\begin{equation}
16\sqrt6\,\pi^2\,\frac{16}{324\cdot36}\,\frac92\,\frac v{g^2}\int dS\,\frac{h_1}{k^2+4}\,\frac{h_1(1-x^2)+(h_0+h_3)(1+x^2)\mp ix\big(kh_0-\frac{4h_3}k\big)}{\big[h_1(1+x^2)+(h_0+h_3)(1-x^2)\big]^2}\,.
\end{equation}
Here $dS$ is the Haar measure of Eq.~\eqref{S-eq:vol}, normalised to $\int dS=1$; the volume $16\sqrt2\,\pi^2\rr^3$ of the orbit is already in $d\mathrm{vol}$. In Euler angles, $S=R_z(\alpha)R_y(\beta)R_z(\gamma)$ with $\alpha,\gamma\in[0,2\pi)$ and $\beta\in[0,\pi]$,
\begin{equation}
dS=\frac1{8\pi^2}\,\sin\beta\,d\alpha\,d\beta\,d\gamma\,,\qquad x=S^{33}=\cos\beta\,.
\end{equation}
The integrand depends on $S$ only through $x$, so the integrals over $\alpha$ and $\gamma$ give $4\pi^2$, and
\begin{equation}
\int dS\,f(x)=\frac12\int_0^\pi d\beta\,\sin\beta\,f(\cos\beta)=\frac12\int_{-1}^1dx\,f(x)\,:
\end{equation}
$x$ is uniformly distributed in $[-1,1]$. The term odd in $x$ integrates to zero. The rest is a total derivative. With $\kappa_\pm=h_1\pm(h_0+h_3)$,
\begin{equation}
\int_0^1dx\,\frac{\kappa_+-\kappa_-x^2}{(\kappa_++\kappa_-x^2)^2}=\bigg[\frac x{\kappa_++\kappa_-x^2}\bigg]_0^1=\frac1{\kappa_++\kappa_-}=\frac1{2h_1}\,.
\end{equation}
All the functions $h_1$, $h_3$ and $h_0$ have cancelled, and with them the dependence on $L$. The factor is $\frac{8\sqrt6\,\pi^2}{81\,g^2}\,\frac v{2(k^2+4)}=\frac{2\sqrt6\,\pi^2}{81\,g^2}\,\frac v{v+2}$. The normalisation~\eqref{S-eq:NF} of $\ket\F$ removes the constant and contributes the factor $e^{-a}$. With the phase of $\ket\F$ chosen accordingly, the integrand of the entry $\T$--$\T$ is multiplied by
\begin{equation} 
-e^{-a}\rho(v)\,,\qquad\rho(v)=\frac v{v+2}\,,
\label{S-eq:rho}
\end{equation}
as in Eq.~\lettereqref{L-eq:Wt} of the Letter. The function $\rho$ vanishes at $v=0$, because there $\mathcal P$ vanishes and all eight modes $d$ are filled. It tends to one at large $v$.

\subsection{The entry $\F$--$\F$}
\label{S-sub:FF}

With two states $\ket\F$, the normal components are $X_{\rm n}=\rr_-S_-$ at $\tau=-L$ and $X_{\rm n}=\rr_+S_+$ at $\tau=L$, where $(\rr_\mp,S_\mp)$ are the cone coordinates~\eqref{S-eq:cone} of $\ket{\F_\mp}$. Each end brings the same factors as the end with $\ket\F$ in the entry $\T$--$\F$: the measure~\eqref{S-eq:vol}, the factor $\rr_\mp^2$ of $\ket\F$, and the four-fermion operator~\eqref{S-eq:four}, whose factor $1/\rr_\mp^2$ cancels it. Two things are new: a bosonic cross term, and contractions between the two ends.

\subsubsection{Bosons} 
We solve the bosonic equations with given $X_{\rm n}$ and $u_{\rm t}=0$ at both ends. On the solution, $S^{(2)}$ is again a boundary term, now a quadratic form in the values of $X_{\rm n}$ at the two ends. Its part at one end is the one of Eq.~\eqref{S-eq:alpha}; the final end gives the same function, by the reflection $\tau\to-\tau$, $X_8\to-X_8$. Its part that couples the two ends defines the cross term, denoted with subscript ``$\times$''. The bosons give the factor
\begin{equation}
e^{-\frac\zeta3\left(\eta_-\rr_-^2+2\eta_\times\rr_-\rr_++\eta_+\rr_+^2\right)}\,,\qquad\eta_\mp=\eta(S_\mp)\,,
\label{S-eq:FFbos}
\end{equation}
relative to the entry $\T$--$\T$, with $\eta$ of Eq.~\eqref{S-eq:alpha}. The real colours do not mix, because $S^{(2)}$ depends on the charge only through $k^2$. So
\begin{equation}
\eta_\times=\sum_{\ca=1,2}\Big[h_{1\times}\sum_{i=1,2}S_-^{i\ca}S_+^{i\ca}+h_{3\times}\,S_-^{3\ca}S_+^{3\ca}\Big]+h_{0\times}\sum_{i=1,2}S_-^{i3}S_+^{i3}\,,
\label{S-eq:etax}
\end{equation}
where $h_{1\times}$ and $h_{3\times}$ depend on $k$ and $L$, and $h_{0\times}=h_{1\times}|_{k=0}$. The neutral $X'_3$ gives no cross term: the solution below Eq.~\eqref{S-eq:h} and its mirror image under $\tau\to-\tau$, $X_8\to-X_8$ have $u_3=u_8=0$, so their combinations reach any pair of end values of $X'_3$ with zero action. The sign of $\eta_\times$ depends on $S_\mp$. The quadratic form in Eq.~\eqref{S-eq:FFbos} is positive definite for all $L$, $v$ and $S_\mp$, because it is the minimum of a sum of squares that contains $(k^2+4)(X_1^2+X_2^2)$.

\subsubsection{Fermions} 

The initial state contributes the operator~\eqref{S-eq:four} acting on $\ket{0_-}$. The final state contributes the adjoint of the same operator at $\tau=L$, with $\rr_+$ and $S_+$. It contains four combinations of the nine annihilation operators of $\ket{0_+}$ along the normal directions,
\begin{equation}
\beta_{+,i\ca}=(\gamma_{{\rm n}_i}\hvep^*)^\top\Theta_\ca\quad\text{at }\tau=L\,,
\end{equation}
which stand to the left of $U_\zeta$. They have the form of the $\beta^\dagger_{i\ca}$ of the initial end, but with $\hvep$ and $\gamma_{3'}$ taken at $\tau=L$, where $\mathcal V_+$, defined below Eq.~\eqref{S-eq:Vminus}, contains $\gamma_{\rm n}\hvep^*$. By Wick's theorem~\cite{Wick:1950ee,Balian:1969}, the amplitude relative to the entry $\T$--$\T$ is the Pfaffian of the antisymmetric $8\times8$ matrix $\mathbb M$ of the pairwise contractions of these eight operators, taken in the order in which they stand in the amplitude, the four final ones first. Three kinds of contraction enter: those at $\tau=-L$, Eq.~\eqref{S-eq:contr}; those at $\tau=L$, which are their mirror image; and contractions between the two ends,
\begin{equation}
\ev{\beta_{+,i\ca}\,\beta^\dagger_{j\cb}}\equiv\frac{\bra{\T_+}\beta_{+,i\ca}\,U_\zeta(L,-L)\,\beta^\dagger_{j\cb}\ket{0_-}}{\bra{\T_+}U_\zeta(L,-L)\ket{0_-}}\,.
\label{S-eq:crosscontr}
\end{equation}
The Pfaffian has $7!!=105$ terms. The nine terms without a contraction between the ends are the products of the two one-end Pfaffians, each of the form~\eqref{S-eq:Pf}. Of the others, 72 terms contain two contractions between the ends and 24 contain four. Every contraction in $\mathbb M$, also between the ends, is of order $A$. So each term carries $A^4=256\,\zeta^4\cosh^4\frac L6$.

\subsubsection{The radial integrals}

After the factors $1/\rr_\mp^2$ cancel, the integrand contains $\rr_-^3\rr_+^3$ and the Gaussian~\eqref{S-eq:FFbos}. The two radial integrals are elementary,
\begin{equation}
\int_0^\infty\!\!\int_0^\infty d\rr_-\,d\rr_+\,\rr_-^3\rr_+^3\,e^{-\frac\zeta3(\eta_-\rr_-^2+2\eta_\times\rr_-\rr_++\eta_+\rr_+^2)}=\frac{81}{\zeta^4}\bigg[\frac{4\eta_-\eta_++11\eta_\times^2}{16\Delta^3}-\frac{3\eta_\times(3\eta_-\eta_++2\eta_\times^2)\,\omega}{16\Delta^{7/2}}\bigg]\,,
\label{S-eq:Iabc}
\end{equation}
with $\Delta=\eta_-\eta_+-\eta_\times^2>0$ and $\omega=\arccos\big(\eta_\times/\sqrt{\eta_-\eta_+}\big)$. At $\eta_\times=0$ it equals $\frac9{2\zeta^2\eta_-^2}\cdot\frac9{2\zeta^2\eta_+^2}$, the product of the integrals over $\rr$ of the entry $\T$--$\F$. The factor $\zeta^{-4}$ cancels against $A^4$, and $\cosh^4\frac L6$ cancels against $\Tr X_9^2$ at the two ends, as in the entry $\T$--$\F$.

\subsubsection{The limit $L\to\infty$} 
As $L\to\infty$, the integrand of the entry $\F$--$\F$ becomes the integrand of the entry $\T$--$\T$ times the square of the factor~\eqref{S-eq:rho} of the entry $\T$--$\F$. The argument has three steps: we state what factorises when the two ends decouple, we identify each factor, and we explain why the ends decouple.

\emph{(i) What factorises.} Suppose that $\eta_\times=0$ and that all contractions~\eqref{S-eq:crosscontr} between the ends vanish. Then every factor of the integrand depends on one end only. For the bosons, the Gaussian~\eqref{S-eq:FFbos} becomes $e^{-\frac\zeta3\eta_-\rr_-^2}\,e^{-\frac\zeta3\eta_+\rr_+^2}$, and the radial integral~\eqref{S-eq:Iabc} becomes the product of two radial integrals of the entry $\T$--$\F$, as stated below Eq.~\eqref{S-eq:Iabc}. For the fermions, the matrix $\mathbb M$ is block diagonal, with one $4\times4$ block for each end, and its Pfaffian is the product of the two one-end Pfaffians, each of the form~\eqref{S-eq:Pf}. These are the nine terms of the Pfaffian without a contraction between the ends. The measure~\eqref{S-eq:vol}, the factors $\rr_\mp^2$ of the states and the four-fermion operators~\eqref{S-eq:four} each belong to one end already. So the integral over $(\rr_-,S_-)$ and $(\rr_+,S_+)$ is a product of two integrals.

\emph{(ii) The two factors.} The integral over $(\rr_-,S_-)$ is the one of the entry $\T$--$\F$ in Sec.~\ref{S-sub:TF}, with the initial state $\ket{\F_-}$. It multiplies the integrand of the entry $\T$--$\T$ by $-e^{-a}\rho$, Eq.~\eqref{S-eq:rho}. The integral over $(\rr_+,S_+)$ is the one of the entry $\F$--$\T$. The reflection $\tau\to-\tau$, $X_8\to-X_8$ exchanges the two ends, and it maps the bosonic factor of this integral onto that of the entry $\T$--$\F$, with the same function $\eta$. We have not written out the reflection for the fermions. The numerical computation of the entry $\F$--$\T$ in Sec.~\ref{S-sec:premises} gives the same factor $-e^{-a}\rho$, with the same sign. Neither factor depends on $L$, because the functions $h_1$, $h_3$ and $h_0$ cancel in each, as shown above Eq.~\eqref{S-eq:rho}. So, when the ends decouple, the integrand of the entry $\T$--$\T$ is multiplied by
\begin{equation}
(-e^{-a}\rho)^2=e^{-2a}\rho^2\,.
\label{S-eq:rho2}
\end{equation}

\emph{(iii) Why the ends decouple.} The cross term and the contractions between the ends have a common origin. Consider the solution of the bosonic equations that has given $X_{\rm n}$ and $u_{\rm t}=0$ at $-\theta_L$ and the conditions of $\ket{\T_+}$ at $\theta_L$. On a solution, $S^{(2)}=\frac\zeta3\big[X^\top u\big]_{-\theta_L}^{\theta_L}$. So the components $u_{\rm n}$ of this solution at $-\theta_L$ give the diagonal coefficients $h_1$, $h_3$ and $h_0$, Eq.~\eqref{S-eq:h}, and its components $u_{\rm n}$ at $\theta_L$ give the cross coefficients $h_{1\times}$, $h_{3\times}$ and $h_{0\times}$ of Eq.~\eqref{S-eq:etax}. The contractions~\eqref{S-eq:crosscontr} come from the same kind of solution: Eq.~\eqref{S-eq:Ftransport} turns it into a relation between the fermion modes at $\tau=-L$ and those at $\tau=L$, as it gives Eq.~\eqref{S-eq:Frel} for the contractions at one end. So the ends decouple if such a solution is small at the end where it is not fixed. As $L\to\infty$, $\theta_L\to\frac\pi2$, and the terms with $\tan\theta$ in Eq.~\eqref{S-eq:u} grow without bound near both ends. Together with the mass terms of Eq.~\eqref{S-eq:S2}, they keep the solution near the end where it is fixed, and its $u_{\rm n}$ at the other end vanishes relative to its $u_{\rm n}$ at that end. The mass terms are necessary: without them, a solution with $u=0$ has the same value at both ends. In the model of Sec.~\ref{S-sub:toy}, the cross term $-2q_{\rm in}q_{\rm out}$ of Eq.~\eqref{S-eq:toycl} plays the same role: it falls like $e^{-2\varpi_{\rm b}L}$ relative to the diagonal terms.

\emph{What is proved and what is numerical.} Step (iii) is an argument at fixed $v$. We have not proved that the ends decouple uniformly in $v$, which is needed to take the limit inside the integral over $v$; this is a premise, Sec.~\ref{S-sec:premises}. The numerical computations of Sec.~\ref{S-sec:premises} test Eq.~\eqref{S-eq:rho2} at finite $L$, which step (iii) does not need. They include the cross term and all $105$ terms of the Pfaffian. At three values of $(L,v)$ they agree with $e^{-2a}\rho^2$ to $10^{-8}$. An independent computation at $21$ points with $1.8\leq L\leq48$ and $10^{-8}\leq v\leq2.25$ finds that the entry $\F$--$\F$ equals the product of the entries $\T$--$\F$ and $\F$--$\T$ to $2\times10^{-10}$. So, at every point computed, Eq.~\eqref{S-eq:rho2} holds also at finite $L$. All these points have $v\leq2.25$, so they do not test the uniformity in $v$. There the cross term and the contractions between the ends each change the result, but the two changes cancel. At $v=\frac14$ and $12\le L\le24$, each change falls about as $e^{-L}$. We have no analytic proof of this cancellation at finite $L$.

\section{The contribution of the second family}
\label{S-sec:second}

The second family~\eqref{S-eq:fam2} contributes only to the entry $\F$--$\F$. At $\tau=0$ we have $\phi=J_3/(3g)$ for every $L$, with the eigenvalues $\pm\frac1{6g}=\pm\sqrt{3a}$. So its contribution to $\ev{\W_\F|\Tr e^{t\phi}|\W_\F}$ has the form
\begin{equation}
2\,\wfz(a)\cosh\big(t\sqrt{3a}\big)\,.
\label{S-eq:wfzform}
\end{equation}
The goal of this section is to find the function $\wfz(a)$. Unlike in Sec.~\ref{S-sec:first}, we do not evaluate the Gaussian integral around the family, and we do not compute its one-loop determinants. There they were needed because they depend on the variable $v$ of the family, which is integrated. The second family is one solution for each $L$, up to constant gauge transformations, so its one-loop factor is one function of $L$ and $g$. Only its dependence on $g$ matters, and this follows without the determinants. We determine it in two ways: by counting the powers of $g$, since on the family the combinations $gX^I$ do not depend on $g$ (Sec.~\ref{S-sub:wfzGauss}), and from the dependence of the states on the mass (Sec.~\ref{S-sub:wfzmass}). Both ways use the dependence of $\ket\F$ on $g$; only the first uses the fluctuations. The remaining constant does not depend on $g$. We fix it at weak coupling, where the ground state near the fuzzy sphere is Gaussian and its overlap with $\ket\F$ is an elementary integral (Sec.~\ref{S-sub:wfzconst}).

\subsection{Dependence on $a$ from the Gaussian integral}
\label{S-sub:wfzGauss}

\emph{Classical weight.} On the family, the Lagrangian $\mathcal L^{\rm (bos)}$ is a total derivative,
\begin{equation}
\mathcal L^{\rm (bos)}=\frac d{d\tau}\,a\Big[2\cosh^2\tfrac\tau6\,\nu\,(1-f^2)+\sinh\tfrac\tau6\cosh^3\tfrac\tau6\,\nu^2\Big]\,.
\end{equation}
The last square in Eq.~\eqref{S-eq:Lzeta} vanishes. With Eq.~\eqref{S-eq:fam2eq}, the action is $a[4(f_L-\tanh\tfrac L6)(1-f_L^2)+2\tanh\tfrac L6\,(f_L-\tanh\tfrac L6)^2]$, where $f_L=f(\pm L)$. At the ends, $\rr=f_L\rr_*$ with $\rr_*=1/(3\sqrt2g)$, and $X'_8=\sech\frac L6\,J_3/(3g)$ up to a sign. So each boundary state gives the exponent $a[3\tanh\tfrac L6\,f_L^2-2f_L^3+(2f_L-\frac12\tanh\tfrac L6)(1-\tanh^2\tfrac L6)]$. The total exponent is twice this, minus the action. In it $f_L$ cancels:
\begin{equation}
\text{exponent}=a\,(3\tanh\tfrac L6-\tanh^3\tfrac L6)\ \longrightarrow\ 2a\qquad(L\to\infty)\,.
\label{S-eq:weight2}
\end{equation}
So the classical weight tends to $e^{2a}$. It is the product of the factors $e^{\mathcal W(\rr_*)}=e^a$ of the two states $\ket\F$, and the factor $e^{-a}$ in each $\mathcal N_\F$ cancels it.

\emph{Power of $g$.} We count the powers of $g$ in the Gaussian integral at fixed $L$. The combinations $gX^I$ on the family do not depend on $g$. So neither do the second-order terms in the fluctuations of $X^I$, the fermionic terms, and the state $e^{\mathcal P}\ket8$, which depends only on ratios of matrix elements. There are two sources of powers. The factors $\rr^2$ of the two states $\ket\F$ give $g^{-4}$. And the fluctuations have three zero modes, the constant gauge transformations. The integral over them is the volume of the orbit, which is proportional to $\rr_*^3\propto g^{-3}$. With the factor $g^4$ from $|\mathcal N_\F|^2$, the total is $g^{-3}\propto a^{3/2}$. The powers of $\zeta$ cancel. The Gaussian integral over the bosonic paths with fixed ends gives $\zeta^{27/2}$. The integral over the $2\cdot22$ free coordinates at the ends, without the three zero modes, gives $\zeta^{-41/2}$. The fermions give $\zeta^3$ between two states $\ket\T$, and at most another $\zeta^2$ for each state $\ket\F$, from the component with $\ell=2$ as in Sec.~\ref{S-sub:TF}. So the leading term is of order $\zeta^0$, and corrections to it vanish as $\zeta\to\infty$. Therefore the contribution at finite $L$ is $\Lambda(L)\,a^{3/2}\,e^{a(3\tanh\tfrac L6-\tanh^3\tfrac L6)-2a}$, where $e^{-2a}$ comes from $|\mathcal N_\F|^2$ and $\Lambda(L)$ does not depend on $g$. By Eq.~\eqref{S-eq:limits} the sum of both families has a limit as $L\to\infty$, and so has the first family. So $\Lambda(L)$ has a limit, and
\begin{equation}
\wfz(a)={\rm const}\cdot a^{3/2}\,.
\label{S-eq:wfza}
\end{equation}

\subsection{Dependence on $a$ from the mass dependence of the states}
\label{S-sub:wfzmass}

The second derivation does not use the fluctuations. It is based on Eq.~\eqref{S-eq:similarity}. We rescale $X=g^{-1/3}\tilde X$, so that the BFSS terms of $H/g^{2/3}$ do not depend on $g$, and write $m=g^{-2/3}$ for the mass in these units. By Eq.~\eqref{S-eq:similarity}, the charges $Q^+$ depend on $m$ only through a similarity transformation,
\begin{equation}
\tilde Q^+_m=e^{m\mathcal M}\,\tilde Q^+_0\,e^{-m\mathcal M}\,,\qquad\mathcal M=\Tr\big[\tfrac16\tilde X^i\tilde X^i-\tfrac1{12}\tilde X^p\tilde X^p\big]\,.
\label{S-eq:massflow}
\end{equation}
The states $\ket\T$ and $e^a\ket\F$, with normalisations independent of $m$ in the variables $\tilde X$, satisfy $\partial_m\ket{\mathrm B}=\mathcal M\ket{\mathrm B}$. Let $\mathbb P_m$ be the projector on the ground states. Let $\tilde Q^+_m$ now denote one of the eight charges. On $SO(3)\times SO(6)$ singlets, its anticommutator with its adjoint is proportional to $H$. So the difference $\ket{\mathrm B}-\mathbb P_m\ket{\mathrm B}$, which $\tilde Q_m^+$ annihilates and which has no ground-state component, has the form $\tilde Q^+_m\ket\psi$. By Eq.~\eqref{S-eq:massflow}, $e^{\delta m\mathcal M}$ maps it to the state $\tilde Q_{m+\delta m}^+e^{\delta m\mathcal M}\ket\psi$, which has no ground-state component either. So
\begin{equation}
\mathbb P_{m+\delta m}\ket{\mathrm B}_{m+\delta m}=\mathbb P_{m+\delta m}\,e^{\delta m\mathcal M}\,\mathbb P_m\ket{\mathrm B}_m\,.
\end{equation}
Since the first-order variation of $\mathbb P_m$ has no matrix elements between ground states, the Gram matrix $\tilde G_{\mathrm B'\mathrm B}=\bra{\mathrm B'}\mathbb P_m\ket{\mathrm B}$ obeys $\partial_m\tilde G_{\mathrm B'\mathrm B}=2\bra{\mathrm B'}\mathbb P_m\mathcal M\mathbb P_m\ket{\mathrm B}$. The ground states are $SO(3)\times SO(6)$ invariant. Between them, $m\mathcal M=\frac12\Tr(X_3X_3-X_9X_9)=\frac12\Tr\phi^2$. Finally, $m\partial_m=3a\partial_a$. For the states $\ket\T$ and $e^a\ket\F$ of Eqs.~\eqref{S-eq:T} and \eqref{S-eq:F}, a count of the powers of $g$ in the rescaling gives $\tilde G\propto a^{-3/2}D^{-1}GD^{-1}$ for all entries, with $G=\frac12W_0$ and $D={\rm diag}(1,e^{-a})$. Since $\partial_aD^{-1}=D^{-1}E$ with $E={\rm diag}(0,1)$, we obtain
\begin{equation}
\partial_t^2W_t\big|_{t=0}=3a\,\frac{dG}{da}+3a\,(EG+GE)-\frac92\,G\,.
\label{S-eq:flow}
\end{equation}
This identity holds at every $g$. The contribution of the first family satisfies it in every entry, for any functions $\wtv$ and $\rho$. For the second family, Eqs.~\eqref{S-eq:wfzform} and \eqref{S-eq:flow} give $6a\,\wfz=3a\,\wfz'+6a\,\wfz-\frac92\wfz$. The solution is again Eq.~\eqref{S-eq:wfza}.

\subsection{The constant}
\label{S-sub:wfzconst}

The constant in Eq.~\eqref{S-eq:wfza} does not depend on $g$. So we can determine it at weak coupling, where the first family contributes only $e^{-2a}E_a[\wtv\rho^2]$ to the norm $\ev{\W_\F|\W_\F}$, so that $\wfz$ dominates it. In this limit, one ground state is concentrated near the fuzzy sphere, and it is the ground state of the quadratic fluctuations there. These are as follows. In units of $\mu$, the bosonic frequencies are $\frac13$ (once, for $\sqrt3(\rr-\rr_*)$), $\frac23$ (five times, for the traceless symmetric matrices $s_{i\ca}$ normal to the cone), $\frac12$ (eighteen times, for $X_{p\ca}$) and $0$ (three times, for the gauge orbit). The fermion energies are $-\frac5{12}$ for the eight modes $d^\dagger$ and $\frac7{12}$ for the sixteen others. So in the ground state, precisely the modes $d$ are filled. The zero-point energies cancel, $\frac12(\frac13+5\cdot\frac23+18\cdot\frac12)-\frac12(8\cdot\frac5{12}+16\cdot\frac7{12})=0$. The normalised ground state is
\begin{equation}
\ket{\W_{\rm fz}}\simeq\mathcal Z^{-1/2}\,e^{-\frac12(\rr-\rr_*)^2-\frac13s_{i\ca}s_{i\ca}-\frac14\Tr X^pX^p}\,\ket8\,,\qquad
\mathcal Z=16\sqrt2\,\pi^2\rr_*^3\,(3\pi)^{1/2}\big(\tfrac{3\pi}2\big)^{5/2}(2\pi)^9\,.
\end{equation}
Near the fuzzy sphere, the exponent of $\ket\F$ in Eq.~\eqref{S-eq:F} is $a-\frac12(\rr-\rr_*)^2-\frac14\Tr X^pX^p$. The components of $\ket\F$ with factors of $\mathcal P$ are orthogonal to $\ket8$. Hence
\begin{equation}
|\ev{\W_{\rm fz}|\F}|\simeq|\mathcal N_\F|\,\frac{16\sqrt6\,\pi^2\,\rr_*^5\,e^a}{\mathcal Z^{1/2}}\,\sqrt\pi\,(2\pi)^9=|\mathcal N_\F|\,\frac{256}3\,\pi^{9/2}\,\rr_*^{7/2}\,e^a\,.
\end{equation}
The overlap of $\ket\F$ with the other ground state remains finite, by the entry $\T$--$\F$. So the square of this expression is the leading behaviour of $\ev{\W_\F|\W_\F}$ and of $\wfz$. With Eq.~\eqref{S-eq:NF}, whose factor $e^{-a}$ cancels $e^a$, $\rr_*=1/(3\sqrt2g)$ and $g^2=1/(108a)$,
\begin{equation}
\wfz=\frac{8\sqrt{2\pi}}9\,a^{3/2}\,.
\label{S-eq:wfz}
\end{equation}

\section{Result}
\label{S-sec:assembly}

Adding the two families, we obtain Eq.~\lettereqref{L-eq:Wt} of the Letter,
\begin{equation}
W_t=2E_a\!\left[\wtv\begin{pmatrix}1&-e^{-a}\rho\\-e^{-a}\rho&e^{-2a}\rho^2\end{pmatrix}\cos\Big(t\sqrt{\tfrac{3av}2}\Big)\right]+2\begin{pmatrix}0&0\\0&\wfz\end{pmatrix}\cosh\big(t\sqrt{3a}\big)\,,
\label{S-eq:Wt}
\end{equation}
in the basis $(\ket{\W_\T},\ket{\W_\F})$. The Gram matrix $G=\frac12W_0$ can be evaluated in closed form. With ${\rm erfcx}(y)=e^{y^2}{\rm erfc}(y)$,
\begin{align}
E_a[\wtv]&=\frac a4-\frac{3a^2}8+\frac{\sqrt{2\pi}}{16}\,a^{3/2}(1+3a)\,{\rm erfcx}\sqrt{a/2}\,,\nonumber\\
E_a[\wtv\rho]&=\frac a4+\frac{a^2}8-\frac{\sqrt{2\pi}}{16}\,a^{3/2}(3+a)\,{\rm erfcx}\sqrt{a/2}\,,\label{S-eq:closed forms}\\
E_a[\wtv\rho^2]&=\frac a4-\frac{a^2}{24}+\frac{\sqrt{2\pi}}{144}\,a^{3/2}(17+3a)\,{\rm erfcx}\sqrt{a/2}-\frac{4\sqrt{2\pi}}9\,a^{3/2}\,{\rm erfcx}\sqrt{2a}\,.\nonumber
\end{align}
By the Cauchy--Schwarz inequality, $E_a[\wtv]E_a[\wtv\rho^2]>E_a[\wtv\rho]^2$, since $\wtv>0$ and $\rho$ is not constant. With $\wfz>0$ it follows that $\det G>0$ at every $g>0$. So the two states are linearly independent, and they span the ground space.

By Eq.~\eqref{S-eq:flow}, or directly, the matrix of $\Tr\phi^2$ is $\partial_t^2W_t|_{t=0}=3aG'+3a(EG+GE)-\frac92G$. Its eigenvalues $\lambda_\pm$ with respect to $G$, defined in the Letter, thus follow from Eq.~\eqref{S-eq:closed forms}. The first row of the eigenvalue equation $(\partial_t^2W_t|_0-\lambda_\pm G)(e^{-a}\rho_\pm,1)^\top=0$ is
\begin{equation}
E_a\big[\wtv(3av+\lambda_\pm)\big]\,\rho_\pm=E_a\big[\wtv\rho\,(3av+\lambda_\pm)\big]\,.
\end{equation}
In the state $e^{-a}\rho_\pm\ket{\W_\T}+\ket{\W_\F}$, Eq.~\eqref{S-eq:Wt} gives the generating function of the moments,
\begin{equation}
\ev{\Tr e^{t\phi}}_{\W_\pm}=2\,\frac{E_a\big[e^{-2a}\wtv(\rho-\rho_\pm)^2\cos(t\sqrt{3av/2})\big]+\wfz\cosh(t\sqrt{3a})}{E_a\big[e^{-2a}\wtv(\rho-\rho_\pm)^2\big]+\wfz}\,.
\end{equation}
Its derivatives with respect to $t$ at $t=0$ are Eq.~\lettereqref{L-eq:C2n} of the Letter. Table~\ref{S-tab:values} lists values.

\begin{table}[t]
\caption{Values of the moments $C_{\W_\pm}(2n)$. The third column is the normalised overlap of $\ket{\W_\T}$ and $\ket{\W_\F}$. By definition, $C_{\W_\pm}(2)=\lambda_\pm$.}
\label{S-tab:values}
\begin{ruledtabular}
\begin{tabular}{ccrrrrrrr}
$g$&$a$&$G_{12}/\sqrt{G_{11}G_{22}}$&$C_{\W_+}(2)$&$C_{\W_+}(4)$&$C_{\W_+}(6)$&$C_{\W_-}(2)$&$C_{\W_-}(4)$&$C_{\W_-}(6)$\\
\hline
$0.1$&$0.925926$&$-0.0297$&$5.55183$&$15.4315$&$42.8153$&$-2.22096$&$5.07377$&$-18.5357$\\
$0.2$&$0.231481$&$-0.1594$&$1.36165$&$0.991490$&$0.476389$&$-1.72838$&$3.74306$&$-13.6444$\\
$0.5$&$0.0370370$&$-0.4410$&$0.197478$&$0.0379375$&$-0.0635958$&$-1.52477$&$3.39850$&$-12.6829$\\
$1$&$9.25926\times10^{-3}$&$-0.6456$&$0.0458266$&$4.00997\times10^{-3}$&$-0.0109404$&$-1.50340$&$3.37772$&$-12.6573$\\
$2$&$2.31481\times10^{-3}$&$-0.7957$&$0.0109466$&$4.52469\times10^{-4}$&$-1.46746\times10^{-3}$&$-1.50044$&$3.37533$&$-12.6563$\\
$10$&$9.25926\times10^{-5}$&$-0.9534$&$4.20931\times10^{-4}$&$3.28536\times10^{-6}$&$-1.19865\times10^{-5}$&$-1.50000$&$3.37500$&$-12.6563$\\
\end{tabular}
\end{ruledtabular}
\end{table}

\section{Premises and checks}
\label{S-sec:premises}

\subsection{Premises}

The derivation uses the following statements, which we have not proved here.
\begin{enumerate}
\item \emph{The ground space.} $H$ has a discrete spectrum and, for every $g>0$, two ground states~\cite{Dasgupta:2002ru}. The Witten index of the BMN model~\cite{Chang:2024lxt,Komatsu:2026ssu} supports this: it counts one ground state for each classical vacuum. But an index counts bosonic minus fermionic ground states, so it alone gives only a lower bound on their number.
\item \emph{The formal manipulations of Sec.~\ref{S-sec:ward}.} We treat $Q(\tau)$, $H_\zeta(\tau)$ and $\Tr e^{t\phi}$ as operators that can be multiplied freely between the evolved boundary states. We assume that the evolution $U_\zeta$ exists. The same applies to the manipulations in Sec.~\ref{S-sec:second}. The operators are unbounded. In particular, the real part of $\phi$ is unbounded, and Eq.~\eqref{S-eq:Wt} is meant as an expansion in powers of $t$. All states decay fast at large $X$, so we expect no boundary terms.
\item \emph{The limit $\zeta\to\infty$.} We assume that only neighbourhoods of the configurations of Sec.~\ref{S-sec:locus} contribute, and that the fluctuations become Gaussian, apart from the integral over the cone at an end with $\ket\F$, which we do exactly. The classification in Sec.~\ref{S-sec:locus} covers regular, real configurations.
\item \emph{The limit $L\to\infty$.} We take it inside the integral over $v$. In the entries $\T$--$\T$ and $\T$--$\F$ the integrand depends on $L$ only through the classical weight, and this is justified. In the entry $\F$--$\F$ we also use the factorisation of Sec.~\ref{S-sub:FF}, uniformly in $v$.
\item \emph{The fuzzy sphere at weak coupling.} We assume that, near the fuzzy sphere and as $g\to0$, the second ground state tends to the ground state of the quadratic fluctuations. This enters only the constant in Eq.~\eqref{S-eq:wfz}.
\end{enumerate}

\subsection{Checks}

We have checked the algebraic steps numerically or by computer algebra, with explicit gamma matrices.
\begin{enumerate}
\item \emph{Algebra.} Equations~\eqref{S-eq:shift}, \eqref{S-eq:intertwine}, \eqref{S-eq:null} and \eqref{S-eq:Qsq}, and $\sum_\alpha Q_\alpha Q_\alpha=16H$, hold at $g\neq0$ as operator identities, modulo the generators of gauge transformations where stated. So does the statement that $\mathcal R$ commutes with $Y_\zeta$.
\item \emph{Boundary states.} All eight $Q^+$ annihilate $\ket\F$, and $Q(-L)$ and $Q(L)^\dagger$ annihilate the states~\eqref{S-eq:TL} and \eqref{S-eq:FL}. At randomly chosen points of the cone, the sum of all terms vanishes to $10^{-15}$ of the largest term. It does not vanish if the power $\rr^2$, the coefficient of $\mathcal P$, the width of the Gaussian, or the sign of $\Tr X'_3X'_8$ is changed.
\item \emph{The families.} Both families solve $\{Q(\tau),\Theta\}=0$ up to the seven directions $n$. Equations~\eqref{S-eq:alg} and \eqref{S-eq:diff} were derived by exact linear algebra. The exponent~\eqref{S-eq:weight2} agrees with a numerical solution of Eq.~\eqref{S-eq:fam2eq}.
\item \emph{The function $\wtv$.} The fermionic part of $H_\zeta$ on the first family, computed directly from Eq.~\eqref{S-eq:Hzeta}, satisfies Eq.~\eqref{S-eq:Ftransport} with the spinor~\eqref{S-eq:Fspinor}, up to corrections of relative order $1/\zeta$. Separately, we integrated the bosonic and the fermionic equations of motion numerically at five values of $(L,v)$, without using the relation between them. The product of the two determinants agrees with $\wtv(v)$ to better than $10^{-9}$.
\item \emph{The factors $-e^{-a}\rho$ and $e^{-2a}\rho^2$.} We computed the entries $\T$--$\F$, $\F$--$\T$ and $\F$--$\F$ numerically at finite $L$. For $\F$--$\F$ we included the cross term of the bosons and all contractions of the fermions, and integrated over both rotations $S_\mp$. At three values of $(L,v)$ the results agree with $-e^{-a}\rho$, $-e^{-a}\rho$ and $e^{-2a}\rho^2$ to $10^{-8}$. The last agreement is not trivial: without the contractions between the two ends the result would differ from $e^{-2a}\rho^2$ by $5\%$ at $L=3$ and $v=1$. An independent computation at $21$ points with $1.8\leq L\leq48$ and $10^{-8}\leq v\leq2.25$ finds that the entry $\F$--$\F$ equals the product of the entries $\T$--$\F$ and $\F$--$\T$ to $2\times10^{-10}$. There the two separate changes fall about as $e^{-L}$, measured at $v=\frac14$ and $12\leq L\leq24$.
\item \emph{Consistency of the result.} Equation~\eqref{S-eq:flow} holds for the final result in every entry. The first family satisfies it for any $\wtv$ and $\rho$, so this tests the weight $e^{-av}$ and the insertion, but not $\wtv$ or $\rho$. For the second family, together with Eq.~\eqref{S-eq:wfzform}, it determines $\wfz$ up to a constant without the Gaussian integral. Both derivations of Eq.~\eqref{S-eq:wfza} use the dependence of $\ket\F$ on $g$. At weak coupling, $\lambda_+\to6a=1/(18g^2)$ and $\lambda_-\to-\frac92$. These are the value of $\Tr\phi^2$ at the fuzzy sphere, and its expectation value in the oscillator ground state at the trivial vacuum. At strong coupling, the moments of $\ket{\W_-}$ tend to those of two D0-branes in a supersymmetric harmonic oscillator, Eq.~\lettereqref{L-eq:twoD0} of the Letter. This tests the fall-off of $\wtv$ at large $v$, and that $\rho$ tends to a constant there.
\item \emph{An independent comparison.} None of the checks above tests $\rho$ at finite $v$, or the constant in Eq.~\eqref{S-eq:wfz}, from outside this formalism. A test comes from the correspondence between the BMN model and a three-dimensional ADHM theory in a triple-scaling limit~\cite{Komatsu:2026tpi}. At leading order in that limit, we computed in the ADHM theory a ratio that corresponds to $e^{2a}\wfz/(E_a[\wtv\rho^2]-E_a[\wtv\rho]^2/E_a[\wtv])$. It agrees with our result for every $a$. This test relies on the assumptions of the correspondence. Section~\ref{S-sec:adhm} gives the details.
\end{enumerate}

\section{Comparison with a three-dimensional ADHM theory at $N=2$}
\label{S-sec:adhm}

Komatsu, Lee and Patel~\cite{Komatsu:2026tpi} propose that the BMN model is contained, in a limit, in a three-dimensional $\mathcal N=4$ gauge theory, the ADHM theory. In this section we compute, in that theory, one number that the Gram matrix $G=\frac12W_0$ of Eq.~\eqref{S-eq:Wt} determines, and we compare it with our result. The two agree for every $a$. The comparison is restricted to $N=2$, and it relies on the premises of the correspondence, which we list at the end.

\subsection{The invariant on the BMN side}

The basis $(\ket{\W_\T},\ket{\W_\F})$ of Eq.~\eqref{S-eq:Wt} is not unique: the state $\ket{\W_\F}$ can be rescaled, and a multiple of $\ket{\W_\T}$ can be added to it. We compare a quantity that does not change under these operations. Project $\ket{\W_\F}$ on the orthogonal complement of $\ket{\W_\T}$. By Eq.~\eqref{S-eq:Wt}, the squared norm of the projection is $G_{\F\F}-G_{\T\F}^2/G_{\T\T}=e^{-2a}\mathsf s(a)+\wfz(a)$, with
\begin{equation}
\mathsf s(a)=E_a[\wtv\rho^2]-\frac{E_a[\wtv\rho]^2}{E_a[\wtv]}=E_a\big[\wtv(\rho-\bar\rho)^2\big]\,,\qquad\bar\rho=\frac{E_a[\wtv\rho]}{E_a[\wtv]}\,.
\label{S-eq:sa}
\end{equation}
The first term comes from the first family, which contains the trivial vacuum, and the second from the fuzzy sphere. Their ratio
\begin{equation}
R_{\rm BMN}(a)=\frac{\wfz(a)}{e^{-2a}\mathsf s(a)}=\frac{8\sqrt{2\pi}}9\,\frac{a^{3/2}e^{2a}}{\mathsf s(a)}\,,
\label{S-eq:RBMN}
\end{equation}
by Eq.~\eqref{S-eq:wfz}, does not change under the operations above. It contains the function $\rho$ at every $v$, through $\mathsf s(a)$, and the constant of Eq.~\eqref{S-eq:wfz}. None of the checks of Sec.~\ref{S-sec:premises} tests these two from outside our formalism.

\subsection{The ADHM theory and its Gram matrix}

The ADHM theory has the gauge group $U(N_{\rm A})$, one adjoint and $N_{\rm f}$ fundamental hypermultiplets. Its states of magnetic charge $N$ are proposed to become the states of the $U(N)$ BMN model in the limit $N_{\rm A},N_{\rm f}\to\infty$ with $N$ and $N_{\rm f}^2/(4N_{\rm A})$ fixed~\cite{Komatsu:2026tpi}. We identify $N_{\rm f}^2/(4N_{\rm A})$ with $a=1/(108g^2)$; this coupling dictionary is part of the proposal. Localisation of the ADHM theory on $S^3$ is a sum over magnetic fluxes. At charge two there are two sectors, in which two eigenvalues carry the flux $(1,1)$, or one eigenvalue carries the flux $(2)$. The proposal identifies them with the trivial vacuum and the fuzzy sphere. The remaining eigenvalues form a dense sea. In the sector $(1,1)$ the difference $\sigma$ of the two charged eigenvalues corresponds to the variable of the first family, with $2\sigma^2=v$; this identification maps the Gaussian factor $e^{-2a\sigma^2}$ of the sector onto the factor $e^{-av}$ of Eq.~\eqref{S-eq:Ea}.

The Coulomb-branch operators of charge two and the lowest dimension, $\Delta=N_{\rm f}$, span a two-dimensional space~\cite{Dedushenko:2018icp}. A basis is the monopole $\mathcal M_{(1,1)}$, which has flux only in the sector $(1,1)$, and the product $\mathcal M_{(1)}\star\mathcal M_{(1)}$, which has flux in both sectors. In the sector $(2)$ the product has the coefficient one. In the sector $(1,1)$ it has the bubbling coefficient~\cite{Dedushenko:2018icp,Komatsu:2026tpi}
\begin{equation}
\mathsf z(\sigma)=2-\frac1{2(1+\sigma^2)}=\frac32+\frac12\,\rho(2\sigma^2)\,,
\label{S-eq:zsigma}
\end{equation}
relative to $\mathcal M_{(1,1)}$. In this space, $\mathcal M_{(1,1)}$ is the only operator, up to a factor, without flux in the sector $(2)$. By Eq.~\eqref{S-eq:Wt}, $\ket{\W_\T}$ is the only ground state, up to a factor, without a contribution from the second family. With the identification of the sectors with the families, $\mathcal M_{(1,1)}$ therefore corresponds to $\ket{\W_\T}$, and the Gram matrix of the two operators has the structure of Eq.~\eqref{S-eq:Wt} at $t=0$, with $\mathsf z$ in the role of $\rho$. The invariant of the previous subsection is the weight of the sector $(2)$ in the complement of $\mathcal M_{(1,1)}$, relative to the weight of the sector $(1,1)$ there. We computed it from the exact shift operators and gluing formula of Ref.~\cite{Dedushenko:2018icp}, by integrating out the sea at large $N_{\rm f}$. At leading order in the limit, at fixed $a$, we find
\begin{equation}
R_{\rm ADHM}(a)=\frac{8\pi}9\,\frac{e^{2a}}{\mathcal Y(a)}\,,\qquad
\mathcal Y(a)=\int_{-\infty}^\infty d\sigma\,e^{-2a\sigma^2}\,w_{\rm A}(\sigma)\big(\mathsf z(\sigma)-\bar{\mathsf z}\big)^2\,,\qquad
w_{\rm A}(\sigma)=\frac{\sigma^2(\sigma^2+1)}{(\sigma^2+\frac14)^2}\,,
\label{S-eq:RADHM}
\end{equation}
where $\bar{\mathsf z}=\int d\sigma\,e^{-2a\sigma^2}w_{\rm A}\,\mathsf z\big/\int d\sigma\,e^{-2a\sigma^2}w_{\rm A}$. The function $w_{\rm A}$ is the measure of $\sigma$ in the sector $(1,1)$ after the sea is integrated out~\cite{Komatsu:2026tpi}. The centre of mass of the two charged eigenvalues has the same Gaussian weight as the charged eigenvalue of the sector $(2)$, and its integral cancels in the ratio. The factor $e^{2a}$ is the ratio of the mean-field weights of the two sectors; Ref.~\cite{Komatsu:2026tpi} finds it and relates it to the action of a BMN instanton. The prefactor $\frac{8\pi}9=2\cdot2\cdot\frac{2\pi}9$ collects three constants of order one: the ratio $2$ of the Weyl factors of the two sectors; a factor $2$ in the ratio of the partition functions of the sea with $N_{\rm A}-1$ and $N_{\rm A}-2$ eigenvalues; and the ratio $\frac{2\pi}9$ of the self-energy of the charge-two eigenvalue to that of the two charge-one eigenvalues. The Weyl factor is in the formulas of Ref.~\cite{Komatsu:2026tpi}. The other two come from the discreteness of the sea and from the diagonal terms of its Gaussian fluctuations, which a continuum treatment of the sea does not keep. We derived Eq.~\eqref{S-eq:RADHM} by two analytic routes, without using the BMN result, and confirmed the last two constants numerically in a homogeneous Fermi gas of eigenvalues, to $10^{-12}$ and $10^{-6}$ respectively. The search for these two constants was prompted by the size of the mismatch without them; their values were derived without using the BMN result.

\subsection{The comparison}

At $v=2\sigma^2$ the ADHM functions are those of our first family:
\begin{equation}
w_{\rm A}(\sigma)=16\sigma^2\,\wtv(2\sigma^2)\,,\qquad\mathsf z(\sigma)=\tfrac32+\tfrac12\rho(2\sigma^2)\,,\qquad e^{-2a\sigma^2}=e^{-av}\,.
\end{equation}
The change of variables $v=2\sigma^2$ maps the measure on the line to that of Eq.~\eqref{S-eq:Ea}: for any function $f$,
\begin{equation}
\int_{-\infty}^\infty d\sigma\,e^{-2a\sigma^2}\,16\sigma^2\,f(2\sigma^2)=4\sqrt2\int_0^\infty dv\,\sqrt v\,e^{-av}f(v)=2\sqrt{2\pi}\,a^{-3/2}\,E_a[f]\,.
\end{equation}
With $f=\wtv$ and $f=\wtv\rho$ it shows that the weight $e^{-2a\sigma^2}w_{\rm A}$ defines the same mean as $E_a[\wtv\,\cdot\,]$. Since $\mathsf z$ is an affine function of $\rho$, $\bar{\mathsf z}=\frac32+\frac12\bar\rho$ and $\mathsf z(\sigma)-\bar{\mathsf z}=\frac12\big(\rho(2\sigma^2)-\bar\rho\big)$.
With $f=\frac14\wtv(\rho-\bar\rho)^2$, this gives $\mathcal Y(a)=\sqrt{\pi/2}\,a^{-3/2}\,\mathsf s(a)$, and therefore
\begin{equation}
R_{\rm ADHM}(a)=\frac{8\pi}9\sqrt{\frac2\pi}\,\frac{a^{3/2}e^{2a}}{\mathsf s(a)}=R_{\rm BMN}(a)\qquad\text{for every }a>0\,.
\label{S-eq:Requal}
\end{equation}
We confirmed Eq.~\eqref{S-eq:Requal} numerically at eleven values of $a$ between $10^{-3}$ and $50$, with three methods that differ from the derivation, to between $10^{-8}$ and $10^{-51}$.

\subsection{What the comparison tests}

Equation~\eqref{S-eq:Requal} has three parts. The exponent $e^{2a}$ reproduces the mechanism of Ref.~\cite{Komatsu:2026tpi}, which relates the sector weights to the instanton action; its agreement is that paper's claim rather than a new test. The power $a^{3/2}$ tests Eq.~\eqref{S-eq:wfza}, which Secs.~\ref{S-sub:wfzGauss} and \ref{S-sub:wfzmass} derive in two ways. The constant $\frac{8\sqrt{2\pi}}9$ tests the constant of Eq.~\eqref{S-eq:wfz} relative to the constants of the first family: the normalisation fixed below Eq.~\eqref{S-eq:dMdv}, and the constant of the integral over the cone that Eq.~\eqref{S-eq:NF} removes. The function $\mathsf s(a)$ tests $\rho$ at every $v$, up to an additive constant, which the invariant does not see. The weight $\wtv$ and the factor $e^{-av}$ of the first family enter both sides; the proposal of Ref.~\cite{Komatsu:2026tpi} already relates them to the measure of the localisation integral, so their agreement is not a new test.

The comparison does not test the premises of the correspondence. Reference~\cite{Komatsu:2026tpi} matches the measures within each sector and the insertions of minuscule monopoles; it leaves open the relation of the bubbled sector to BMN instantons. We assume in addition that the Gram matrix of the two ADHM operators, including the relative weight of the two sectors, is the Gram matrix of BMN ground states. The other premises are the identification of the sectors $(1,1)$ and $(2)$ with the two families, and with it that of $\mathcal M_{(1,1)}$ with $\ket{\W_\T}$; the reflection positivity of the pairing that defines the ADHM Gram matrix; and the coupling dictionary. On the ADHM side, it holds at leading order in the limit at fixed $a$. The corrections are estimated to be of order $N_{\rm f}^{-1/2}$, not uniformly in $a$, and the transfer of the two local constants from a homogeneous Fermi gas to the non-uniform sea is argued, not proved. It also tests only the invariant~\eqref{S-eq:RBMN}, not the matrix $W_t$ at $t\neq0$ or the choice of the basis states.

\section{The overlap with the BFSS ground state}
\label{S-sec:overlap}

This section proves Eqs.~\lettereqref{L-eq:chi} and \lettereqref{L-eq:beta} of the Letter and gives the numbers behind Eq.~\lettereqref{L-eq:analytic} of the Letter. Only the gap above the ground states is taken from the End Matter of the Letter. We write $B=\ket{\W_\BFSS}$ for the normalised BFSS ground state as a function of $X=g^{-1/3}\tilde X$. We assume that it is unique and $SO(9)$ invariant, with finite $\ev{(\Tr\tilde Y)^2}_B$. Here $Y=X^IX^I$, so that $\Tr Y=X_{I\ca}X_{I\ca}$, and $\Tr\tilde Y=g^{2/3}\Tr Y$.

\subsection{Inputs from the BFSS bootstrap}

Ref.~\cite{Bajaj:2026sba} gives $\ev{\Tr\tilde Y}_B\leq8.074275$ and $\ev{\Tr\tilde Y^4}_B\leq800.628$. For $N=2$, $Y=\frac12\Tr Y\,\mathds 1$, so $\Tr Y^4=(\Tr Y)^4/8$. The H\"older inequality then gives
\begin{equation}
\ev{(\Tr\tilde Y)^2}_B\leq\ev{\Tr\tilde Y}_B^{2/3}\ev{(\Tr\tilde Y)^4}_B^{1/3}\leq74.75\,.
\label{S-eq:R4B}
\end{equation}
Let $N_{IJ}=X_{I\ca}X_{J\ca}$, with nonzero eigenvalues $s_\ca^2$, and $V=-\frac14\Tr[X^I,X^J][X^I,X^J]=\sum_{\ca<\cb}s_\ca^2s_\cb^2$. The operator $\mathcal S=\frac13\Tr X^iX^i-\frac16\Tr X^pX^p=C_{IJ}N_{IJ}$ has a traceless $C$ with $\mathrm{tr}\,C^2=\frac12$, so it is in the $\mathbf{44}$ of $SO(9)$. In an $SO(9)$ singlet, therefore,
\begin{equation}
\ev{\mathcal S^2}_B=\frac{\mathrm{tr}\,C^2}{44}\ev{\mathrm{tr}\,N^2-\tfrac19(\mathrm{tr}\,N)^2}_B=\Big(\frac1{99}\ev{(\Tr\tilde Y)^2}_B-\frac1{44}\ev{\tilde V}_B\Big)g^{-4/3}\,.
\label{S-eq:S2B}
\end{equation}
With Eq.~\eqref{S-eq:R4B} and the lower bound $\ev{\tilde V}_B\geq17.112$ of Ref.~\cite{Bajaj:2026sba}, $\ev{\mathcal S^2}_B\leq(0.6051)^2g^{-4/3}$.

\subsection{The Hardy inequality}

Ref.~\cite{Michel:2026uce} constructs operators $\tau_\alpha^{IJ}$, linear in $X$ and $\Theta$, with $\sum_\alpha\{\tilde Q^{(0)}_\alpha,\tau^{IJ}_\alpha\}=J_{IJ}$, where $\tilde Q^{(0)}_\alpha$ is the BFSS part $Q^{(0)}_\alpha$ of Sec.~\ref{S-sub:chi} in the variables $\tilde X$. With the BMN charges, the mass term adds to the anticommutator the traces of products of $\gamma$ matrices of rank two or four (from $Q_\alpha$) and of rank one or three (from $\tau_\alpha$). These products contain an odd number, at most seven, of different $\gamma$ matrices, and their traces vanish. So the identity holds for every $g$. We checked it with explicit $\gamma$ matrices.

Let $\eta_\delta$ be a multiplet that transforms like $Q_\alpha$, that is, in the $(\mathbf2,\mathbf4)$ or $(\mathbf2,\bar{\mathbf4})$ of $SO(3)\times SO(6)$. Sum the identities for the eighteen generators $J_A$ with weights $w_A$, with one weight $w_3$ for $SO(3)$, one weight $w_6$ for $SO(6)$, and free coefficients in the rank-three part of $\tau$. 
Only now do we include the inverse radius. 
The anticommutator of $Q_\alpha$ with $(\Tr Y)^{-1}\tau^A_\alpha$, summed over $\alpha$, is $(\Tr Y)^{-1}J_A$ plus $\sum_\alpha[Q_\alpha,(\Tr Y)^{-1}]\tau^A_\alpha$, and this commutator is $(\Tr Y)^{-2}$ times an operator linear in $X$ and $\Theta$. If the rank-three coefficients differ from those of Ref.~\cite{Michel:2026uce}, $(\Tr Y)^{-1}$ times a remainder with two fermions adds to this.
On the multiplet, the generators give a Casimir. 
After the Cauchy--Schwarz inequality, the bound on $\sum_\delta\ev{H}_{\eta_\delta}$ depends on the states only through the Gram matrix $\Gamma$ of the states $X_{I\ca}\Theta_{\ca\beta}(\Tr Y)^{-1}\eta_\delta$ and, for the remainder with two fermions that appears when the rank-three coefficients differ from those of Ref.~\cite{Michel:2026uce}, the Gram matrix of the states $\Theta_{\ca\beta}(\Tr Y)^{-1/2}\eta_\delta$. 
The matrix $\Gamma$ is positive and invariant, and the anticommutator of the fermions fixes its symmetric part in terms of one number in $[0,1]$. It fixes the symmetric part of the second Gram matrix completely. We take the worst case over all such pairs of Gram matrices and the best combination of generators.
This is a small semidefinite program. Its dual solution gives the bound. 
Two independent codes, both in double precision, find
\begin{equation}
K=1.786\ \text{to}\ 1.80\,.
\end{equation}
We quote $K=1.80$. For comparison, a direct Cauchy--Schwarz estimate of $\sum_\alpha\tau_\alpha^2$ gives $K=2.67$. The four planes of rotation of Ref.~\cite{Michel:2026uce} give $K=3.18$, and not their value $2.64$: in BMN only $SO(3)\times SO(6)$ is available, so $\sum_\alpha\tau_\alpha^2\leq\frac{61}{1568}\Tr Y$ instead of $\frac1{28}\Tr Y$. The constant does not depend on $g$ or on the mass.

\emph{From the Hardy inequality to $H^{-1}$.} Let $\mathcal V$ be the span of all states that transform like $Q_\alpha$. Eq.~\lettereqref{L-eq:hardy} of the Letter states $\bra\psi H\ket\psi\geq K^{-1}\bra\psi(\Tr Y)^{-1}\ket\psi$ for every $\psi\in \mathcal V$. Both $H$ and $\Tr Y$ are invariant under $SO(3)\times SO(6)$, so they map $\mathcal V$ into $\mathcal V$. By Eq.~\lettereqref{L-eq:hardy}, $H$ has no zero eigenvalue on $\mathcal V$, so $H^{-1}$ is defined there. For $\eta\in \mathcal V$ put $\psi=H^{-1}\eta\in \mathcal V$. By the Cauchy--Schwarz inequality and then Eq.~\lettereqref{L-eq:hardy} for $\psi$,
\begin{equation}
\bra\eta H^{-1}\ket\eta=\ev{(\Tr Y)^{-1/2}\psi|(\Tr Y)^{1/2}\eta}\leq\bra\psi(\Tr Y)^{-1}\ket\psi^{1/2}\bra\eta\Tr Y\ket\eta^{1/2}\leq\big(K\bra\eta H^{-1}\ket\eta\big)^{1/2}\bra\eta\Tr Y\ket\eta^{1/2}\,,
\end{equation}
since $\bra\psi H\ket\psi=\bra\eta H^{-1}\ket\eta$. Squaring and dividing by $\bra\eta H^{-1}\ket\eta>0$ gives
\begin{equation}
\bra\eta H^{-1}\ket\eta\leq K\bra\eta\Tr Y\ket\eta\,,
\label{S-eq:Hinv}
\end{equation}
for every $\eta\in \mathcal V$. Equivalently, $H\geq K^{-1}(\Tr Y)^{-1}>0$ on $\mathcal V$ implies $H^{-1}\leq K\Tr Y$ on $\mathcal V$, because the inverse is operator monotone.

\subsection{The weight outside the ground space}
\label{S-sub:chi}

We now prove Eq.~\lettereqref{L-eq:chi} of the Letter. Expand $\ket B=\alpha\ket{\W_+}+\beta\ket{\W_-}+\ket\chi$ as in Eq.~\lettereqref{L-eq:expand} of the Letter, and write $\ket\chi=\sum_E\ket{\chi_E}$ in eigenstates of $H$. The state $\ket B$ is $SO(9)$ invariant and the ground states are singlets of $SO(3)\times SO(6)$ (Sec.~\ref{S-sec:setup}), so $\ket\chi$ contains only such singlets. The End Matter of the Letter shows that every singlet with $E>0$ has $E\geq\frac13$.

\emph{The two halves of the charges.} The projectors $\Pi^\pm$ of Sec.~\ref{S-sec:setup} are hermitian, with $(\Pi^\pm)^2=\Pi^\pm$ and $\Pi^++\Pi^-=1$. For an operator $O$ and a state $\psi$, put $v_\beta=OQ_\beta\psi$. Then $OQ^\pm_\alpha\psi=\sum_\beta\Pi^\pm_{\alpha\beta}v_\beta$, and
\begin{equation}
\sum_\alpha\nrm{OQ^\pm_\alpha\psi}^2=\sum_{\beta\gamma}\big[(\Pi^\pm)^\dagger\Pi^\pm\big]_{\beta\gamma}\ev{v_\beta|v_\gamma}=\sum_{\beta\gamma}\Pi^\pm_{\beta\gamma}\ev{v_\beta|v_\gamma}\,.
\label{S-eq:projsum}
\end{equation}
The sum of the two signs is $\sum_\alpha\nrm{OQ_\alpha\psi}^2$.

\emph{From $\nrm\chi^2$ to $H^{-1}$.} The supercharges are hermitian and $\sum_\alpha Q_\alpha Q_\alpha=16H$. With $O=1$ and $\psi=\chi_E$, Eq.~\eqref{S-eq:projsum} gives
\begin{equation}
16E\,\nrm{\chi_E}^2=\sum_\alpha\big(\nrm{Q^+_\alpha\chi_E}^2+\nrm{Q^-_\alpha\chi_E}^2\big)\,.
\end{equation}
By Eq.~\eqref{S-eq:shift}, $Q^+_\alpha\ket{\chi_E}$ has the energy $E+\frac1{12}$, which is at most $\frac54E$ because $E\geq\frac13$. And $Q^-_\alpha\ket{\chi_E}$ has the energy $E-\frac1{12}$, which lies between $\frac14$ and $E$. So
\begin{equation}
\frac1E\nrm{Q^+_\alpha\chi_E}^2\leq\frac54\bra{Q^+_\alpha\chi_E}H^{-1}\ket{Q^+_\alpha\chi_E}\,,\qquad\frac1E\nrm{Q^-_\alpha\chi_E}^2\leq\bra{Q^-_\alpha\chi_E}H^{-1}\ket{Q^-_\alpha\chi_E}\,.
\end{equation}
Components with different $E$ stay orthogonal after the action of $Q^\pm_\alpha$, because their energies differ, and $H^{-1}$ does not mix them. So the sum over $E$ gives expectation values in $Q^\pm_\alpha\ket\chi$. All $Q_\alpha$ annihilate $\ket{\W_\pm}$, so $Q^\pm_\alpha\ket\chi=Q^\pm_\alpha\ket B$. With $Q^-_\alpha=(Q^+_\alpha)^\dagger$,
\begin{equation}
\nrm\chi^2\leq\frac1{16}\sum_\alpha\Big[\frac54\bra BQ^-_\alpha H^{-1}Q^+_\alpha\ket B+\bra BQ^+_\alpha H^{-1}Q^-_\alpha\ket B\Big]\,.
\label{S-eq:chiH}
\end{equation}
This is the first inequality in the End Matter of the Letter.

\emph{The Hardy bound.} The states $Q^\pm_\alpha\ket B$ lie in $\mathcal V$, because $\ket B$ is a singlet. So Eq.~\eqref{S-eq:Hinv} applies to each term,
\begin{equation}
\nrm\chi^2\leq\frac K{16}\sum_\alpha\Big[\frac54\nrm{(\Tr Y)^{1/2}Q^+_\alpha B}^2+\nrm{(\Tr Y)^{1/2}Q^-_\alpha B}^2\Big]\,.
\label{S-eq:chiY}
\end{equation}

\emph{The mass term.} Write Eq.~\eqref{S-eq:Q} as $Q_\alpha=Q^{(0)}_\alpha+Q^{\rm m}_\alpha$, where
\begin{equation}
Q^{\rm m}_\alpha=\sum_{I,\ca}c_I\,X_{I\ca}\big(\gamma^I\gamma^{123}\Theta_\ca\big)_\alpha\,,\qquad c_i=-\tfrac13\,,\quad c_p=-\tfrac16\,,
\end{equation}
contains the mass terms. In the variables $\tilde X=g^{1/3}X$, the terms with $P^I$ and with the commutator are $g^{1/3}$ times the BFSS supercharge with unit coupling, which annihilates $\ket B$. So $Q_\alpha\ket B=Q^{\rm m}_\alpha\ket B$. The operator $Q^{\rm m}_\alpha$ is hermitian and commutes with $\Tr Y$. So, with $O=(\Tr Y)^{1/2}$ and $\psi=B$,
\begin{equation}
\ev{v_\beta|v_\gamma}=\bra BQ^{\rm m}_\beta\,\Tr Y\,Q^{\rm m}_\gamma\ket B=\sum_{I,J}c_Ic_J\big(\gamma^I\gamma^{123}\big)_{\beta\delta}\big(\gamma^J\gamma^{123}\big)_{\gamma\epsilon}\,\mathcal E_{IJ\delta\epsilon}\,,\qquad
\mathcal E_{IJ\delta\epsilon}=\ev{X_{I\ca}X_{J\cb}\Theta_{\ca\delta}\Theta_{\cb\epsilon}\Tr Y}_B\,.
\end{equation}
Since $\ket B$ is $SO(9)$ invariant, $\mathcal E$ is an invariant tensor of $SO(9)$ in two vector and two spinor indices. The products $\mathbf9\otimes\mathbf9=\mathbf1\oplus\mathbf{36}\oplus\mathbf{44}$ and $\mathbf{16}\otimes\mathbf{16}=\mathbf1\oplus\mathbf9\oplus\mathbf{36}\oplus\mathbf{84}\oplus\mathbf{126}$ share only $\mathbf1$ and $\mathbf{36}$, so $\mathcal E$ is a combination of $\delta_{IJ}\delta_{\delta\epsilon}$ and $(\gamma^{IJ})_{\delta\epsilon}$. The second has coefficient zero. Indeed, its contraction with $\mathcal E$ contains $X_{I\ca}X_{J\cb}$ antisymmetrised in $I,J$, which is antisymmetric in $\ca,\cb$, and $\sum_{\delta\epsilon}(\gamma^{IJ})_{\delta\epsilon}\Theta_{\ca\delta}\Theta_{\cb\epsilon}$, which is symmetric in $\ca,\cb$ because $\gamma^{IJ}$ is antisymmetric and traceless. The contraction with $\delta_{IJ}\delta_{\delta\epsilon}$ uses $\sum_\epsilon\Theta_{\ca\epsilon}\Theta_{\cb\epsilon}=8\delta_{\ca\cb}$ plus a part antisymmetric in $\ca,\cb$, and gives $8\ev{(\Tr Y)^2}_B$. So
\begin{equation}
\mathcal E_{IJ\delta\epsilon}=\frac1{18}\,\delta_{IJ}\delta_{\delta\epsilon}\ev{(\Tr Y)^2}_B\,.
\end{equation}
Since $\gamma^{123}$ is orthogonal, $(\gamma^I\gamma^{123})(\gamma^I\gamma^{123})^\top=1$ for each $I$, and $\sum_Ic_I^2=\frac39+\frac6{36}=\frac12$. Hence
\begin{equation}
\ev{v_\beta|v_\gamma}=\frac1{36}\,\delta_{\beta\gamma}\ev{(\Tr Y)^2}_B\,.
\end{equation}
By Eq.~\eqref{S-eq:projsum} and ${\rm tr}\,\Pi^\pm=8$,
\begin{equation}
\sum_\alpha\nrm{(\Tr Y)^{1/2}Q^\pm_\alpha B}^2=\frac29\ev{(\Tr Y)^2}_B\,,
\label{S-eq:twoninths}
\end{equation}
for each sign, and $\frac49\ev{(\Tr Y)^2}_B$ for the sum, as in the End Matter of the Letter.

\emph{Result.} Eqs.~\eqref{S-eq:chiY} and \eqref{S-eq:twoninths} give
\begin{equation}
\nrm\chi^2\leq\frac K{16}\Big(\frac54+1\Big)\frac29\ev{(\Tr Y)^2}_B=\frac K{32}\ev{(\Tr Y)^2}_B=\frac K{32}\ev{(\Tr\tilde Y)^2}_B\,g^{-4/3}\,,
\label{S-eq:chiresult}
\end{equation}
which is Eq.~\lettereqref{L-eq:chi} of the Letter. With $K=1.80$ and Eq.~\eqref{S-eq:R4B}, $\nrm\chi^2\leq4.205\,g^{-4/3}$.

\subsection{The weight on $\ket{\W_-}$}

Since $\bra{\W_-}\mathcal S\ket{\W_+}=0$ and $\bra{\W_-}\mathcal S\ket{\W_-}=\lambda_-$, Eq.~\lettereqref{L-eq:expand} of the Letter gives $\bra{\W_-}\mathcal S\ket B=\beta\lambda_-+\bra{\W_-}(\mathcal S-\lambda_-)\ket\chi$. The Cauchy--Schwarz inequality bounds the two matrix elements by $|\bra{\W_-}\mathcal S\ket B|\leq\ev{\mathcal S^2}_B^{1/2}$ and $|\bra{\W_-}(\mathcal S-\lambda_-)\ket\chi|\leq\nrm{\chi}\,(\ev{\mathcal S^2}_{\W_-}-\lambda_-^2)^{1/2}$, where the second uses $\ev{\mathcal S}_{\W_-}=\lambda_-$. This is Eq.~\lettereqref{L-eq:beta} of the Letter. The bootstrap of $\ket{\W_-}$ at level $W=3$, with the inputs $C_{\W_-}(2)$, $C_{\W_-}(4)$ and $C_{\W_-}(6)$, gives the upper bounds on $\ev{\mathcal S^2}_{\W_-}$ in Table~\ref{S-tab:overlap}.

\begin{table}[h]
\centering
\begin{tabular}{@{}ccccccc@{}}
\hline\hline
$g$ & $\lambda_-$ & $\ev{\mathcal S^2}_{\W_-}\leq$ & $\nrm\chi^2\leq$ & $|\beta|^2\leq$ & $|\ev{\W_\BFSS|\W_+}|^2\geq$ & $(1-\text{bound})\,g^{4/3}$\\
\hline
$14$ & $-1.500001$ & $7.1091$ & $0.125$ & $0.346$ & $52.9\%$ & $15.88$\\
$34$ & $-1.500000$ & $7.0929$ & $0.0382$ & $0.106$ & $85.6\%$ & $15.84$\\
$100$ & $-1.500000$ & $7.0832$ & $9.06\times10^{-3}$ & $2.50\times10^{-2}$ & $96.59\%$ & $15.82$\\
$428.13$ & $-1.500000$ & $7.0779$ & $1.30\times10^{-3}$ & $3.60\times10^{-3}$ & $99.510\%$ & $15.81$\\
$10^3$ & $-1.500000$ & $7.0765$ & $4.20\times10^{-4}$ & $1.16\times10^{-3}$ & $99.842\%$ & $15.81$\\
$10^4$ & $-1.500000$ & $7.0749$ & $1.95\times10^{-5}$ & $5.39\times10^{-5}$ & $99.9927\%$ & $15.81$\\
\hline\hline
\end{tabular}
\caption{The bound on the overlap. The fourth column is Eq.~\eqref{S-eq:chiresult} with $K=1.80$ and Eq.~\eqref{S-eq:R4B}, and the fifth is Eq.~\lettereqref{L-eq:beta} of the Letter with $\ev{\mathcal S^2}_B^{1/2}\leq0.6051\,g^{-2/3}$.}
\label{S-tab:overlap}
\end{table}

If $\ket{\W_-}$ had the moments of two D0-branes in the harmonic trap, $\ev{\mathcal S^2}_{\W_-}=\frac{27}4$, and the last column would be $15.12$. So higher levels can reduce the coefficient $c$ in Eq.~\lettereqref{L-eq:analytic} of the Letter by at most about $5\%$.

\subsection{A variant with $\Tr Y$}

At $g=428.13$ the plotted $W=4$ bounds on both ground states give a slightly better result. Replace $\mathcal S$ by $\Tr Y-b$, with a constant $b$. The matrix element of $\Tr Y$ between $\ket{\W_+}$ and $\ket{\W_-}$ is not zero, but constants drop out between orthogonal states. With $m_\pm=\ev{\Tr Y}_{\W_\pm}$ and $\sigma_\pm^2$ the variance of $\Tr Y$ in $\ket{\W_\pm}$,
\begin{equation}
(m_--b)\,|\beta|\leq\ev{(\Tr Y-b)^2}_B^{1/2}+\sigma_++\nrm\chi\,\sigma_-\,.
\end{equation}
The plots give $(m_-/2)^{1/2}\geq3.3537$ and $\sigma_-^2/m_-^2\leq0.241$, and $\sigma_+\leq2\sqrt{0.064}$. The moments of $B$ follow from Ref.~\cite{Bajaj:2026sba}. The best constant, $b=0.140$, is close to $\ev{\Tr Y}_B$. The result is $|\beta|\leq0.043$, $\nrm\chi^2\leq1.29\times10^{-3}$ and $|\ev{\W_\BFSS|\W_+}|^2\geq99.6\%$.

\section{Perturbation theory for the size}
\label{S-sec:pert}

Fig.~\letterref{L-fig:size} of the Letter compares the bootstrap bounds on the size $r=(\ev{\Tr X^IX^I}/2)^{1/2}$ with the leading order of perturbation theory at small $g$ around the two classical vacua~\cite{Dasgupta:2002hx}. For the $SU(2)$ part,
\begin{align}
r^2&=\frac1{12g^2}\big(1+O(g^2)\big)\qquad\text{(fuzzy sphere)}\,,\label{S-eq:pert-fuzzy}\\
r^2&=\frac{135}4\big(1+O(g^2)\big)\qquad\text{(trivial vacuum)}\,.\label{S-eq:pert-trivial}
\end{align}
The first is the classical value $\Tr X^iX^i=1/(6g^2)$ at the fuzzy sphere. The zero-point fluctuations around it are of order one; for example, the $X^p$ are oscillators of frequency $\frac12$~\cite[Sec.~5.2]{Dasgupta:2002hx}, which give $\ev{\Tr X^pX^p}=18$. The second comes from the zero-point fluctuations of the oscillators at the trivial vacuum, $\ev{\Tr X^iX^i}=\frac{27}2$ and $\ev{\Tr X^pX^p}=54$, with frequencies $\frac13$ and $\frac16$; the cubic and quartic terms correct it at order $g^2$. At weak coupling $\ket{\W_+}$ and $\ket{\W_-}$ have the moments of the fuzzy sphere and of the trivial vacuum, so these expressions apply to them.

\section{Mixed ground states}
\label{S-sec:mixed}

The ground space is two-dimensional, so the bootstrap must also allow mixed ground states. The bootstrap constraints of the Letter are linear in the expectation values, and a convex combination of positive moment matrices is positive. A density matrix $\varrho=\sum_kp_k\ket{\psi_k}\bra{\psi_k}$, with $p_k\geq0$, $\sum_kp_k=1$ and every $\ket{\psi_k}$ a ground state, therefore satisfies every constraint that the $\ket{\psi_k}$ satisfy. So the input~\lettereqref{L-eq:input} of the Letter must select a density matrix on the ground space, and not only a vector. Here we find which inputs do this.

\subsection{The Bloch ball}
In the orthonormal basis $(\ket{\W_+},\ket{\W_-})$, every density matrix on the ground space is
\begin{equation}
\varrho=\frac12\begin{pmatrix}1+n_3&n_1-in_2\\n_1+in_2&1-n_3\end{pmatrix},\qquad \vec n=(n_1,n_2,n_3)\in\mathbb R^3,\quad |\vec n|\leq1\,,
\label{S-eq:bloch}
\end{equation}
since $\varrho$ is hermitian with unit trace, and positivity is equivalent to $|\vec n|\leq1$. From $\Tr\varrho^2=\frac12(1+|\vec n|^2)$, the state is pure exactly when $|\vec n|=1$. So pure states lie on the unit sphere, and mixed states lie in its interior. The pure state
\begin{equation}
\ket\psi=\cos\theta\ket{\W_+}+e^{i\varphi}\sin\theta\ket{\W_-}
\end{equation}
has $\varrho_{++}=\cos^2\theta$ and $\varrho_{+-}=\cos\theta\sin\theta\,e^{-i\varphi}$, hence
\begin{equation}
\vec n=(\sin2\theta\cos\varphi,\ \sin2\theta\sin\varphi,\ \cos2\theta)\,.
\label{S-eq:bloch-pure}
\end{equation}
The polar angle on the sphere is $2\theta$, the azimuth is the relative phase $\varphi$, and $\ket{\W_\pm}$ are the poles $n_3=\pm1$.

\subsection{What the protected moments fix}
The matrix $W_t$ of Eq.~\eqref{S-eq:Wt} is real and symmetric in the basis $(\ket{\W_\T},\ket{\W_\F})$, for every $t$. The vectors $\ket{\W_\pm}\propto e^{-a}\rho_\pm\ket{\W_\T}+\ket{\W_\F}$ have real coefficients, since $\lambda_\pm$ and $\rho_\pm$ are real. A real change of basis keeps a real symmetric matrix real and symmetric. So in the basis $(\ket{\W_+},\ket{\W_-})$, the matrix of $\Tr\phi^{2n}$ on the ground space is
\begin{equation}
\begin{pmatrix}C_{\W_+}(2n)&\Gamma_n\\\Gamma_n&C_{\W_-}(2n)\end{pmatrix},\qquad \Gamma_n=\bra{\W_+}\Tr\phi^{2n}\ket{\W_-}\in\mathbb R\,,
\end{equation}
with $\Gamma_1=0$, because $\ket{\W_\pm}$ are the eigenvectors of $\Tr\phi^2$ on the ground space. With $\Tr(\varrho M)=\sum_{ij}\varrho_{ij}M_{ji}$ and Eq.~\eqref{S-eq:bloch},
\begin{equation}
\ev{\Tr\phi^{2n}}_\varrho=\frac{C_{\W_+}(2n)+C_{\W_-}(2n)}2+\frac{C_{\W_+}(2n)-C_{\W_-}(2n)}2\,n_3+\Gamma_n\,n_1\,.
\label{S-eq:C-bloch}
\end{equation}
The odd moments vanish in every ground state. Thus no protected moment depends on $n_2$: a coefficient of $n_2$ would need an imaginary part of $\Gamma_n$. The same holds for the whole generating function $\Tr e^{t\phi}$, since $W_t$ is real for every $t$.

The input with $n=1$ fixes $n_3$; this is Eq.~\lettereqref{L-eq:range} of the Letter, with $p_+=\varrho_{++}=\frac12(1+n_3)$. The input with $n=2$ then fixes $n_1$, provided $\Gamma_2\neq0$. From Eq.~\eqref{S-eq:Wt}, with the sign convention $\ket{\W_\pm}\propto e^{-a}\rho_\pm\ket{\W_\T}+\ket{\W_\F}$, we find $g^{3/2}\Gamma_2=0.08481$, $0.08484$, $0.08484$ at $g=10$, $100$, $1000$, and $\Gamma_3/\Gamma_2\simeq-4.50$, $\Gamma_4/\Gamma_2\simeq25.3$ in this range. An expansion of Eq.~\eqref{S-eq:Wt} in powers of $a^{1/4}$ gives the limit exactly for $n=2,\ldots,5$,
\begin{equation}
\lim_{g\to\infty}g^{3/2}\,\Gamma_n=(-1)^n\,\frac{8\,(n-1)\,(2n-3)!!\,(3/4)^n}{(2\pi)^{1/4}\,108^{3/4}}\,,
\label{S-eq:Gamma-limit}
\end{equation}
that is $0.08484$, $-0.3818$ and $2.1475$ for $n=2$, $3$ and $4$, with corrections of relative order $g^{-2}$. So $\Gamma_n\neq0$ and $\Gamma_n=O(g^{-3/2})$ for $n\geq2$. Each input with $n\geq3$ is one more linear equation in $n_1$ and $n_3$ only, so it adds no new condition.

\begin{figure}[t]
\centering
\begin{tikzpicture}[x={(-1.543cm,-0.276cm)},y={(1.838cm,-0.231cm)},z={(0cm,2.373cm)},line cap=round,>=stealth]
  \def\cp{0.560}\def\sp{0.829}
  \draw[thin] (0,0) circle (2.4cm);
  \draw[very thin,dashed,gray] plot[domain=0:360,samples=90,variable=\t] ({cos(\t)},{sin(\t)},0);
  \draw[blue!70!black,thick,dashed] (0cm,-2.373cm) arc[start angle=-90,end angle=90,x radius=1.543cm,y radius=2.373cm];
  \draw[very thin,dashed,gray] (0,0,-1)--(0,0,1);
  \draw[->,thin,gray] (0,0,1)--(0,0,1.35) node[left,black] {$n_3$};
  \draw[->,thin,gray] (0,0,0)--(1.85,0,0) node[left,black] {$n_1$};
  \draw[->,thin,gray] (0,0,0)--(0,1.65,0) node[right,black] {$n_2$};
  \fill[teal!25,opacity=0.8] plot[domain=0:360,samples=90,variable=\t] ({0.893*cos(\t)},{0.893*sin(\t)},0.45);
  \draw[teal!70!black,thin] plot[domain=0:360,samples=90,variable=\t] ({0.893*cos(\t)},{0.893*sin(\t)},0.45);
  \draw[orange!85!black,line width=1.6pt] (0.5,-0.74,0.45)--(0.5,0.74,0.45);
  \draw[violet,dashed,thin] (0,0,0)--(0.5,0.74,0) (0.5,0.74,0)--(0.5,0.74,0.45);
  \draw[->,violet,thick] (0,0,0)--(0.5,0.74,0.45);
  \draw[violet,thick] plot[domain=0:63.3,samples=30,variable=\s] ({0.4*sin(\s)*\cp},{0.4*sin(\s)*\sp},{0.4*cos(\s)});
  \draw[violet,thick] plot[domain=0:55.9,samples=30,variable=\t] ({0.6*cos(\t)},{0.6*sin(\t)},0);
  \node[violet] at ({0.6*sin(30)*\cp},{0.6*sin(30)*\sp},{0.6*cos(30)}) [right=1pt] {$2\theta$};
  \node[violet] at ({0.6*cos(28)},{0.6*sin(28)},0) [below=2pt] {$\varphi$};
  \draw[blue!70!black,thick] (0cm,2.373cm) arc[start angle=90,end angle=270,x radius=1.543cm,y radius=2.373cm];
  \fill[violet] (0,0,1) circle (2pt) node[above right] {$\ket{\W_+}$};
  \fill[violet] (0,0,-1) circle (2pt) node[below right] {$\ket{\W_-}$};
  \fill[orange!85!black] (0.5,0.74,0.45) circle (2.2pt);
  \draw[very thin,gray] (0.5,0.74,0.45)--++(1.9cm,-0.55cm) node[right,orange!85!black] {$\psi(\varphi)$};
  \fill[orange!85!black] (0.5,-0.74,0.45) circle (2.2pt) node[left=3pt] {$\psi(-\varphi)$};
  \fill[violet] (0.5,0,0.45) circle (1.8pt);
\end{tikzpicture}
\caption{The Bloch ball of the ground space, Eq.~\eqref{S-eq:bloch}. Pure states lie on the sphere and mixed states inside. The pure state $\psi(\varphi)$ of Eq.~\eqref{S-eq:bloch-pure} has polar angle $2\theta$ and azimuth $\varphi$. The input with $n=1$ fixes $n_3$ (shaded disc); the input with $n=2$ also fixes $n_1$ (orange chord). Every state on the chord has the same protected moments: the pure states $\psi(\pm\varphi)$ at its ends, and mixed states in between, such as their equal mixture (dot). The chord is a single point only if it touches the sphere at $n_2=0$, on the great circle $n_2=0$ (blue). Every ground state used as input in this work lies on this circle.}
\label{S-fig:bloch}
\end{figure}
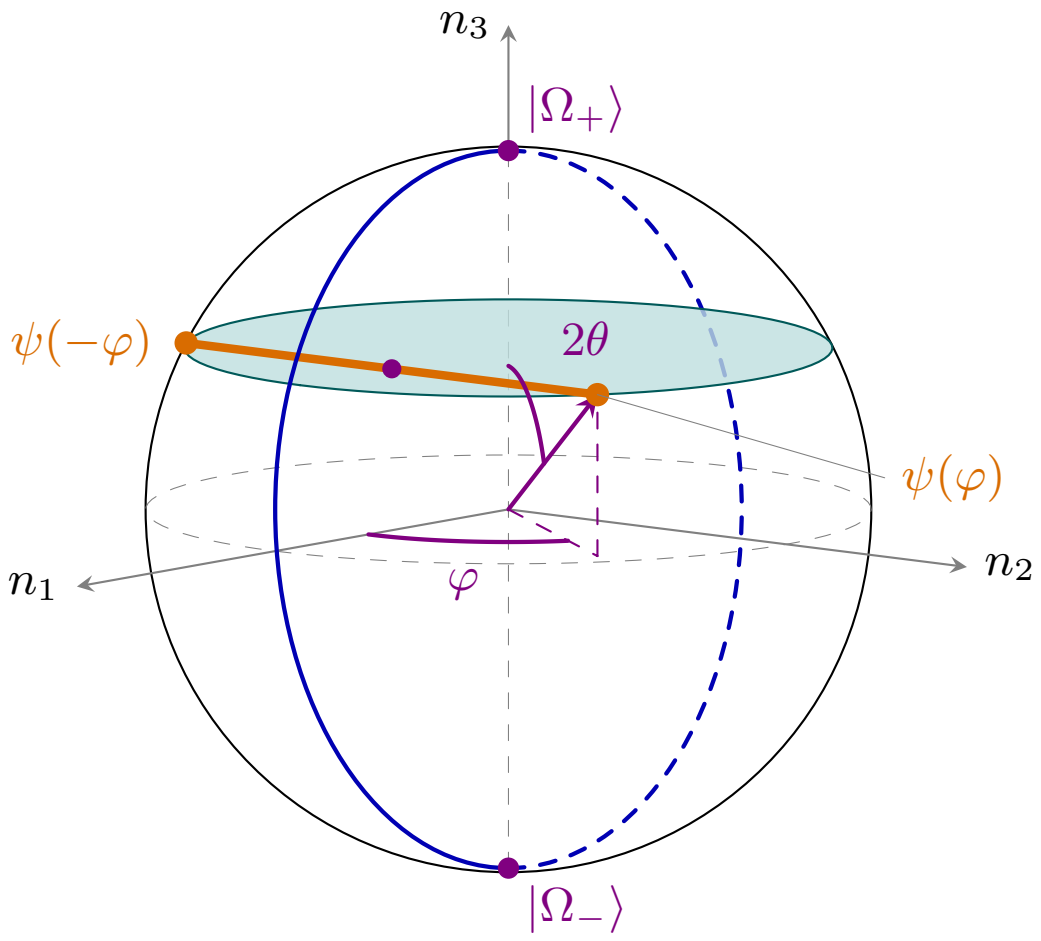

Therefore the inputs~\lettereqref{L-eq:input} of the Letter with $n_{\max}\geq2$ fix $n_1$ and $n_3$, and allow every state on the chord
\begin{equation}
\big\{\vec n:\ n_1,\,n_3\ \text{fixed},\ n_2^2\leq1-n_1^2-n_3^2\big\}
\label{S-eq:chord}
\end{equation}
of the Bloch ball (Fig.~\ref{S-fig:bloch}). The two ends of the chord lie on the sphere: by Eq.~\eqref{S-eq:bloch-pure}, they are the pure states with phases $\varphi$ and $-\varphi$. Every other point of the chord is a mixed state, for example the equal mixture of the two ends at $n_2=0$. So for a general pure state, the inputs do not select that state, and the bootstrap must allow the whole chord.

\subsection{When the input selects one state}
The chord~\eqref{S-eq:chord} is a single point exactly when $n_1^2+n_3^2=1$. This is a pure state with $n_2=0$, that is, $\varphi=0$ or $\pi$: a superposition of $\ket{\W_+}$ and $\ket{\W_-}$ with real coefficients, up to an overall phase. A mixed state with $n_2=0$ lies inside the ball, and its chord has non-zero length, so the input does not select it.

All the states used as input in this work have this property. The states $\ket{\W_\pm}$ are the poles, where the input with $n=1$ alone suffices. The states $\ket{\W_\T}$ and $\ket{\W_\F}$ are real combinations of $\ket{\W_\pm}$, because the change of basis above is real, and so is $\ket{\W_\T^\perp}$, the state orthogonal to $\ket{\W_\T}$ in the ground space, because the Gram matrix $G$ is real. So for each of them, the inputs with $n_{\max}\geq2$ select one density matrix on the ground space. The input without instantons has $C(2)=1/(18g^2)>\lambda_+$, by Eq.~\lettereqref{L-eq:lp-below} of the Letter, so no ground state has it, and the question does not arise. Mixed states therefore do not change the results of the Letter.

Two limitations remain. First, $\Gamma_2$ is small at strong coupling: at $g=428$, $\Gamma_2\simeq9.6\times10^{-6}$, against the coefficient $\frac12|C_{\W_+}(4)-C_{\W_-}(4)|\simeq1.7$ of $n_3$. So the input fixes $n_1$ only weakly at that coupling. Second, at finite truncation the allowed region also contains moments of no state, as the Letter states; the argument above concerns the limit of infinite truncation.

\end{document}